\documentclass[11pt]{article}
\usepackage[margin=1in]{geometry}
\usepackage{amsthm}
\usepackage{amsmath}
\usepackage{amssymb}
\usepackage{enumerate}
\usepackage{graphicx}
\usepackage{tikz}
\usetikzlibrary{positioning, shapes.multipart}
\usepackage{mathtools}
\usepackage{algorithm}
\usepackage{algorithmic}
\usepackage{booktabs}
\usepackage{enumitem}
\usepackage{subcaption}
\newtheorem{theorem}{Theorem}
\newtheorem{lemma}[theorem]{Lemma}
\newtheorem{corollary}[theorem]{Corollary}

\theoremstyle{definition}
\newtheorem{definition}[theorem]{Definition}

\usepackage[hidelinks]{hyperref}
\usepackage{needspace}

\newcommand{\defn}[1]{\textbf{\emph{#1}}}
\newcommand{\proc}[1]{\textnormal{\textsc{#1}}}
\newcommand{\E}{\mathbb{E}}

\title{Improved Work and Span Bounds for Parallel $(\Delta+1)$-Edge Coloring}
\author{
    Seyed Ali Mohammadi\\
    Department of Computer Science \\
    Georgetown University\\
    \texttt{sm3933@georgetown.edu}}

\date{}

\begin{document}
\maketitle

\begin{abstract}
    We improve parallel $(\Delta+1)$-edge coloring of simple graphs in two directions. First, we give a randomized CREW PRAM algorithm that takes, with high probability, $O(m\min\{\Delta,\sqrt{n}\}\log^2 n\log^3\Delta)$ work and $O(\min\{\Delta,\sqrt{n}\}\log^2 n\log^3\Delta)$ span. Our algorithm improves both the randomized work and span bounds of Fineman and Mohammadi~\cite{FM26} by a factor of $\Omega(\Delta/\log^2\Delta)$, for $\Delta=\omega(1)$. We also derandomize our algorithm with only polylogarithmic overhead, improving the deterministic bounds of Giliberti et al.~\cite{GHY26} by factors of $\Omega(n^2\log^{13}n)$ for work and $\Omega(\log^{13}n)$ for span.

    Second, building on the recent breakthrough of Chae et al.~\cite{CGHLLPY26}, who showed that $(\Delta+1)$-edge coloring is in both $\mathsf{RNC}$ and $\mathsf{Quasi\text{-}NC}$, we improve the span bounds in both the low-degree and high-degree regimes and lower the degree cutoff separating the two regimes from $\Theta(\log^9 n)$ to $\Theta(\log^4 n)$. Consequently, we obtain a randomized algorithm with polynomial work and $O(\log^6 n(\log\log n)^3)$ span with high probability and a deterministic algorithm with $n^{O(\log^2 n)}$ work and $O(\log^7 n)$ span, improving the best previous randomized and deterministic span bounds known to us by factors of $\Omega(\log^{14}n/\log\log n)$ and $\Omega(\log^{14}n(\log\log n)^2)$, respectively. 
\end{abstract}

\section{Introduction}

Edge coloring is a fundamental problem in graph algorithms in which the objective is to color the edges of a graph such that no two edges incident to the same vertex receive the same color, and it is often desirable to use as few colors as possible. While deciding whether $\Delta$ colors suffice is NP-complete~\cite{holyer1981np}, Vizing's celebrated theorem~\cite{vizing} shows that it is always possible to properly color the edges of a simple graph using $\Delta+1$ colors, where $\Delta$ is the maximum degree of the graph. Thus, the natural algorithmic goal is to compute a proper $(\Delta+1)$-edge coloring of a simple graph as efficiently as possible. Vizing's proof is constructive and colors one edge at a time. To color an edge at a vertex $u$, it rotates a fan of edges around $u$, after flipping a two-colored alternating path if necessary, which gives an $O(mn)$-time algorithm for a graph with $n$ vertices and $m$ edges.  In the sequential setting, the current best results are the randomized near-linear-time algorithm of Assadi et al.~\cite{near-linear-time} and a deterministic algorithm with running time $m^{1+o(1)}$~\cite{deter-almost-linear2026}, bringing the sequential running time close to linear. These results build on a long line of sequential work~\cite{vizing,arjomandi1982efficient,GNKLT85,faster2024,even-faster2025}. Edge coloring has also been studied extensively in the distributed~\cite{bernshteyn2022fast,christiansen2023power,bernshteyn2025fast}, streaming~\cite{BDHKS19,CL21,ASZ22,BS24,CMZ24,CCZ25}, and dynamic~\cite{christiansen2023power,christiansen2026deterministic,bhattacharya2024nibbling,bhattacharya2018dynamic,barenboim2017fully,duan2019dynamic} settings.

In the parallel setting, however, the problem is much more challenging. In Vizing-based algorithms, coloring a single edge may require rotating a fan of size at most $\Delta$ and flipping an alternating path of length up to $n$, and the fans and alternating paths of different uncolored edges can overlap; thus coloring several edges at once may create conflicts. These parallel algorithms therefore typically aim to color as many edges at once as possible while avoiding or resolving these conflicts. 

The study of parallel algorithms for edge coloring dates back several decades~\cite{karloff1987efficient,liang1996parallel,liang1997parallel}. Recent progress on parallel $(\Delta+1)$-edge coloring has followed two main directions. The first seeks to reduce both work and span simultaneously~\cite{EK26,FM26}, while the second focuses on minimizing span at the cost of substantially larger work bounds~\cite{GHY26,CGHLLPY26}. In this paper, we advance both directions in the randomized and deterministic settings. First, we substantially improve the degree dependence of both the work and span bounds of previous algorithms. Second, by allowing larger work, we further improve the span bounds of the randomized and deterministic algorithms of Chae et al.~\cite{CGHLLPY26}.

In the first direction, Elkin and Khuzman~\cite{EK26} gave several deterministic parallel algorithms on the ARBITRARY CRCW PRAM, including one with $O(m\Delta^5\log^4 n)$ work and $O(\Delta^4\log^4 n)$ span. Fineman and Mohammadi~\cite{FM26} improved these deterministic bounds to $O(m\Delta^3\log^2 n)$ work and $O(\Delta^3\log^4 n)$ span. They also gave a randomized algorithm that takes $O(m\Delta^2\log^2 n\log\Delta)$ work and $O(\Delta^2\log^2 n\log\Delta)$ span, both with high probability. A key ingredient of their randomized algorithm is the \emph{Randomize Missing Colors} procedure, which uses random flips of two-colored alternating components to distribute the designated missing colors of the participating centers more evenly across a selected subset of colors while preserving properness.

\begin{table}[t]
\centering
\footnotesize
\setlength{\tabcolsep}{3pt}
\begin{tabular}{@{}lllll@{}}
\toprule
Algorithm & Type & Model & Span & Work \\
\midrule
Elkin--Khuzman~\cite{EK26} & Det. & CRCW & $O(\Delta^{4+o(1)}\log^2 n)$ & $O(m\Delta^{5+o(1)}\log^3 n)^{\dagger}$ \\
Elkin--Khuzman~\cite{EK26} & Det. & CRCW & $O(\Delta^4\log^4 n)$ & $O(m\Delta^5\log^4 n)^{\dagger}$ \\
Fineman--Mohammadi~\cite{FM26} & Det. & CRCW & $O(\Delta^3\log^4 n)$ & $O(m\Delta^3\log^2 n)$ \\
Fineman--Mohammadi~\cite{FM26} & Rand.$^{\ddagger}$ & CRCW & $O(\Delta^2\log^2 n\log\Delta)$ & $O(m\Delta^2\log^2 n\log\Delta)$ \\
Giliberti et al.~\cite{GHY26} & Det. & CREW & $O(\min\{\Delta,\sqrt{n}\}\log^{24}n)$ & $O(n^3\Delta\min\{\Delta,\sqrt{n}\}\log^{24}n)^{\dagger}$ \\
\midrule
\textbf{This paper} & Rand.$^{\ddagger}$ & CREW & $O(\Delta\log^2 n\log^3\Delta)$ & $O(m\Delta\log^2 n\log^3\Delta)$ \\
\textbf{This paper} & Rand.$^{\ddagger}$ & CREW & $O(\min\{\Delta,\sqrt{n}\}\log^2 n\log^3\Delta)$ & $O(m\min\{\Delta,\sqrt{n}\}\log^2 n\log^3\Delta)$ \\
\textbf{This paper} & Det. & CREW & $O(\min\{\Delta\log^4\Delta,\sqrt{n\log n}\}\log^7 n)$ & $O(m\min\{\Delta\log^4\Delta,\sqrt{n\log n}\}\log^7 n)$ \\
\bottomrule
\end{tabular}

\par\smallskip
\begin{minipage}{\linewidth}
\footnotesize
\raggedright
$^{\dagger}$\,Restated in terms of work.
\par $^{\ddagger}$\,All randomized bounds hold with high probability.
\end{minipage}

\caption{Degree-dependent work and span bounds of recent parallel $(\Delta+1)$-edge coloring algorithms. See Table~\ref{tab:polylog-span} for algorithms achieving polylogarithmic span for arbitrary maximum degree.}
\label{tab:work-span}
\end{table}

In the second direction, Giliberti et al.~\cite{GHY26} obtained a deterministic CREW PRAM algorithm with $O(n^3\Delta\min\{\Delta,\sqrt{n}\}\log^{24}n)$ work and $O(\min\{\Delta,\sqrt{n}\}\log^{24}n)$ span, improving the degree dependence of the span at the cost of substantially larger work and higher logarithmic factors in both work and span. Very recently, Chae et al.~\cite{CGHLLPY26} resolved a long-standing open problem by showing that $(\Delta+1)$-edge coloring is in $\mathsf{RNC}$. Their reduction to weighted perfect matching yields a randomized CREW PRAM algorithm with polynomial work and polylogarithmic span with high probability, as well as a deterministic algorithm with $n^{O(\log^2 n)}$ work and polylogarithmic span. Although these algorithms achieve polylogarithmic span for arbitrary maximum degree, their work bounds remain substantial.

In the high-degree regime, their algorithm makes polynomially many calls to weighted perfect matching (WPM) over $O(\log^{10}n)$ successive parallel rounds, each on a graph with $O(n^2)$ vertices and polynomially bounded nonnegative integer edge weights. Their randomized implementation uses the WPM algorithm of Mulmuley et al.~\cite{MVV87}, whose stated bounds yield $O(N^{3.5}\,M\,W\log^2 N)$ work\footnote{We believe that the work analysis in~\cite{MVV87} overlooks a factor of $N$. Accounting for this factor yields $O(N^{4.5}\,M\,W\log^2 N)$ work, consistent with the analysis of Eppstein and Galil~\cite{EG88}.} and $O(\log^2 N)$ span per trial on a graph with $N$ vertices and $M$ edges, where $W\geq 1$ bounds the maximum edge weight. This results in an overall polynomial work bound with a large exponent. Their deterministic implementation uses the algorithm of Svensson and Tarnawski~\cite{ST17}, which achieves $O(\log^3 N)$ span and $N^{O(\log^2 N)}$ work.

\begin{table}[t]
\centering
\footnotesize
\setlength{\tabcolsep}{3pt}
\begin{tabular*}{\linewidth}{@{\extracolsep{\fill}}lcccc@{}}
\toprule
& \multicolumn{2}{c}{Randomized} & \multicolumn{2}{c}{Deterministic} \\
\cmidrule(lr){2-3}\cmidrule(lr){4-5}
Algorithm & Span & Work & Span & Work \\
\midrule
Chae et al.~\cite{CGHLLPY26} & $\mathrm{polylog}(n)^{\dagger}$ & $\mathrm{poly}(n)^{\dagger\dagger}$ & $\mathrm{polylog}(n)^{\dagger}$ & $n^{O(\log^2 n)}$ \\
Chae et al.~\cite{CGHLLPY26} + \cite{GHY26}$^{\ddagger}$ & $O(\log^{33}n)$ & $\mathrm{poly}(n)$ & $O(\log^{33}n)$ & $n^{O(\log^2 n)}$ \\
Chae et al.~\cite{CGHLLPY26} + \cite{FM26}$^{\S}$ & $O(\log^{21}n\log\log n)$ & $\mathrm{poly}(n)$ & $O(\log^{32}n)$ & $n^{O(\log^2 n)}$ \\
Chae et al.~\cite{CGHLLPY26} with their Lemma~B.6$^{\diamond}$ & $O(\log^{20}n(\log\log n)^2)$ & $\mathrm{poly}(n)$ & $O(\log^{21}n(\log\log n)^2)$ & $n^{O(\log^2 n)}$ \\
\midrule
\textbf{This paper} & $O(\log^6 n(\log\log n)^3)$ & $\mathrm{poly}(n)$ & $O(\log^7 n)$ & $n^{O(\log^2 n)}$ \\
\bottomrule
\end{tabular*}

\par\smallskip
\begin{minipage}{\linewidth}
\footnotesize
\raggedright
$^{\dagger}$\,Chae et al.~\cite{CGHLLPY26} state polylogarithmic span bounds for both algorithms without specifying the exponents.

\par $^{\dagger\dagger}$\,Chae et al.~\cite{CGHLLPY26} state a polynomial work bound without specifying the exponent. As discussed earlier, their use of weighted perfect matching yields a polynomial work bound with a large exponent.

\par $^{\ddagger}$\,Explicit span bounds obtained from the analysis of Chae et al.~\cite{CGHLLPY26}. For $\Delta>\Delta_0=C\log^9 n$, their randomized and deterministic algorithms achieve $O(\log^{12}n)$ and $O(\log^{13}n)$ span, respectively. For $\Delta\le\Delta_0$, both invoke the algorithm of Giliberti et al.~\cite{GHY26}, yielding $O(\Delta\log^{24}n)=O(\log^{33}n)$ span.

\par $^{\S}$\,Bounds derived by replacing the algorithm of Giliberti et al.~\cite{GHY26} in the low-degree regime of Chae et al.~\cite{CGHLLPY26} with the corresponding randomized or deterministic algorithm of Fineman and Mohammadi~\cite{FM26}. The stated span bounds already include the additional $O(\log n)$ factor incurred by the standard CRCW-to-CREW simulation via sorting~\cite{Cole88,JaJa92}.

\par $^{\diamond}$\,Bounds derived by applying Lemma~B.6 of Chae et al.~\cite{CGHLLPY26} directly to the input graph for $\Delta\le\Delta_0$, instead of invoking the algorithm of Giliberti et al.~\cite{GHY26}.
\end{minipage}

\caption{Parallel $(\Delta+1)$-edge coloring algorithms with polylogarithmic span for arbitrary maximum degree. All algorithms use the CREW PRAM, and all randomized bounds hold with high probability.}
\label{tab:polylog-span}
\end{table}

Thus, it remains open whether $(\Delta+1)$-edge coloring admits a parallel algorithm with polylogarithmic span and low work for arbitrary maximum degree, let alone one that is work-efficient. Our contribution is twofold. First, we improve upon existing low-work parallel algorithms~\cite{EK26,FM26}, both randomized and deterministic, by reducing their worst-case work and span bounds over $n$-vertex graphs by polynomial factors. Second, we improve the span bounds of both the randomized and deterministic algorithms of Chae et al.~\cite{CGHLLPY26} while preserving their respective overall work guarantees. We achieve this by developing faster algorithms for the low-degree regime, improving their high-degree algorithms, and lowering the degree cutoff separating the two regimes from $\Theta(\log^9 n)$ to $\Theta(\log^4 n)$.

Specifically, we give a randomized CREW PRAM algorithm with $O(m\min\{\Delta,\sqrt{n}\}\log^2 n\log^3\Delta)$ work and $O(\min\{\Delta,\sqrt{n}\}\log^2 n\log^3\Delta)$ span, simultaneously with high probability. Our algorithm substantially improves the work bound of Giliberti et al.~\cite{GHY26} by a factor of $\Omega(n^3\Delta\log^{19}n/m)$, which is at least $\Omega(n^2\log^{19}n)$, and their span bound by a factor of $\Omega(\log^{19}n)$. A simpler variant of our algorithm takes $O(m\Delta\log^2 n\log^3\Delta)$ work and $O(\Delta\log^2 n\log^3\Delta)$ span with high probability. This simpler variant improves on the randomized work and span bounds of Fineman and Mohammadi~\cite{FM26} by a factor of $\Omega(\Delta/\log^2\Delta)$ for every $\Delta=\omega(1)$. In particular, our randomized algorithm uses $O(n^{5/2}\log^5 n)$ work in the worst case with high probability, substantially improving upon the polynomial work bound obtained from the randomized implementation of Chae et al.~\cite{CGHLLPY26}, at the cost of a larger worst-case span bound.

Furthermore, we derandomize our algorithm while retaining its work and span bounds up to logarithmic factors. Our deterministic CREW algorithm takes $O(m\min\{\Delta\log^7 n\log^4\Delta,\allowbreak \sqrt{n}\log^{15/2}n\})$ work and $O(\min\{\Delta\log^7 n\log^4\Delta,\sqrt{n}\log^{15/2}n\})$ span. It substantially improves the work and span bounds of Giliberti et al.~\cite{GHY26} by factors of $\Omega(n^3\Delta\log^{13}n/m)$ and $\Omega(\log^{13}n)$, respectively. Moreover, it improves the degree dependence of both the work and span bounds of the deterministic ARBITRARY CRCW algorithm of Fineman and Mohammadi~\cite{FM26} from $\Delta^3$ to $\min\{\Delta,\sqrt{n}\}$ up to logarithmic factors.

In the second direction, we substantially improve the overall span bounds of both the randomized and deterministic algorithms of Chae et al.~\cite{CGHLLPY26}. Their algorithms distinguish between two degree regimes, with a cutoff of $\Delta_0=C\log^9 n$ for a sufficiently large constant $C$. For $\Delta>\Delta_0$, they achieve $O(\log^{12}n)$ randomized and $O(\log^{13}n)$ deterministic span. For $\Delta\le\Delta_0$, although they invoke the deterministic algorithm of Giliberti et al.~\cite{GHY26}, applying their own Lemma~B.6 directly in this regime yields better randomized and deterministic span bounds of $O(\log^{20}n(\log\log n)^2)$ and $O(\log^{21}n(\log\log n)^2)$, respectively, which determine the overall worst-case span bounds. We improve both regimes by developing faster algorithms for the low-degree regime and speeding up the extraction of color classes and the coloring of the remaining edges in the high-degree regime. Our new analysis also allows us to lower the degree cutoff from $\Theta(\log^9 n)$ to $\Theta(\log^4 n)$. Consequently, we obtain a randomized CREW PRAM algorithm with polynomial work and $O(\log^6 n(\log\log n)^3)$ span with high probability and a deterministic CREW PRAM algorithm with $n^{O(\log^2 n)}$ work and $O(\log^7 n)$ span. These improve the best previous overall span bounds known to us by factors of $\Omega(\log^{14}n/\log\log n)$ and $\Omega(\log^{14}n(\log\log n)^2)$, respectively. Tables~\ref{tab:work-span} and~\ref{tab:polylog-span} summarize these recent parallel results together with ours.

\subsection*{Contributions}
Our main results are as follows. We first present our randomized and deterministic algorithms that improve both work and span.

\begin{theorem}\label{thm:main}
Given a simple graph $G$ with $n$ vertices, $m$ edges, and maximum degree $\Delta\ge2$, our randomized CREW PRAM algorithm computes a proper $(\Delta+1)$-edge coloring using $O(m\min\{\Delta,\sqrt{n}\}\log^2 n\log^3\Delta)$ work and $O(\min\{\Delta,\sqrt{n}\}\log^2 n\log^3\Delta)$ span, simultaneously with high probability.
\end{theorem}

\begin{corollary}\label{cor:all-stars}
Given a simple graph $G$ with $n$ vertices, $m$ edges, and maximum degree $\Delta\ge2$, the variant of our randomized CREW PRAM algorithm that uses $\proc{AllStars}$ in every nonbase recursive call computes a proper $(\Delta+1)$-edge coloring using $O(m\Delta\log^2 n\log^3\Delta)$ work and $O(\Delta\log^2 n\log^3\Delta)$ span, simultaneously with high probability.
\end{corollary}

We also derandomize our algorithm of Theorem~\ref{thm:main} while retaining its work and span bounds up to logarithmic factors.

\begin{theorem}\label{thm:det-general}
Given a simple graph $G$ with $n$ vertices, $m$ edges, and maximum degree $\Delta\ge2$, our deterministic CREW PRAM algorithm computes a proper $(\Delta+1)$-edge coloring using $O(m\min\{\Delta\log^7 n\log^4\Delta,\sqrt{n}\log^{15/2}n\})$ work and $O(\min\{\Delta\log^7 n\log^4\Delta,\sqrt{n}\log^{15/2}n\})$ span.
\end{theorem}

Finally, by allowing larger work bounds, we further improve the worst-case span bounds in both the randomized and deterministic settings. We combine our algorithms for the low-degree regime with improved versions of the high-degree algorithms of Chae et al.~\cite{CGHLLPY26}, lowering the degree cutoff from $\Theta(\log^9 n)$ to $\Theta(\log^4 n)$ and obtaining the following result.

\begin{theorem}\label{thm:faster-span}
Let $G$ be a simple graph with $n$ vertices and maximum degree $\Delta$.
\begin{enumerate}[label=(\roman*),itemsep=1pt]
\item There exists a randomized CREW PRAM algorithm that computes a proper $(\Delta+1)$-edge coloring of $G$ using polynomial work and $O(\log^6 n(\log\log n)^3)$ span, simultaneously with high probability.
\item There exists a deterministic CREW PRAM algorithm that computes a proper $(\Delta+1)$-edge coloring of $G$ using $n^{O(\log^2 n)}$ work and $O(\log^7 n)$ span.
\end{enumerate}
\end{theorem}

We next give an overview of our randomized algorithm with low work, followed by an overview of its derandomization. Finally, we explain the main ideas behind our faster $\mathsf{RNC}$ and $\mathsf{Quasi\text{-}NC}$ algorithms, which build upon the work of Chae et al.~\cite{CGHLLPY26}.

\subsection*{Overview of the Randomized Algorithm}
Our randomized algorithm of Theorem~\ref{thm:main} builds on the recursive framework of Giliberti et al.~\cite{GHY26}, with substantial changes to several steps, including vertex deletion and star coloring. We also extend several subroutines of Fineman and Mohammadi~\cite{FM26}. Through randomization and more efficient parallel implementations, we substantially reduce the work and the logarithmic factors in the span. Below, $n$ denotes the number of vertices in the original input graph, and $m_H=|E(H)|$ denotes the number of edges in the graph $H$ of the current recursive call. Our algorithm proceeds as follows.

\paragraph{Step 1: Delete a few vertices.} Consider a graph $H$ with maximum degree $D$ and palette $[D+1]$. If $D\le1$, the algorithm colors its edges directly. Otherwise, on each attempt the algorithm includes each nonisolated vertex in a set $S$ independently with probability $\Theta(\min\{1,\log n/D\})$. It then checks that deleting $S$ lowers the maximum degree to at most $D-2$, that $|S|=O((n/D)\log n)$, and that every vertex has only $O(\log n)$ neighbors in $S$, using the explicit thresholds in Lemma~\ref{lem:deletion}. If any check fails, the algorithm resamples $S$ using fresh independent randomness until all three conditions hold, which requires only a constant number of attempts with high probability.

\paragraph{Step 2: Split the rest in half and color recursively.} If $H-S$ has odd-degree vertices, we follow Giliberti et al.~\cite{GHY26} and add an auxiliary vertex adjacent to all of them, making all degrees even. We then compute an Euler tour of each component containing edges, starting at the auxiliary vertex in its component if present, and color the edges of each tour alternately red and blue, always starting with red. After removing any auxiliary edges, the two subgraphs have maximum degrees $D_1,D_2\le\lfloor D/2\rfloor$ and satisfy $(D_1+1)+(D_2+1)\le D+1$. We then color these two subgraphs recursively in parallel using disjoint subpalettes. Their colorings combine into a proper coloring of $H-S$, leaving only edges incident to $S$ uncolored.

\paragraph{Step 3: Put $S$ back.} To color the remaining edges, we put the deleted vertices back and assign each uncolored edge to one of its endpoints in $S$, which we call its \defn{center}. The edges assigned to the same center form a \defn{star}, and our algorithm colors these stars in one of two ways depending on the maximum degree $D$, using the same palette $[D+1]$ in both cases.

\paragraph{Case 3.a: One star at a time.} The procedure $\proc{OneStar}$ (Section~\ref{sec:one-star}) puts the vertices of $S$ back one by one and colors all edges from each new vertex $u$ to vertices already present before inserting the next vertex. If $u$ has $d$ uncolored incident edges, then it misses at least $d+1$ colors. At the beginning of each round, every relevant vertex $v$ chooses a \defn{designated missing color} $\varphi(v)$. Our algorithm then applies our extension of the \emph{Randomize Missing Colors} procedure of Fineman and Mohammadi~\cite{FM26}, ensuring that, with high probability, each color is designated at only $O(\log n)$ neighbors of $u$. 

Let $\chi$ denote the resulting partial coloring. Each neighbor $v$ of $u$ then points to the neighbor $w$ with $\chi(u,w)=\varphi(v)$, if one exists. Following these pointers from the other endpoint of an uncolored edge, without repeating vertices, gives a \defn{fan trail}. Rotating a prefix moves the uncolored edge to its last leaf while preserving properness. A trail ending at a leaf whose designated color is missing at $u$ gives a \defn{trivial c-fan}. A trail reaching a directed cycle continues until just before revisiting a leaf, giving a \defn{nontrivial c-fan} with a short and a long prefix. Two merging trails can instead stop just before their meeting vertex, forming a \defn{t-fan}; these definitions are formalized in Section~\ref{sec:prelim}. Then following Giliberti et al.~\cite{GHY26}, our algorithm constructs at least $d/3$ such \defn{fan options} (that is, trivial c-fans, nontrivial c-fans together with their short and long prefixes, or t-fans) with disjoint leaf sets, but much more efficiently than they do. Our implementation uses tree Euler tours, subtree counts, and pointer jumping instead of reachability computations between all pairs of neighbors of $u$.

Each fan option $\hat{F}$ has a \defn{terminal color} $\psi(\hat{F})$, designated at its candidate terminal leaves. The missing-color randomization and disjoint leaf sets imply that, with high probability, at most $O(\log n)$ options share a terminal color. Our algorithm keeps one option per terminal color, retaining $\Omega(d/\log n)$ options. It then reserves the terminal colors of the kept trivial c-fans and assigns each remaining kept option a distinct missing color at $u$ outside the reserved set. The assigned color and terminal color form its \defn{required pair}. These pairs are color-disjoint, so their alternating components can be processed in parallel, as shown by Fineman and Mohammadi~\cite[Lemmas~13--14]{FM26}. Before any rotations, the algorithm examines the alternating path starting at $u$ for the required pair of each kept nontrivial c-fan. If the path ends at the terminal leaf of the short prefix, the algorithm chooses the long prefix; otherwise, it chooses the short prefix. Our algorithm then rotates the chosen prefixes, both trails of each kept t-fan, and each kept trivial c-fan. It colors the terminal edges of the kept trivial c-fans with their reserved colors. In the resulting coloring, each kept nontrivial c-fan or t-fan has a \defn{usable terminal leaf} $t$: for its required pair $(\alpha,\beta)$, the edge $(u,t)$ is uncolored, $u$ misses $\alpha$, $t$ misses $\beta$, and they lie in different $\{\alpha,\beta\}$-components. Flipping the component containing $t$ makes $\alpha$ available at both endpoints, allowing $(u,t)$ to receive $\alpha$. Thus, every kept option colors one edge.

We show that every nonempty round colors at least one edge at $u$. Moreover, if $d$ edges incident to $u$ are uncolored when a round begins, then we show that a round reduces the number of uncolored edges at $u$ by $\Omega(d/\log n)$ with high probability. Thus, $O(\log n\log D)$ rounds suffice to color one star with high probability. We also show that each round takes $O(m_H\log n\log D)$ work and $O(\log n\log D)$ span, dominated by missing-color randomization. Since $|S|=O((n/D)\log n)$ and we process these stars one by one, coloring all remaining edges takes $O((n/D)m_H\log^3 n\log^2 D)$ work and $O((n/D)\log^3 n\log^2 D)$ span, both with high probability.

\paragraph{Case 3.b: All stars at once.} The procedure $\proc{AllStars}$ (Section~\ref{sec:all-stars}) puts all vertices of $S$ back at once and tries to color one edge per star in each round. Initially, an edge with both endpoints in $S$ is assigned to the endpoint with the larger identifier. A rotation keeps the same center when it moves an uncolored edge. As in Case~3.a, each round randomizes designated missing colors and constructs fan options at every center. In addition to the neighborhood guarantee, we show that, with high probability, each color is designated at only $O(\log n)$ \defn{nearby centers} of each center (that is, other centers at distance at most two in $H$). Each nontrivial c-fan or t-fan $\hat{F}$ at $u$ receives the required pair $(\varphi(u),\psi(\hat{F}))$. Our algorithm then keeps one such option per required pair at each center and all trivial c-fans.

Following Fineman and Mohammadi~\cite{FM26}, our algorithm then samples a uniformly random oriented maximum matching of the palette and activates a kept nontrivial c-fan or t-fan when its required pair belongs to the matching. It activates each trivial c-fan independently with probability $1/(2(D+1))$. Thus, every kept option is activated with probability $\Theta(1/D)$.

The main idea behind our sampling procedure is to adapt the sampling probability to the number of uncolored edges assigned to centers within distance two of each vertex in $S$, including the vertex itself. We initially sample active options with a small probability to avoid too many conflicts and then increase the sampling probability to color more edges per round once sufficiently few uncolored edges remain around every center. Two fan options conflict if their vertex sets, including their centers, intersect. Consequently, their centers must be at distance at most two. For each $x\in S$, let $U_x=\{u\in S:\operatorname{dist}_H(x,u)\le2\}$, including $x$ itself, and let $k_x=\sum_{u\in U_x}d_u$, where $d_u$ is the number of uncolored edges assigned to $u$. Since each fan option uses at least one distinct uncolored edge assigned to its center, $k_x$ bounds the number of options that can conflict with an option at $x$. Moreover, since rotations preserve the center of each uncolored edge they move, every $k_x$ is nonincreasing.

Our algorithm proceeds in two stages. Let $L=\lceil\log_2 D\rceil$ and $\tau=\min\{D,4c'\lceil\log_2 n\rceil\}$, where $c'$ is the constant used in Lemma~\ref{lem:deletion}. In the first stage, while some $k_x>D$, we set $b=\tau$. Once $k_x\le D$ for every $x\in S$, we enter the second stage and set $b=L$ for all remaining rounds. In either stage, our algorithm samples each active option independently with probability $\rho(b)=\Theta(1/b)$, where $\rho(b)$ is the largest power of $1/2$ at most $1/(256b)$, and discards every sampled option that intersects another sampled option, including at their centers. The surviving options are therefore vertex-disjoint, and each center attempts to color at most one edge in the round. The advantage of the second stage is that fewer potential conflicts allow us to sample active options with probability $\Theta(1/\log D)$.

Rotations at other centers may change the alternating path from $u$. For each surviving nontrivial c-fan at $u$, our algorithm therefore chooses the short or long prefix using an independent fair coin. It then rotates the chosen prefixes, both trails of each surviving t-fan, and each surviving trivial c-fan, and colors the terminal edges of the surviving trivial c-fans directly. For each surviving nontrivial c-fan, after fixing all other prefix choices, at least one of its two prefixes gives a usable terminal, so the choice succeeds with probability at least $1/2$. Rotating both trails of a t-fan produces a u-fan (Section~\ref{sec:prelim}), so at least one of its two terminal leaves is always usable. Our algorithm marks one uncolored edge at a usable terminal of each successful nontrivial c-fan and each surviving t-fan. Fan options with the same required pair may share an alternating component, so the algorithm colors their marked edges jointly, following Giliberti et al.~\cite{GHY26}. The marked edges form a matching, and each endpoint misses one of the two colors, so adding the marked edges of each pair to its two-color graph gives a graph of maximum degree two.

On each odd cycle, our algorithm uses an independent fair coin to choose which of the two marked edges with the smallest identifiers to leave uncolored and colors the remaining paths and even cycles alternately. Every such odd cycle contains at least three marked edges, so at least two thirds of the marked edges are colored. Moreover, the random choice ensures that each marked edge is colored with probability at least $1/2$. Consequently, each surviving option decreases the number of uncolored edges at its own center by one with probability at least $1/4$. This individual guarantee is crucial for analyzing progress within each $U_x$. Distinct matched pairs are color-disjoint and can be processed in parallel.

To analyze the progress of our algorithm, we establish stronger local guarantees for the missing-color randomization. For each fixed $x\in S$, we show that, with probability at least $1/2$, simultaneously for every $v\in U_x$, each color is designated by only $O(\log D)$ neighbors of $v$ and $O(b)$ current centers in $U_v$. Under these guarantees, our algorithm keeps $\Omega(d_u/\log D)$ options at each center $u\in U_x$. Moreover, conditioned on a kept option at such a center being active, the expected number of other active options conflicting with it is $O(b)$. Consequently, conditioned on such an outcome of the missing-color randomization, each kept option at these centers survives activation, sampling, and conflict removal with probability $\Omega(1/(Db))$. Importantly, our analysis does not require these stronger guarantees to hold simultaneously for all $x\in S$.

In the first stage, our goal is to reduce every $k_x$ to at most $D$. For each fixed $x\in S$ with $k_x>D$, we bound both the first and second moments of the decrease in $k_x$ during a round. Using these bounds, we show that a suitable potential function of $k_x$ decreases geometrically in expectation, allowing us to reduce all $k_x$ to at most $D$ within $O(D\tau L^2+\tau L\log n)=O(D\log^2 D\log n)$ rounds with high probability. In the second stage, let $\lambda$ be the number of currently uncolored edges. Since $b=L$, summing the expected progress over all centers gives an expected decrease of $\Omega(\lambda/(D\log^2 D))$ per round. Thus, another $O(D\log^2 D\log n)$ rounds suffice to color all remaining edges with high probability.

Consequently, our algorithm colors all remaining edges incident to $S$ in $O(D\log^2 D\log n)$ rounds with high probability. We show that maintaining the counts $k_x$ fits within the same per-round work and span bounds as in Case~3.a, giving $O(m_H D\log^2 n\log^3 D)$ work and $O(D\log^2 n\log^3 D)$ span, simultaneously with high probability.

\paragraph{Choosing between the cases and combining the bounds.} We use Case~3.a when $D>\sqrt{n}$ and Case~3.b otherwise. Since $\log D=\Theta(\log n)$ in Case~3.a, both cases have the same logarithmic factor up to constants. Thus, excluding its recursive calls, a call on $H$ takes $O(m_H\min\{D,n/D\}\log^2 n\log^3 D)$ work and $O(\min\{D,n/D\}\log^2 n\log^3 D)$ span for $D\ge2$. Following the analysis of Giliberti et al.~\cite{GHY26}, we observe that the maximum degree decreases by at least a factor of two along every recursive path. While $D>\sqrt{n}$, the values of $n/D$ at least double but remain below $\sqrt{n}$. Once $D\le\sqrt{n}$, the degrees decrease geometrically from a value at most $\min\{\Delta,\sqrt{n}\}$. Hence, the sum of $\min\{D,n/D\}$ along any recursive path is $O(\min\{\Delta,\sqrt{n}\})$, yielding the stated span bound after accounting for the logarithmic factors. To bound the work, however, we use a different argument from that of Giliberti et al.~\cite{GHY26}, charging the local work of each recursive call equally to its edges. Since the child graphs have disjoint edge sets, each original edge is charged along a single recursive path, so the same path bound applies to its total charge. We thus obtain $O(m\min\{\Delta,\sqrt{n}\}\log^2 n\log^3\Delta)$ work and $O(\min\{\Delta,\sqrt{n}\}\log^2 n\log^3\Delta)$ span, simultaneously with high probability. Finally, since our analysis of $\proc{AllStars}$ never assumes $D\le\sqrt{n}$, using $\proc{AllStars}$ in every nonbase call gives our simpler algorithm with $O(m\Delta\log^2 n\log^3\Delta)$ work and $O(\Delta\log^2 n\log^3\Delta)$ span, as stated in Corollary~\ref{cor:all-stars}.

\subsection*{Overview of the Derandomization}
Here, we briefly explain how we derandomize the algorithm described above by retaining its recursive framework and replacing its random choices with deterministic ones, yielding Theorem~\ref{thm:det-general}. Our first observation is that vertex deletion and missing-color randomization can both be viewed as balancing problems. For vertex deletion, we repeatedly keep roughly half of the remaining vertices while also keeping roughly half of the remaining neighbors of each vertex. For missing-color balancing, within each set to be balanced, we group the participating vertices whose designated colors agree on the bits processed so far. We then choose which alternating components to flip so that roughly half of each group receives each value of the next bit. The main difficulty in both cases is that we need to balance many overlapping sets simultaneously. For $\proc{OneStar}$, replacing the missing-color randomization suffices. For $\proc{AllStars}$, we also need to select compatible fan options and choose their prefixes deterministically. We first select color labels and then individual fan options, assigning points to selected options and subtracting penalties for conflicts. Using the method of conditional expectations, we make these choices deterministically while guaranteeing a score at least as large as its expectation under random selection.

To choose the prefixes, we first try the short prefix of every surviving nontrivial c-fan. We say that a fan succeeds if the terminal leaf of its chosen prefix is usable after all rotations. For each unsuccessful fan $F$, we consider the set consisting of $F$ itself and all other fans whose prefix choices can change an edge of the alternating path joining the center of $F$ to its short-prefix terminal. We show that $F$ succeeds if exactly one fan in this set switches to its long prefix, regardless of the choices outside the set. Using conditional expectations again, we choose the switches so that an $\Omega(1/\log D)$ fraction of the surviving nontrivial c-fans succeed simultaneously. Since it suffices to guarantee progress in the total number of uncolored edges in each round, we can also avoid the two-stage adaptive sampling procedure of the randomized algorithm. Altogether, we retain the randomized work and span bounds up to logarithmic factors.

\subsection*{Overview of the Faster RNC and Quasi-NC Algorithms}
We build on the algorithms of Chae et al.~\cite{CGHLLPY26} and introduce several improvements that substantially reduce their randomized and deterministic span bounds. Following their framework, we distinguish between two degree regimes. We develop faster algorithms for the low-degree regime, speed up several steps of their high-degree algorithms, and lower the degree cutoff separating the two regimes from $\Theta(\log^9 n)$ to $\Theta(\log^4 n)$.

\paragraph{The low-degree regime.} While Chae et al.~\cite{CGHLLPY26} invoke the deterministic algorithm of Giliberti et al.~\cite{GHY26} in the low-degree regime, our randomized algorithm of Corollary~\ref{cor:all-stars} already achieves a better span bound in this regime with high probability. For the deterministic algorithm, we use the same recursive framework with two changes. First, we use the deterministic Lov\'asz local lemma to strengthen our vertex deletion guarantee from $O(\log n)$ to $O(\log D)$ neighbors in $S$ per vertex, thereby reducing the number of phases needed to color all stars together using the multi-center procedure of Chae et al.~\cite[Lemma~B.6]{CGHLLPY26}. Second, exploiting the small palette size, we use a small-bias construction to generate a polynomial-size list of choices of component flips and test them in parallel, reducing the span of each bit round of their deterministic balancing procedure from $O(\log^2 n)$ to $O(\log n)$. Consequently, for $\Delta=\mathrm{polylog}(n)$, we obtain a deterministic CREW PRAM algorithm with polynomial work and $O(\Delta\log^2 n\log^3\Delta+\log^3 n)$ span, improving the previous worst-case deterministic span bound over the low-degree regime.

\paragraph{The high-degree regime.} Following Chae et al.~\cite{CGHLLPY26}, we make the graph regular, contract certain odd sets, and repeatedly extract color classes using weighted perfect matching, setting aside a matching for later coloring. To extract a color class from each block, Chae et al.\ perform several successive weighted perfect matching computations to construct a list of candidate classes and then choose one from the list. Our main idea is to assign weights that account for the combined effect of the classes chosen in parallel on the remaining graph. This allows us to extract a class directly using a single weighted perfect matching computation per block, processing all blocks within each group in parallel. We also continue extracting color classes until the residual degree $d_{\mathrm{res}}$ drops to $\Theta(\log^2 n)$, compared with $\Theta(\log^4 n)$ in Chae et al.~\cite{CGHLLPY26}. At this smaller degree, the failure probabilities when distributing the residual edges among smaller palettes can be too large for a union bound over all vertices. We therefore exploit the local dependencies between these choices and apply the Lov\'asz local lemma.

To color the withheld matching, we maintain a list of possible recolorings for each edge. By carefully bounding how often pairs of component flips jointly affect these recolorings, we show that sufficiently many candidates survive for every edge while limiting the number of surviving candidates containing any given auxiliary vertex. These two guarantees allow us to select one recoloring for each edge of the withheld matching so that all selected recolorings are vertex-disjoint and can be performed in parallel. Our analysis reduces the degree requirement for this step from a sufficiently large multiple of $d_{\mathrm{res}}^2\log n$ to a sufficiently large multiple of $d_{\mathrm{res}}^2$. Together with the smaller residual degree, this allows us to lower the cutoff to $\Theta(\log^4 n)$.

Our procedure for choosing color classes is already deterministic given a weighted perfect matching algorithm. To obtain the deterministic result, we use deterministic weighted perfect matching, reuse our faster deterministic balancing procedure for coloring the residual multigraph, and exploit limited independence to test quasipolynomially many choices in parallel for the remaining randomized steps.

\subsection*{Roadmap}
After introducing our notation and basic tools in Section~\ref{sec:prelim}, we present our recursive algorithm in Section~\ref{sec:algorithm}, including the vertex deletion and edge splitting steps. In Section~\ref{sec:restore}, we describe missing-color randomization and fan-option construction, followed by our two star-coloring procedures, $\proc{OneStar}$ and $\proc{AllStars}$. We establish the overall work and span bounds in Section~\ref{sec:analysis} and derandomize our algorithm in Section~\ref{sec:det-general}. We then present a faster deterministic algorithm for the low-degree regime in Section~\ref{sec:det-low}. Finally, in Section~\ref{sec:faster-span}, we present our faster $\mathsf{RNC}$ and $\mathsf{Quasi\text{-}NC}$ algorithms.

\section{Preliminaries}\label{sec:prelim}

Let $G=(V,E)$ be a simple undirected graph with $n=|V|$ vertices, $m=|E|$ edges, and maximum degree $\Delta$. Our algorithms color $G$ using colors from $[\Delta+1]$. Vertices and edges have distinct integer identifiers of $O(\log n)$ bits. For a subgraph $H$, let $N_H(v)$ and $\deg_H(v)$ denote the neighborhood and degree of $v$, and let $\operatorname{dist}_H(u,v)$ denote the distance between $u$ and $v$. We omit the subscript $H$ when the graph is clear. The parameter $n$ always refers to the original input graph, including inside recursive calls. In a recursive call, let $H$ denote the input subgraph and let $D:=\Delta(H)$, fixed at the beginning of the call. The $D+1$ colors assigned to this call are locally labeled by $[D+1]=\{1,\ldots,D+1\}$. Let $m_H=|E(H)|$ be the number of edges of $H$ before any vertices are deleted. During sequential reinsertion, the graph currently present may be smaller, but its work is bounded in terms of this original $m_H$.

The input consists of the number of vertices $n$ and a list of edges, each specified by the identifiers of its two endpoints. We represent graphs by their edge incidences, allowing us to omit isolated vertices from the computation. Let $V_+(H):=\{v\in V(H):\deg_H(v)>0\}$ denote the nonisolated vertices of the input to the call, before deletion. A deletion set $S$ is always a subset of $V_+(H)$, supplied with a membership bit on each such vertex record. There are at most $2m_H$ such records, since each is incident to an edge of $H$. We take the maximum degree of an edgeless graph to be zero. Empty recursive subgraphs are omitted, and graphs of maximum degree at most one are colored directly.

A \defn{partial edge coloring} of $H$ is a map $\chi:E(H)\to[D+1]\cup\{\bot\}$, where $\bot$ denotes an uncolored edge. It is \defn{proper} if incident colored edges have distinct colors. We denote an undirected edge with endpoints $u$ and $v$ by $(u,v)$. For an edge $e=(u,v)$, let $\chi(u,v)=\chi(v,u):=\chi(e)$. Let $U_\chi:=\{e\in E(H):\chi(e)=\bot\}$ and $\lambda_\chi:=|U_\chi|$. For a vertex $v$, let its set of \defn{missing colors} be $\operatorname{miss}_\chi(v):=[D+1]\setminus\{\chi(v,w):w\in N_H(v)\}$. A \defn{designated missing color} is a chosen color $\varphi(v)\in\operatorname{miss}_\chi(v)$. Designated colors are updated as needed. Colors recorded in a fan refer to the coloring at its construction.

In $\proc{OneStar}$ and $\proc{AllStars}$, each uncolored edge $e$ is assigned to an endpoint $\operatorname{cen}(e)$, called its \defn{center}. For every vertex $u$, let $d_u:=|\{e\in U_\chi:\operatorname{cen}(e)=u\}|$, so that $\lambda_\chi=\sum_u d_u$, where $d_u=0$ if no uncolored edge is assigned to $u$. Several uncolored edges may share a center, and $U_\chi$ need not be a matching. When a rotation at $u$ moves an uncolored edge, the new uncolored edge remains assigned to $u$. Since at least $d_u$ edges incident to $u$ are uncolored, $|\operatorname{miss}_\chi(u)| \ge D+1-\deg_H(u)+d_u \ge d_u+1$. The \defn{nearby centers} of a center $u$ are the other centers at distance at most two from $u$.

For distinct colors $\alpha,\beta\in[D+1]$, let $p=\{\alpha,\beta\}$ and let $E_\chi(p):=\{e\in E(H):\chi(e)\in p\}$ and $H_\chi(p):=(V(H),E_\chi(p))$. Let $K_\chi(p,v)$ denote the component of $H_\chi(p)$ containing $v$, including when $v$ is isolated. An \defn{alternating path} for $p=\{\alpha,\beta\}$ is a path whose edges are colored $\alpha$ and $\beta$ alternately. \defn{Flipping} a component exchanges $\alpha$ and $\beta$ on its edges. For a nonempty path, this also exchanges which of these two colors is missing at each endpoint. Since $\chi$ is proper, $H_\chi(p)$ has maximum degree two, and its components are alternating paths, even cycles, and isolated vertices. A vertex missing either color is a path endpoint or an isolated vertex. Flipping a component preserves properness and the set of uncolored edges~\cite{FM26}.

\begin{lemma}[Graphs of maximum degree two]\label{lem:degree-two}
Given a graph of maximum degree at most two with $N$ vertices and edges in total, where $N$ is polynomial in $n$, one can label its components, identify their endpoints and lengths, compute component minima, and rank each path or cycle in $O(N\log n)$ work and $O(\log n)$ span on CREW.
\end{lemma}

Component labeling and endpoint identification are used by Elkin and Khuzman~\cite{EK26} and restated by Fineman and Mohammadi~\cite[Lemma~8]{FM26}, both on CRCW. We observe that the same bounds hold on CREW, including the computation of component lengths, minima, and path and cycle ranks, using standard pointer doubling and list ranking~\cite{JaJa92}. In detail, each directed incidence continues through its head along the other incident edge, if one exists. Pointer doubling in both directions gives the endpoint identifiers of each path and the smallest vertex identifier in each component. To obtain a canonical ordering of the edges, we orient each path from its smaller endpoint and each cycle from its smallest vertex toward the neighbor with the smaller identifier, breaking ties by edge identifier. We then cut each cycle tour upon returning to its starting vertex and apply list ranking to determine the position of each edge within its component. Grouping the edges by component and applying a segmented reduction gives the component lengths and minima, while each isolated vertex receives its own identifier as its component label. To satisfy the CREW restriction, each pointer-doubling step uses separate arrays for the old and new values, with a single writer per entry.

Two color pairs $p,p'$ are \defn{color-disjoint} if $p\cap p'=\emptyset$. A collection is color-disjoint if its pairs are pairwise color-disjoint. Note that repeated requests for the same pair are allowed. Color-disjointness refers to the distinct pairs being processed.

\begin{lemma}[Batched component queries, adapted from {\cite[Lemma~13]{FM26}}]\label{lem:batched-components}
Given $k$ pairwise color-disjoint unordered color pairs and $r$ queries $(p,v)$ with $p$ among the supplied pairs, a CREW algorithm labels every component of each $H_\chi(p)$ that contains an edge or a queried vertex in $O((m_H+k+r)\log n)$ work and $O(\log n)$ span. Two queries $(p,v)$ and $(p',v')$ receive the same label if and only if $p=p'$ and $v,v'$ lie in the same component of $H_\chi(p)$. This includes queries to isolated vertices.
\end{lemma}

Following Fineman and Mohammadi~\cite[Lemma~13]{FM26}, we construct a sparse layered graph by sorting endpoint and query records by $(p,v)$ and creating one vertex per distinct key, including queried isolated vertices. We identify the layer of each colored edge by sorting the edge-color records together with the color-pair records and distributing the pair index and partner color within each equal-color group. An edge whose color belongs to no selected pair is left unrepresented. Since each colored edge belongs to at most one layer, the graph has $O(m_H+r)$ vertices and edges. We label each component by its color-pair index and its smallest vertex identifier, which uniquely identify it since components within a layer are vertex-disjoint. Each query and represented edge retains its component index, and each represented edge also retains its original index and the partner of its current color. For each query tracking a designated missing color, we also store its partner color and a pointer to the flip decision in its component record, including when the queried vertex is isolated. Including the $O(k)$ color-pair records, sorting and applying Lemma~\ref{lem:degree-two} gives the stated bounds. In $\proc{OneStar}$ and $\proc{AllStars}$, $k,r=O(m_H)$, so the work is $O(m_H\log n)$.

\begin{lemma}[Simultaneous component flips {\cite[Lemma~14]{FM26}}]\label{lem:parallel-flips}
For a color-disjoint collection of pairs, suppose that each represented edge has direct access to its partner color and to the flip decision in its indexed component record, and that all other edges are flagged as unrepresented. All selected components can be flipped simultaneously in $O(m_H)$ work and $O(1)$ span, preserving properness and the set of uncolored edges.
\end{lemma}

The simultaneous edge-color assignments satisfy CREW because each edge writes only its own new color. Updating $O(m_H)$ tracked designated colors adds $O(m_H)$ work and $O(1)$ span. At an isolated vertex, the designated color may be exchanged without changing any edge, since both colors are missing~\cite{FM26}.

\begin{definition}[c-fan]\label{def:c-fan}
A \defn{c-fan} (or simply a \defn{fan}) centered at $u$ is a sequence
\[
F=(u,\alpha),(v_1,c_1),\ldots,(v_k,c_k),
\]
for $k\ge1$ satisfying the following conditions.
\begin{enumerate}[label=(\roman*), itemsep=1pt]
\item $\alpha\in\operatorname{miss}_\chi(u)$ and $c_i=\varphi(v_i)$ for every $i$.
\item $v_1,\ldots,v_k$ are distinct neighbors of $u$.
\item $(u,v_1)$ is uncolored and assigned to $u$, and $\chi(u,v_i)=c_{i-1}$ for $2\le i\le k$.
\item Either $c_k\in\operatorname{miss}_\chi(u)$ or $c_k\in\{c_1,\ldots,c_{k-1}\}$.
\end{enumerate}
The \defn{leaves} of $F$ are $v_1,\ldots,v_k$, and its \defn{terminal color} is $\psi(F):=c_k$. Let $L(F):=\{v_1,\ldots,v_k\}$ and $V(F):=\{u\}\cup L(F)$. The fan is \defn{trivial} if $c_k\in\operatorname{miss}_\chi(u)$ and \defn{nontrivial} otherwise.
\end{definition}

The color $\alpha$ may be any missing color at $u$ and may be chosen after constructing the leaf sequence, so different fans at the same center may use different such colors.

\begin{lemma}[Parallel c-fan construction]\label{lem:fan-construction}
Let $D\ge2$. Given indexed adjacency lists and valid designated missing colors, a c-fan starting from a specified uncolored edge assigned to $u$ can be constructed on CREW in $O(\deg_H(u)\log D)$ work and $O(\log D)$ span. Given one such edge at each of a set of distinct centers, all corresponding c-fans can be constructed simultaneously in $O(m_H\log D)$ work and $O(\log D)$ span.
\end{lemma}

Elkin and Khuzman~\cite{EK26} give the single-fan bound, and Fineman and Mohammadi~\cite[Lemma~9]{FM26} give the simultaneous bound for one fan per distinct center. Their bounds are stated on CRCW. We observe that the bounds carry over to CREW using standard sorting, pointer doubling, and reductions~\cite{Cole88,JaJa92}. However, our algorithm needs a family of fan options with disjoint leaf sets at each center, whose construction is given in Section~\ref{sec:fan-options}.

Fix a center $u$. For a neighbor $v$ of $u$, its \defn{successor} $\operatorname{succ}_u(v)$ is the neighbor $w$ of $u$ with $\chi(u,w)=\varphi(v)$. If no such neighbor exists, that is, if $\varphi(v)\in\operatorname{miss}_\chi(u)$, then $\operatorname{succ}_u(v)$ is undefined. The successor is unique when it exists, since $\chi$ is proper, and $\operatorname{succ}_u(v)\ne v$, since $\varphi(v)$ is missing at $v$. For each uncolored edge $(u,v)$ assigned to $u$, we call $v$ a \defn{source} of $u$. A fan at $u$ starts at a source, since condition~(iii) of Definition~\ref{def:c-fan} requires $(u,v_1)$ to be uncolored and assigned to $u$. Hence, $u$ has exactly $d_u$ sources. In terms of successors, condition~(iii) of Definition~\ref{def:c-fan} also states that $\operatorname{succ}_u(v_i)=v_{i+1}$ for $1\le i<k$, and condition~(iv) states that $\operatorname{succ}_u(v_k)$ is either undefined, for a trivial fan, or an earlier leaf, for a nontrivial fan. Since designated colors are recomputed in every round, so are the successor pointers.

A \defn{fan trail} at $u$ is a sequence $T=(v_1,\ldots,v_k)$, with $k\ge1$, of distinct neighbors of $u$ such that $v_1$ is a \defn{source} and $\operatorname{succ}_u(v_i)=v_{i+1}$ for $1\le i<k$. We also use $T$ to denote the set of its leaves and call $v_k$ its \defn{terminal leaf}. Thus, the leaves of a c-fan form a fan trail whose terminal leaf either has no successor or has an earlier leaf as its successor. For $1\le j\le k$, let $T_{\le j}:=(v_1,\ldots,v_j)$ denote the prefix of $T$ through $v_j$, which is itself a fan trail. Similarly, for a c-fan $F$, let $F_{\le j}:=(u,\alpha),(v_1,c_1),\ldots,(v_j,c_j)$ denote its prefix through $v_j$. We call $v_j$ the \defn{terminal leaf} of either prefix. A \defn{fan cycle} at $u$ is a sequence of distinct neighbors $w_1,\ldots,w_r$ of $u$, with $r\ge2$, such that $\operatorname{succ}_u(w_i)=w_{i+1}$ for $1\le i<r$ and $\operatorname{succ}_u(w_r)=w_1$.

Let $F=(u,\alpha),(v_1,c_1),\ldots,(v_k,c_k)$ be a nontrivial c-fan. By condition~(iv), its terminal color satisfies $c_k=c_j$ for some $j<k$. This index is unique because $c_1,\ldots,c_{k-1}$ are the colors of distinct edges incident to $u$ and $\chi$ is proper. Moreover, $c_k$ is missing at $v_k$ and therefore differs from $\chi(u,v_k)=c_{k-1}$, implying that $j\le k-2$. Since $\chi(u,v_{j+1})=c_j=c_k$, the successor of $v_k$ is $v_{j+1}$, and hence the leaves $v_{j+1},\ldots,v_k$ form a fan cycle. We call $F_{\le j}$ the \defn{short prefix} of $F$ and $F$ itself its \defn{long prefix}. Their terminal leaves $v_j$ and $v_k$ share the same designated missing color $c_j=c_k=\psi(F)$, which is the color of the edge $(u,v_{j+1})$.

To \defn{rotate} a fan trail $T=(v_1,\ldots,v_k)$ at $u$, the algorithm shifts the colors of its edges one position toward $v_1$ by simultaneously setting $\chi(u,v_i)\leftarrow\varphi(v_i)=\chi(u,v_{i+1})$ for $1\le i<k$ and $\chi(u,v_k)\leftarrow\bot$. Thus, the uncolored edge moves from $(u,v_1)$ to $(u,v_k)$ while remaining assigned to $u$. Similarly, rotating a prefix $F_{\le j}$ of a c-fan means rotating the fan trail $(v_1,\ldots,v_j)$, thereby assigning color $c_i$ to $(u,v_i)$ for $1\le i<j$ and leaving $(u,v_j)$ uncolored.

\begin{lemma}[Rotations]\label{lem:rotation}
Let $\mathcal{T}$ be a set of fan trails such that trails at the same center have disjoint leaf sets, and trails at different centers are vertex-disjoint, including their centers. Rotating all trails in $\mathcal{T}$ simultaneously keeps $\chi$ proper and preserves the set of incident colors at each center of a trail in $\mathcal{T}$. Given indexed leaf records with the corresponding edge indices and the terminal position of each rotated trail, this takes $O(N)$ work and $O(1)$ span, where $N$ is the total number of leaves.
\end{lemma}

Fineman and Mohammadi~\cite[Lemma~10]{FM26} handle the simultaneous rotation and coloring of pairwise vertex-disjoint trivial c-fans. Their rotation argument also applies to fan trails, including prefixes of c-fans, when the terminal edge is left uncolored. The argument extends to trails at a common center with disjoint leaf sets, since their rotations change disjoint edges and move disjoint sets of colors at the center. Along each trail the rotation permutes the colors of the edges from the center to the leaves and the single uncolored position. Each leaf processor compares its position with the chosen terminal position and writes only the color of its own edge to the center, using the designation recorded before rotation. A leaf may itself be the center of an uncolored edge outside the rotated trails, and its incident color set may change. After rotating a trail, its terminal leaf $v_k$ still misses $\varphi(v_k)$, and $(u,v_k)$ is uncolored. For a trivial c-fan, its terminal color is also missing at $u$, so $(u,v_k)$ can be colored with that color. To color several trivial c-fans at the same center simultaneously, their terminal colors must be distinct.

\begin{definition}[t-fan]\label{def:t-fan}
A \defn{t-fan}, or \defn{twin fan}, at $u$ is a pair $\hat{F}=\{T_1,T_2\}$ of fan trails at $u$ with $T_1\cap T_2=\emptyset$, whose terminal leaves $t_1$ and $t_2$ have a common successor $w\notin T_1\cup T_2$. Its \defn{terminal color} is $\psi(\hat{F}):=\varphi(t_1)=\varphi(t_2)=\chi(u,w)$, the color of the edge $(u,w)$. Rotating $\hat{F}$ means rotating both $T_1$ and $T_2$.
\end{definition}

In our construction, $T_1$ and $T_2$ are prefixes of two longer fan trails that would both continue through $w$, and the t-fan stops both of them just before $w$. Giliberti et al.~\cite{GHY26} use the same structure under the name \emph{two-blank choice}. Rotating a t-fan turns its two terminal edges into a u-fan. The term u-fan, short for ``uncolored fan'', was introduced by Gabow et al.~\cite{GNKLT85} and later used by others such as~\cite{Sin19,near-linear-time}. We use the two-leaf definition of Assadi et al.~\cite{near-linear-time}.

\begin{definition}[u-fan]\label{def:u-fan}
A \defn{u-fan} is a tuple $(u,t_1,t_2,\alpha,\beta)$ of distinct vertices $u,t_1,t_2$ and distinct colors $\alpha,\beta$ such that $(u,t_1)$ and $(u,t_2)$ are uncolored, $\alpha\in\operatorname{miss}_\chi(u)$, and $\beta\in\operatorname{miss}_\chi(t_1)\cap\operatorname{miss}_\chi(t_2)$.
\end{definition}

Let $\alpha\in\operatorname{miss}_\chi(u)$. By Lemma~\ref{lem:rotation}, rotating a t-fan $\hat{F}=\{T_1,T_2\}$ yields the u-fan $(u,t_1,t_2,\alpha,\psi(\hat{F}))$. Both terminal edges become uncolored, both terminal leaves still miss $\psi(\hat{F})$, and $u$ still misses $\alpha$, while $u$ still has an edge colored $\psi(\hat{F})$, so $\psi(\hat{F})\ne\alpha$. Thus, a t-fan is the form of a u-fan before rotation. The t-fan records the two trails, and the u-fan records the two resulting uncolored edges and their missing colors. Let $\chi'$ denote the coloring after the rotation and let $\beta=\psi(\hat{F})$. In the resulting u-fan, at most one of $t_1$ and $t_2$ lies in $K_{\chi'}(\{\alpha,\beta\},u)$. Each of $u$, $t_1$, and $t_2$ misses $\alpha$ or $\beta$, so each is an endpoint of its component or isolated in it, and if $u$ is not isolated, it is one endpoint of a path with only one other endpoint. If it is isolated, neither leaf is in its component. Giliberti et al.~\cite{GHY26} do not use the term u-fan, but their argument for two-blank choices is exactly this property of the u-fan obtained by rotating a t-fan.

To color many uncolored edges at the same center in parallel, Giliberti et al.~\cite{GHY26} introduced the following notion under the name \emph{choice}. For concreteness, we define it in our terminology as follows.

\begin{definition}[Fan option]\label{def:fan-option}
A \defn{fan option} at $u$ is either a c-fan $\hat{F}=F$ or a t-fan $\hat{F}=\{T_1,T_2\}$. Its leaf set is $L(\hat{F}):=L(F)$ or $L(\hat{F}):=T_1\cup T_2$, respectively, and $V(\hat{F}):=\{u\}\cup L(\hat{F})$. Its terminal color is $\psi(\hat{F})$. Its \defn{candidate terminal leaves} are the terminal leaf $v_k$ of a trivial c-fan, the terminal leaves $v_j$ and $v_k$ of the short and long prefixes of a nontrivial c-fan, and the terminal leaves $t_1$ and $t_2$ of a t-fan.
\end{definition}

Rotating a fan option means rotating a trivial c-fan, one of the two prefixes of a nontrivial c-fan, or both trails of a t-fan. The rotated trails consist of leaves in $L(\hat{F})$, so Lemma~\ref{lem:rotation} applies to any set of options whose leaf sets are pairwise disjoint at each center and which are vertex-disjoint, including their centers, across different centers. For a nontrivial c-fan, the algorithm decides which prefix to rotate only after the options have been chosen, so $L(\hat{F})$ contains the whole long prefix.

For a fan option $\hat{F}$ at $u$, we choose a color $\alpha_{\hat{F}}\in\operatorname{miss}_\chi(u)$. For a trivial c-fan, $\alpha_{\hat{F}}:=\psi(\hat{F})$, which is missing at $u$. After the rotation, its uncolored edge is colored with this color directly, without an alternating path. For a nontrivial c-fan or a t-fan, the \defn{required pair} of $\hat{F}$ is the ordered pair $\pi_{\hat{F}}:=(\alpha_{\hat{F}},\psi(\hat{F}))$. Its two colors are distinct, since $\alpha_{\hat{F}}$ is missing at $u$, while $u$ has an edge colored $\psi(\hat{F})$. Our definition of the required pair for nontrivial c-fans follows that of Fineman and Mohammadi~\cite[Definition~7]{FM26}, except that we allow $\alpha_{\hat{F}}$ to be any color missing at $u$. We extend this definition to t-fans as well.

\begin{definition}[Usable terminal leaf]\label{def:usable}
Let $\hat{F}$ be a nontrivial c-fan or a t-fan at $u$ with required pair $(\alpha,\beta)$. Let $\chi'$ denote the coloring after the chosen rotation of $\hat{F}$, and suppose that $\alpha$ is still missing at $u$. A candidate terminal leaf $t$ is \defn{usable} if $(u,t)$ is uncolored, $t$ misses $\beta$, and $t\notin K_{\chi'}(\{\alpha,\beta\},u)$.
\end{definition}

Every nontrivial c-fan and every t-fan admits a rotation after which one of its candidate terminal leaves is usable. Let $(\alpha,\beta)$ be the required pair of the option, and let $\chi$ and $\chi'$ denote the colorings before and after the chosen rotation, respectively. For a t-fan, rotating both trails produces a u-fan, and at most one of its two terminal leaves lies in $K_{\chi'}(\{\alpha,\beta\},u)$ by the standard activation argument for u-fans~\cite{GNKLT85,Sin19,near-linear-time}. Now consider a nontrivial c-fan $F$ with terminal color $\beta=\psi(F)$. If $v_j$ lies outside $K_\chi(\{\alpha,\beta\},u)$ before rotation, then rotating the short prefix makes $v_j$ usable, since it leaves the two-color graph unchanged. Otherwise, this component is a path from $u$ to $v_j$ starting with $(u,v_{j+1})$. Rotating the long prefix replaces $(u,v_{j+1})$ by $(u,v_j)$ in the two-color graph, preserving the vertex set of the path. Since $v_k$ misses $\beta$ and is distinct from both endpoints, it lies outside this path and is therefore usable after the long rotation.

\paragraph{Parallel model.} We use the CREW PRAM model, which permits concurrent reads but requires exclusive writes, with $O(\log n)$-bit words and unit-cost operations on words. The \defn{work} is the total number of operations, and the \defn{span} is the length of the longest chain of dependent operations. Each processor can generate an independent uniformly random $O(\log n)$-bit word in $O(1)$ work and span. We use standard CREW primitives for sorting, prefix sums, reductions, and list ranking~\cite{Cole88,JaJa92}. We use $\log$ for the binary logarithm and $\ln$ for the natural logarithm. For every integer $x\ge2$, let $\ell_x=\lceil\log_2 x\rceil$. All arrays and batches of queries in our polynomial-work algorithms have size polynomial in $n$. For the quasipolynomial-size computations in Section~\ref{sec:faster-span}, we allow $O(\log^3 n)$-bit memory addresses and processor identifiers.

We also use standard deterministic CREW algorithms for finding maximal independent sets and maximal matchings and for computing determinants and adjugates of integer matrices. On inputs of polynomial size, these algorithms take polynomial work and $O(\log^2 n)$ span~\cite[Section~2.1]{CGHLLPY26}. Within the same bounds, we can invert a nonsingular integer matrix using its determinant and adjugate and compute matrix powers by repeated squaring for polynomially bounded nonnegative integer exponents. We use parallel arithmetic for numbers exceeding a single word and account for its cost. All intermediate numbers in these computations have polynomial bit length.

A bound holds \defn{with high probability} if, for every fixed $c>0$, it holds with probability at least $1-n^{-c}$, where the hidden constants may depend on $c$. We use the following concentration inequalities.

\begin{lemma}[Chernoff bounds]\label{lem:chernoff}
Let $X$ be a sum of independent random variables taking values in $[0,1]$, and let $\mu=\mathbb{E}[X]$. For every $0<\delta\le1$,
\[
\Pr[X\le(1-\delta)\mu]\le\exp\!\left(-\frac{\delta^2\mu}{2}\right),
\qquad
\Pr[X\ge(1+\delta)\mu]\le\exp\!\left(-\frac{\delta^2\mu}{3}\right).
\]
For $\delta\ge1$, we also have $\Pr[X\ge(1+\delta)\mu]\le\exp(-\delta\mu/3)$. In the lower-tail bound we may replace $\mu$ throughout by any nonnegative lower bound on $\mu$, and in the upper-tail bounds by any upper bound on $\mu$.
\end{lemma}

\begin{lemma}[Bounded differences inequality]\label{lem:bounded-differences}
Let $X_1,\ldots,X_k$ be independent random variables and let $Z=f(X_1,\ldots,X_k)$. Suppose that changing only $X_i$ changes $Z$ by at most $c_i$. Then, for every $t>0$,
\[
\Pr[|Z-\mathbb{E}[Z]|\ge t]\le2\exp\!\left(-\frac{2t^2}{\sum_i c_i^2}\right).
\]
In particular, for independent uniform signs $\sigma_i\in\{-1,1\}$ and real coefficients $a_i$, taking $c_i=2|a_i|$ gives
\[
\Pr\left[\left|\sum_i a_i\sigma_i\right|\ge t\right]\le2\exp\!\left(-\frac{t^2}{2\sum_i a_i^2}\right).
\]
If a denominator is zero, the corresponding probability is zero.
\end{lemma}

\paragraph{Limited independence and small bias.} A collection of random variables is \defn{$k$-wise independent} if every subset of at most $k$ variables is mutually independent. Thus, for bounded random variables, every polynomial of degree at most $k$ has the same expectation as under full independence with the same marginal distributions, since each monomial involves at most $k$ distinct variables.

A distribution on signs $\sigma_1,\ldots,\sigma_N\in\{-1,1\}$ has \defn{bias at most $\varepsilon$} if, for every nonempty $I\subseteq[N]$,
\[
\left|\Pr\left[\prod_{i\in I}\sigma_i=1\right]-\frac12\right|\le\varepsilon.
\]
Consequently, $\left|\mathbb{E}\left[\prod_{i\in I}\sigma_i\right]\right|\le2\varepsilon$. For $0<\varepsilon\le1$ with $N/\varepsilon$ polynomial in $n$, we can deterministically construct a polynomial-size list of sign vectors such that a uniformly chosen vector has bias at most $\varepsilon$, using polynomial work and $O(\log^2 n)$ span~\cite[Lemma~2.15]{CGHLLPY26}.

\paragraph{Parallel Lov\'asz local lemma.} Let $\mathcal{B}$ be a collection of bad events determined by independent random variables. The \defn{dependency graph} has one vertex per event, with two distinct events adjacent if they share a variable. For each event $B$, let $\Gamma(B)$ consist of $B$ and its neighbors in this graph. In both versions below, the numbers of variables and events are polynomial in $n$.

\begin{lemma}[Parallel resampling {\cite[Lemma~2.13]{CGHLLPY26}}]\label{lem:parallel-lll}
Suppose that the dependency graph has maximum degree at most $d\ge1$ and that each bad event has probability at most $1/(2e(d+1))$. Initially, sample the variables independently. In each round, choose a maximal independent set in the subgraph induced by the currently violated events and independently resample all variables of the selected events from their original distributions. With high probability, $O(\log n)$ rounds suffice to avoid all bad events.
\end{lemma}

\begin{lemma}[Deterministic parallel Lov\'asz local lemma, adapted from {\cite{Harris23}}]\label{lem:det-lll}
Suppose that the variables are independent uniform symbols from an alphabet of polynomial size. Omit impossible events. Suppose each remaining event $B$ is tested by an explicitly given deterministic automaton of polynomial size using at most $1/\Pr[B]$ states. The automata read the variables in a common fixed order, and their transitions may depend on the position. If, for every $B\in\mathcal{B}$,
\[
\sum_{A\in\Gamma(B)}\sqrt{\Pr[A]}\le\frac14,
\]
then a deterministic CREW algorithm finds an assignment avoiding all bad events using polynomial work and $O(\log^2 n(\log\log n)^{O(1)})$ span.
\end{lemma}

\paragraph{Multigraphs.} Although the input graph is simple, some of our auxiliary graphs are loopless multigraphs. Parallel edges have distinct identifiers and count separately in degrees and edge counts. Let $\operatorname{mult}_H(u,v)$ denote the number of edges joining $u$ and $v$ in $H$. Each neighbor occurs only once in $N_H(v)$. For $X\subseteq V(H)$, let $\partial_H X$ denote the set of edges with exactly one endpoint in $X$. Contracting $X$ replaces its vertices by a single vertex, removes the resulting loops, and preserves all parallel edges.

Our definitions of proper partial colorings, missing colors, and alternating components extend to multigraphs with an arbitrary palette $\Gamma$ of $q$ colors. We use $\chi(e)$ to distinguish parallel edges. A color is missing at $v$ if no edge incident to $v$ has that color. Lemmas~\ref{lem:degree-two}--\ref{lem:parallel-flips} still apply, with the possibility that two parallel edges form a cycle of length two.

A vertex may maintain a list of distinct designated missing colors. When flipping a component of colors $\alpha$ and $\beta$, we also exchange $\alpha$ and $\beta$ in the lists of all its vertices, preserving the validity and distinctness of the designated missing colors, including when the component is an isolated vertex~\cite[Lemma~2.1]{CGHLLPY26}.

We use the following procedure of Chae et al.~\cite{CGHLLPY26} in Sections~\ref{sec:det-low} and~\ref{sec:faster-span}.

\begin{lemma}[Multi-center completion {\cite[Lemma~B.6]{CGHLLPY26}}]\label{lem:multi-center}
Let $H$ be a loopless multigraph of maximum degree at most $q-1$ with a proper partial coloring from a palette of $q\ge2$ colors. Suppose that $H$ and the palette have polynomial size. Let $S\subseteq V(H)$ meet every uncolored edge, and suppose that $\deg_H(v)+\operatorname{mult}_H(s,v)\le q$ for every $s\in S$ and every $v\in N_H(s)$. Let
\[
d_{\mathrm{ctr}}=\max_{v\in V(H)}\sum_{s\in S}\operatorname{mult}_H(s,v).
\]
The procedure may recolor previously colored edges. It completes the coloring on CREW using polynomial work and $O(q\log q\,(d_{\mathrm{ctr}}+\log q)\log n)$ phases. Each phase takes $O(\log q\log n)$ span with high probability in the randomized algorithm and $O(\log q\log^2 n)$ span in the deterministic algorithm.
\end{lemma}

In this procedure, an uncolored edge with both endpoints in $S$ contributes to the number of uncolored incidences at both centers. The parameter $d_{\mathrm{ctr}}$ counts incidences to centers regardless of whether the edges are colored. For each center $s$ and neighbor $v$, the parallel edges joining $s$ to $v$ receive distinct designated missing colors from the list at $v$. Since $v$ misses at least $q-\deg_H(v)$ colors, the degree-plus-multiplicity condition guarantees enough such colors for each center. Different centers may reuse the same list at $v$.

\paragraph{Weighted perfect matching.} A perfect matching covers each vertex exactly once. We use the following parallel algorithms to find a perfect matching of maximum total weight.

\begin{lemma}[Weighted perfect matching {\cite[Lemmas~2.6--2.7]{CGHLLPY26}}]\label{lem:wpm}
Let $H$ be a simple graph of polynomial size with nonnegative, polynomially bounded integer edge weights. If $H$ admits a perfect matching, a maximum-weight perfect matching can be computed on CREW with the following bounds.
\begin{enumerate}[label=(\roman*),itemsep=1pt]
\item The randomized algorithm of Mulmuley et al.~\cite{MVV87} uses polynomial work and $O(\log^2 n)$ span, succeeding with high probability after parallel repetition.
\item The deterministic algorithm of Svensson and Tarnawski uses $n^{O(\log^2 n)}$ work and $O(\log^3 n)$ span.
\end{enumerate}
\end{lemma}

Each randomized trial returns a maximum-weight perfect matching with probability at least $1/2$. We run $O(\log n)$ independent trials in parallel and keep the heaviest returned perfect matching. Setting all edge weights to zero gives the same bounds for finding an arbitrary perfect matching.

\paragraph{Matrix notation.} For a real matrix $A$, let $\|A\|$ denote its spectral norm. For a square matrix $A$, let $\operatorname{tr}(A)$ denote its trace. For symmetric matrices $A$ and $B$ of the same order, we use $A\preceq B$ if $B-A$ is positive semidefinite, that is, if $x^\top Ax\le x^\top Bx$ for every vector $x$. Let $I$ denote the identity matrix of the appropriate order. The \defn{symmetric dilation} of a rectangular matrix $A$ is
\[
\begin{pmatrix}
0&A\\
A^\top&0
\end{pmatrix},
\]
whose spectral norm equals $\|A\|$. For a random variable $X$ and $r\ge1$, let $\|X\|_r=(\mathbb{E}[|X|^r])^{1/r}$.

\paragraph{Grounded Laplacians.} The Laplacian $\mathcal{L}$ of a multigraph $H$ is the symmetric matrix satisfying
\[
x^\top\mathcal{L}x=\sum_{(u,v)\in E(H)}(x_u-x_v)^2
\]
for every vector $x$, counting parallel edges separately. Given a distinguished vertex $z$, we obtain the \defn{grounded Laplacian} by deleting the row and column of $\mathcal{L}$ corresponding to $z$. Equivalently, its quadratic form is the same sum with $x_z=0$. Each edge contributes a positive semidefinite matrix, and the grounded Laplacian is positive definite if every vertex is connected to $z$.

\section{A Randomized Algorithm with Improved Work Bounds}\label{sec:algorithm}

Our algorithm follows the recursive framework of Giliberti et al.~\cite[Section~4.1]{GHY26}. In each call, it deletes a small set of vertices $S$, splits the remaining edges into two subgraphs, and colors these subgraphs recursively using disjoint subpalettes. It then puts the vertices of $S$ back and colors their incident edges. Giliberti et al. reinsert the vertices of $S$ one at a time or one independent class at a time. Our multi-center procedure reinserts all of $S$ at once, including adjacent centers. Our algorithms use randomization and more efficient parallel implementations to substantially reduce the work and logarithmic factors in the span.

Consider a call on a nonempty graph $H$, where $m_H=|E(H)|$. At the beginning of the call, our algorithm sets $D:=\Delta(H)$, so $D\le m_H$, and uses the first $D+1$ colors of the inherited palette, which we identify locally with $[D+1]$. Both $D$ and $m_H$ remain fixed throughout this call. If $D\le1$, our algorithm colors all edges directly with one color. Otherwise, on each attempt the algorithm includes each nonisolated vertex in $S$ independently with probability $\Theta(\min\{1,\log n/D\})$. The algorithm tests the three conditions in Lemma~\ref{lem:deletion} and repeats with fresh independent randomness until all three hold. The accepted set then always satisfies $|S|=O((n/D)\log n)$ and $\Delta(H-S)\le D-2$, and every vertex has $O(\log n)$ neighbors in $S$. With high probability, a constant number of attempts suffices. It then partitions the edges of $H-S$ into two subgraphs $H_1$ and $H_2$. Let $D_i=\Delta(H_i)$ for $i\in\{1,2\}$. The partition guarantees $D_i\le\lfloor D/2\rfloor$ and $(D_1+1)+(D_2+1)\le D+1$. Consequently, it can allocate disjoint subpalettes of sizes $D_1+1$ and $D_2+1$ to the two recursive calls, which run in parallel. Their colorings together give a proper partial coloring of $H$, with exactly the edges incident to $S$ left uncolored for now. Algorithm~\ref{alg:recursive-coloring} gives the pseudocode for our complete recursive algorithm. In Section~\ref{sec:delete} we analyze the sampling and verification of $S$, and in Section~\ref{sec:split} the partitioning. 

\begin{algorithm}[t]
\caption{Edge-coloring algorithm}
\label{alg:recursive-coloring}
\begin{algorithmic}[1]
\REQUIRE A graph $H$ with an inherited palette of at least $\Delta(H)+1$ colors.
\ENSURE A proper edge coloring of $H$ using colors from the inherited palette.
\IF{$E(H)=\emptyset$}
\RETURN the empty coloring.
\ENDIF
\STATE Set $D:=\Delta(H)$ and identify the first $D+1$ colors with $[D+1]$.
\IF{$D\le1$}
\STATE Color every edge with the first color and \textbf{return}.
\ENDIF
\STATE \textbf{Step 1.} Sample $S$ independently on each attempt until it passes all three checks in Section~\ref{sec:delete}.
\STATE \textbf{Step 2.} Split $E(H-S)$ into $E(H_1)$ and $E(H_2)$ as in Section~\ref{sec:split}.
\STATE Set $D_1:=\Delta(H_1)$ and $D_2:=\Delta(H_2)$.
\STATE Allocate disjoint subpalettes of sizes $D_1+1$ and $D_2+1$ to $H_1$ and $H_2$.
\STATE Recursively color the nonempty child graphs in parallel.
\STATE Combine the two colorings to obtain a proper coloring of $H-S$.
\STATE \textbf{Step 3.}
\IF{$D>\sqrt{n}$}
\STATE Reinsert $S$ and color the edges incident to $S$ using $\proc{OneStar}(H,S)$ \hfill(Section~\ref{sec:one-star}).
\ELSE
\STATE Reinsert $S$ and color the edges incident to $S$ using $\proc{AllStars}(H,S)$ \hfill(Section~\ref{sec:all-stars}).
\ENDIF
\STATE \textbf{return} the coloring.
\end{algorithmic}
\end{algorithm}

\subsection{Deleting vertices}\label{sec:delete}

Consider a call on $H$ with $D=\Delta(H)\ge2$. Our algorithm randomly samples a small set $S$ so that deleting $S$ reduces the maximum degree by at least two, while every vertex has few neighbors in $S$. Fix an integer constant $c'\ge80$. Let $p$ be the smallest power of $1/2$ that is at least $\min\{1,c'\ell_n/D\}$. Then our algorithm includes each nonisolated vertex in $S$ independently with probability $p$. It accepts $S$ exactly when all three checks below pass. After any rejection it repeats the sampling with fresh independent randomness. Giliberti et al.~\cite{GHY26} compute such a set deterministically using $O(n^2D\log^{13}n)$ work and $O(\log^{13}n)$ span. Our randomized algorithm is simpler and faster, using $O(m_H\log n)$ work and $O(\log n)$ span, with high probability, and gives the smaller bounds $|S|=O((n/D)\log n)$ and $O(\log n)$ neighbors in $S$ per vertex, compared with their $O((n/D)\log^3n)$ and $O(\log^3n)$.

\begin{lemma}[Deleting vertices]\label{lem:deletion}
For any fixed integer constant $c'\ge80$, every set $S\subseteq V_+(H)$ returned by the randomized CREW procedure described above satisfies the following three conditions.
\begin{enumerate}[itemsep=1pt]
\item $\Delta(H-S)\le D-2$.
\item $|S|\le4c'(n/D)\ell_n$.
\item Every vertex has at most $4c'\ell_n$ neighbors in $S$.
\end{enumerate}
For every fixed $c>0$, with probability at least $1-n^{-c}$, the procedure takes at most $\lceil c/2\rceil$ attempts and uses $O(m_H\log n)$ work and $O(\log n)$ span.
\end{lemma}

\begin{proof}
\textit{One attempt.} Let $a>0$ satisfy $c'\ge16(a+3)$. We first show that a single attempt fails at least one check with probability at most $n^{-a}$. We use $\ell_n\ge\ln n$ throughout the proof. If $p=1$, then $D<2c'\ell_n$ and our algorithm selects every nonisolated vertex. Thus, $H-S$ has no edges, $|S|\le n\le4c'(n/D)\ell_n$, and every vertex has at most $D<2c'\ell_n$ neighbors in $S$. All three conditions therefore hold deterministically.

Now suppose $p<1$. By the choice of $p$, we have $c'\ell_n/D\le p<2c'\ell_n/D$. For a vertex $v$, let $X_v:=|N_H(v)\cap S|$ denote the number of neighbors of $v$ that belong to $S$. Since each of the $\deg_H(v)$ neighbors of $v$ belongs to $S$ independently with probability $p$, we have $\mathbb{E}[X_v]=p\deg_H(v)$. Fix a vertex $v$ with $\deg_H(v)\ge D-1$, and let $\mu=\mathbb{E}[X_v]$. Since $p\ge c'\ell_n/D$ and $D\ge2$, we have $\mu=p\deg_H(v)\ge(c'/2)\ell_n$. Our choice of $c'$ ensures $\mu\ge4$, so $X_v<2$ implies $X_v\le\mu/2$. Applying Lemma~\ref{lem:chernoff} with $\delta=1/2$ gives
\[
\Pr[X_v<2]
\le \Pr[X_v\le\mu/2]
\le e^{-\mu/8}
\le e^{-c'\ell_n/16}
\le n^{-c'/16}
\le n^{-(a+3)}.
\]
A union bound over at most $n$ vertices shows that, with probability at least $1-n^{-(a+2)}$, every vertex of degree at least $D-1$ has at least two neighbors in $S$. Every such vertex remaining in $H-S$ loses at least two incident edges, while vertices of degree at most $D-2$ already satisfy the desired bound. Hence, $\Delta(H-S)\le D-2$ with probability at least $1-n^{-(a+2)}$.

For the second condition, $|S|$ is a sum of at most $n$ independent Bernoulli variables of parameter $p$. For the analysis only, suppose that we sample all $n$ original vertices independently with probability $p$ and include in $S$ only the sampled vertices that are nonisolated in $H$. Let $Z$ denote the total number of sampled vertices. Then $|S|\le Z$ and $\mathbb{E}[Z]=np$. Since $c'(n/D)\ell_n\le np\le2c'(n/D)\ell_n$, applying Lemma~\ref{lem:chernoff} with $\delta=1$ gives
\[
\Pr[|S|>4c'(n/D)\ell_n]
\le \Pr[Z\ge2np]
\le e^{-np/3}
\le n^{-c'n/(3D)}
\le n^{-c'/3}
\le n^{-(a+3)},
\]
where the last two inequalities use $n/D\ge1$ and $c'\ge16(a+3)$. Hence, $|S|\le4c'(n/D)\ell_n$ with probability at least $1-n^{-(a+3)}$.

For the third condition, fix a vertex $v$. Since $v$ has at most $D$ neighbors, suppose, again only for the analysis, that we add independent sampling decisions, each with probability $p$, until there are exactly $D$ decisions. Let $Y$ count the total number of successes, including the sampled neighbors of $v$. Then $X_v\le Y$ and $\mathbb{E}[Y]=Dp$. Since $c'\ell_n\le Dp\le2c'\ell_n$, applying Lemma~\ref{lem:chernoff} with $\delta=1$ gives
\[
\Pr[X_v>4c'\ell_n]
\le \Pr[Y\ge2Dp]
\le e^{-Dp/3}
\le n^{-c'/3}
\le n^{-(a+3)},
\]
where the last inequality uses $c'\ge16(a+3)$. A union bound over at most $n$ vertices shows that every vertex has at most $4c'\ell_n$ neighbors in $S$ with probability at least $1-n^{-(a+2)}$. Combining the three bounds, the probability that any condition fails is at most $2n^{-(a+2)}+n^{-(a+3)}\le n^{-a}$.

\textit{Verification and cost per attempt.} There are at most $2m_H$ nonisolated vertices. If $c'\ell_n\ge D$, let $p=1$. Otherwise, let $j$ be the largest nonnegative integer satisfying $2^jc'\ell_n\le D$ and let $p=2^{-j}$. Our algorithm finds $j$ by testing the $O(\log n)$ possible exponents in parallel and taking the largest feasible one. Since $p$ is a power of $1/2$, each sampling decision can be generated exactly using $O(\log n)$ independent random bits and a parallel reduction. Sampling therefore takes $O(m_H\log n)$ work and $O(\log n)$ span. Our algorithm computes $|S|$ and all counts $|N_H(v)\cap S|$ using parallel sums over the represented vertices and adjacency lists. It checks the size bound using $D|S|\le4c'n\ell_n$ and the degree condition using $\deg_{H-S}(v)=\deg_H(v)-|N_H(v)\cap S|$ for $v\notin S$. Isolated vertices require no computation. These checks and the compaction of the remaining edges take $O(m_H)$ work and $O(\log n)$ span using standard CREW primitives~\cite{JaJa92}. Our algorithm returns $S$ only after checking that all three conditions hold, so every returned set satisfies them.

\textit{Total cost through acceptance.} Since $c'\ge80=16(2+3)$, we can take $a=2$, so one attempt fails with probability at most $n^{-2}$. Let $T$ count all attempts up to and including the first acceptance. For each integer $b\ge1$, the event $T>b$ means that all of the first $b$ attempts fail. Since each attempt uses fresh independent randomness on the same input, $\Pr[T>b]\le(n^{-2})^b=n^{-2b}$. This tends to zero as $b$ grows, so the procedure terminates with probability~$1$. For any fixed target exponent $c>0$, let $b=\lceil c/2\rceil$. Then $2b\ge c$, so with probability at least $1-n^{-c}$ the total work and span are at most $b$ times the respective per-attempt bounds. The procedure continues sampling until all three conditions are satisfied, guaranteeing that every returned set is valid regardless of the number of attempts. Moreover, since successive attempts are independent and each fails with probability at most $n^{-2}$, the expected number of attempts is at most $1/(1-n^{-2})=O(1)$. Consequently, the expected work and span are $O(m_H\log n)$ and $O(\log n)$, respectively.
\end{proof}

\subsection{Splitting the remaining graph}\label{sec:split}

Our algorithm uses a standard Euler-tour splitting technique, with related constructions appearing in prior edge-coloring algorithms~\cite{GNKLT85,Sin19,EK26,FM26}. Specifically, we use the auxiliary-vertex construction and degree bounds described by Giliberti et al.~\cite[Section~4.1 and Lemma~4.2]{GHY26}. If $H-S$ has odd-degree vertices, the algorithm adds one auxiliary vertex adjacent to all of them. The number of odd-degree vertices is even, so the auxiliary vertex also has even degree. It then computes an Euler tour of each component containing edges and assigns its edges alternately red and blue, starting with red. The tour containing the auxiliary vertex starts there. Finally, it removes the auxiliary vertex and its incident edges. Let $H_1$ and $H_2$ be the subgraphs formed by the remaining red and blue edges, respectively.

\begin{lemma}[Splitting the remaining graph]\label{lem:split}
Let $S\subseteq V_+(H)$ satisfy $\Delta(H-S)\le D-2$. There exists a deterministic CREW algorithm that partitions $E(H-S)$ into $E(H_1)$ and $E(H_2)$ using $O(m_H\log^2 n)$ work and $O(\log^2 n)$ span. Let $D'=\Delta(H-S)$ and $D_i=\Delta(H_i)$ for $i\in\{1,2\}$. Then $D_1\le\lfloor D'/2\rfloor+1$ and $D_2\le\lceil D'/2\rceil$. Consequently, $D_i\le\lfloor D/2\rfloor$ for both subgraphs, and $(D_1+1)+(D_2+1)\le D+1$.
\end{lemma}

\begin{proof}
Along a closed tour, consecutive edges receive different colors, so each visit to a vertex contributes one red and one blue edge, except that the first and last edges of an odd-length tour are both red. Hence, in the augmented graph, every vertex has equally many red and blue edges, except the starting vertex of an odd-length tour, which has two more red than blue edges. A vertex $v$ of odd degree in $H-S$ lies on the tour through the auxiliary vertex, which starts there, so $v$ is balanced in the augmented graph. After removing its auxiliary edge, it has at most $\lceil\deg_{H-S}(v)/2\rceil\le\lceil D'/2\rceil$ edges of each color. A vertex $v$ of even degree in $H-S$ has at most $\deg_{H-S}(v)/2+1\le\lfloor D'/2\rfloor+1$ red edges and at most $\deg_{H-S}(v)/2\le\lfloor D'/2\rfloor$ blue edges. Since $\lceil D'/2\rceil\le\lfloor D'/2\rfloor+1$, we obtain $D_1\le\lfloor D'/2\rfloor+1$ and $D_2\le\lceil D'/2\rceil$, as in Giliberti et al.~\cite[Lemma~4.2]{GHY26}. Using $D'\le D-2$, we get $D_1\le\lfloor(D-2)/2\rfloor+1=\lfloor D/2\rfloor$ and $D_2\le\lceil(D-2)/2\rceil=\lceil D/2\rceil-1\le\lfloor D/2\rfloor$. Moreover, $D_1+D_2\le D'+1$, so $(D_1+1)+(D_2+1)\le D'+3\le D+1$.

For the implementation, the augmented graph has $O(m_H)$ edges and nonisolated vertices. Assign distinct identifiers to the added edges, disjoint from all original edge identifiers. First label the connected components containing edges. To see that this fits the budget, let each current nonisolated vertex select the incident edge of least identifier and point toward its other endpoint. A directed cycle of length at least three would force a cyclic strict decrease of edge identifiers. Both endpoints of a mutual pair select the same edge, even with parallel edges. Break each mutual pair by making the smaller endpoint a root. Use pointer doubling to find roots, contract the resulting trees, discard loops, and update the component labels of the original vertices, retaining finished components. Each contracted tree of active vertices has at least two vertices. Thus $O(\log n)$ phases suffice, each using sorting, segmented minima and pointer doubling on $O(m_H)$ records. This costs $O(m_H\log^2 n)$ work and $O(\log^2 n)$ span. Group incidences by component and run the Euler-tour algorithm in parallel on the nonempty components. Atallah and Vishkin~\cite{AV84} compute Euler tours in $O(m_H\log n)$ work and $O(\log n)$ span on CRCW, with $O(m_H)$ processors in total. We simulate each step on CREW by sorting write requests by address and processor identifier, then allowing only the first request for each address to write. Cole's sorting algorithm~\cite{Cole88} gives $O(m_H\log n)$ work and $O(\log n)$ span per simulated step, hence $O(m_H\log^2 n)$ work and $O(\log^2 n)$ span overall. Cutting the tours at the chosen starting points, ranking their edges, assigning colors by rank parity, and separating the two subgraphs fit within these bounds using standard CREW primitives~\cite{JaJa92}.
\end{proof}

Our algorithm therefore colors $H_1$ and $H_2$ recursively in parallel using disjoint subpalettes of sizes $D_1+1$ and $D_2+1$. Their union gives a proper coloring of $H-S$ using at most $D+1$ colors. Since the maximum degree at least halves in each recursive call and graphs of maximum degree at most one are colored directly, the recursion has depth $O(\log\Delta)$.

\section{Coloring the Stars}\label{sec:restore}

Like Giliberti et al.~\cite{GHY26}, our procedure $\proc{OneStar}(H,S)$, presented in Section~\ref{sec:one-star}, puts the vertices of $S$ back one at a time and colors each star in rounds before inserting the next vertex. However, unlike the multi-center procedure of Giliberti et al.~\cite{GHY26}, which partitions $S$ into independent sets and restores them one set at a time, our procedure $\proc{AllStars}(H,S)$, presented in Section~\ref{sec:all-stars}, reinserts all vertices of $S$ at once and processes fan options at multiple centers in parallel in each round. In both of our procedures, each round begins by randomizing the designated missing colors and constructing fan options. We first describe and analyze these two shared steps, then present the remaining steps and the analysis of each procedure.

Throughout the analysis of $\proc{OneStar}$ and $\proc{AllStars}$, let $\chi_0$ denote the partial coloring at the beginning of a round, $\chi$ the coloring after missing-color randomization and before any rotations, and $\chi'$ the coloring after all rotations and trivial-fan edge colorings, before the component flips in $\proc{OneStar}$ or the joint coloring in $\proc{AllStars}$. Since missing-color randomization preserves the set of uncolored edges, we have $U_{\chi_0}=U_\chi$ and $\lambda_{\chi_0}=\lambda_\chi$.

\subsection{Randomizing Missing Colors}\label{sec:randomize}

Our algorithm extends the \emph{Randomize Missing Colors} procedure of Fineman and Mohammadi~\cite[Section~4.1]{FM26} to all relevant vertices and the full palette $[D+1]$, even when $D+1$ is not a power of two. Their procedure randomizes designated missing colors within a power-of-two subpalette. To cover the full palette, we use two overlapping subpalettes, a construction also used by Giliberti et al.~\cite[Section~6.1]{GHY26} in their deterministic missing-color balancing procedure. However, our algorithm uses independent random component flips, substantially reducing the work and span, and needs a new randomized analysis of the resulting balance. We prove that when all current centers belong to the verified deletion set $S$, every color is designated at only $O(\log n)$ neighbors and $O(\log n)$ nearby centers of each center, with high probability. We first recall the procedure of Fineman and Mohammadi, then describe the two passes and prove these guarantees. The final designated colors need not be uniformly distributed over $[D+1]$.

\paragraph{Randomizing within one subpalette.} Fix a subpalette $\Gamma\subseteq[D+1]$ of size $2^b$, identify its colors with $b$-bit strings, and let $W$ be a set of vertices whose designated missing colors lie in $\Gamma$. In phase $i$, our algorithm pairs the colors whose bit strings differ only in bit $i$. Let $\eta$ denote the coloring at the beginning of phase $i$. For each $u\in W$, the algorithm queries $K_\eta(p,u)$ for the pair $p$ containing $\varphi(u)$. It tosses a fresh independent fair coin for each distinct queried pair-component combination. If the coin is $1$, it flips that component and changes the designated color of each querying vertex to the other color of $p$. Vertices querying the same component for the same pair share its coin. Note that at an isolated vertex, only the designated color changes.

\begin{lemma}[Randomization guarantees; adapted from {\cite[Lemmas~26--28 and Theorem~29]{FM26}}]\label{lem:randomize-missing}
After every phase, the coloring is proper, the set of uncolored edges is unchanged, and $\varphi(u)$ is missing at every $u\in W$. After all $b$ phases, $\varphi(u)$ is uniformly distributed on $\Gamma$ for every $u\in W$.
\end{lemma}

Fineman and Mohammadi state these guarantees for centers, but their argument applies to any set $W$ with valid designated missing colors. For each fixed vertex in $W$, conditional on all preceding phases, the fresh fair coin makes the current bit uniform while leaving all previously processed bits unchanged. Thus, its final designated color is uniform on $\Gamma$. The designated colors of different vertices need not be independent, since two vertices may share a component coin.

\begin{lemma}[CREW implementation; adapted from {\cite[Lemma~34]{FM26}}]\label{lem:randomize-missing-cost}
For $D\ge2$, given an indexed subpalette $\Gamma\subseteq[D+1]$ of size $2^b$ and a set $W$ of $O(m_H)$ vertices whose designated missing colors lie in $\Gamma$, the $b$ randomization phases take $O(m_H\log n\log D)$ work and $O(\log n\log D)$ span on CREW.
\end{lemma}

The CREW implementation uses Lemma~\ref{lem:batched-components} for component queries, including isolated vertices, and sorting to assign one coin per distinct queried component. The flips affect disjoint edge sets and therefore use exclusive writes. Each phase takes $O(m_H\log n)$ work and $O(\log n)$ span, giving the stated bounds over $b=O(\log D)$ phases.

\paragraph{Covering the full palette.} Let $b=\lfloor\log_2(D+1)\rfloor$. Our algorithm makes two passes, first with $\Gamma_1=[2^b]$ and then with $\Gamma_2=\{D+2-2^b,\ldots,D+1\}$. Both subpalettes contain $2^b>(D+1)/2$ colors, and their union is $[D+1]$. At the beginning of each pass, let $W$ contain all represented vertices whose current designated colors belong to that pass's subpalette. Our algorithm applies the procedure above to $W$, using fresh independent coins in each phase and pass. Designated colors outside the current subpalette remain unchanged and remain missing, since the pass recolors edges only with colors inside that subpalette. If $D+1$ is a power of two, then $\Gamma_1=\Gamma_2=[D+1]$, and our algorithm performs only one pass.

Our algorithm maintains designated colors at all nonisolated vertices of the original call graph $H$, including vertices that are isolated in the current colored subgraph. In $\proc{OneStar}$, vertices not yet inserted are treated as isolated during this procedure. Every vertex whose designated color matters, namely a center, a neighbor of a center, or a nearby center, is incident to an edge of $H$, so it is nonisolated in $H$ and has a record. Since each edge has two endpoints, $H$ has at most $2m_H$ nonisolated vertices, so there are only $O(m_H)$ vertex records, and the cost of the randomization depends on $m_H$ rather than $n$.

\paragraph{Bounding repeated designated colors.} Lemma~\ref{lem:randomize-missing} makes each designated color uniform on $\Gamma$, but this alone does not bound how many vertices of a set end up with the same color, since vertices that query the same component share its coin and therefore have dependent designated colors. This dependence is limited: each coin is shared by at most two vertices. In the subgraph formed by the two colors of a pair $p$, every vertex has degree at most two, so each component is a path, a cycle, or an isolated vertex. A vertex that queries $p$ misses one of these two colors, namely its designated color, so it has degree at most one in this subgraph. Hence it is an endpoint of a path or an isolated vertex, and each component has at most two such vertices. Note that Fineman and Mohammadi~\cite[Observation~25]{FM26} make the same observation for centers, and the argument applies unchanged to every querying vertex.

\begin{lemma}[Balance within one subpalette]\label{lem:subpalette-balance}
Consider one pass on $\Gamma$, where $|\Gamma|=2^b$. Fix a set $A\subseteq W$ and a color $\alpha\in\Gamma$ before the pass begins. After the pass, for every $t\ge0$,
\[
\Pr\!\left[|\{v\in A:\varphi(v)=\alpha\}|\ge\frac{2|A|}{2^b}+4t\right]\le e^{-t}.
\]
\end{lemma}

\begin{proof}
Let $X_i$ count the vertices of $A$ whose designated colors agree with $\alpha$ in the first $i$ bits after phase $i$. Order the bit positions by the order of the phases. Then $X_0=|A|$, and $X_b$ is the number of vertices of $A$ that finally designate $\alpha$. Earlier bits never change in later phases, so only the $X_{i-1}$ vertices already agreeing with $\alpha$ can contribute to $X_i$. Fix a phase $1\le i\le b$, and let $\mathcal{F}_{i-1}$ denote the outcomes of the coins tossed in phases $1,\ldots,i-1$. Condition on $\mathcal{F}_{i-1}$, and group the $X_{i-1}$ vertices according to the component coins they query in phase $i$. Each group contains at most two vertices, different groups use independent coins, and each vertex agrees with bit $i$ of $\alpha$ with probability $1/2$. For $z\ge1$, a singleton group's contribution to $\mathbb{E}[z^{X_i}\mid\mathcal{F}_{i-1}]$ is $(1+z)/2\le\sqrt{(1+z^2)/2}$. In a two-vertex group, the shared coin either always leaves exactly one of the two vertices agreeing with bit $i$ of $\alpha$, or makes both agree with probability $1/2$ and neither otherwise. Its contribution is therefore $z$ or $(1+z^2)/2$, and $z\le(1+z^2)/2$. Multiplying over the independent groups gives
\[
\mathbb{E}\bigl[z^{X_i}\bigm|\mathcal{F}_{i-1}\bigr]
\le \left(\frac{1+z^2}{2}\right)^{X_{i-1}/2}.
\]

We claim that for every integer $0\le i\le b$ and every $z\ge1$,
\[
\mathbb{E}[z^{X_i}]
\le \left(1+\frac{z^2-1}{2^i}\right)^{|A|/2}.
\]
For $i=0$, this holds with equality since $X_0=|A|$. For $1\le i\le b$, let $w=\sqrt{(1+z^2)/2}$, so that $w\ge1$ and $w^2-1=(z^2-1)/2$. Taking expectations in the conditional bound and applying the claim for $i-1$ at $w$ gives
\[
\mathbb{E}[z^{X_i}]
\le \mathbb{E}[w^{X_{i-1}}]
\le \left(1+\frac{w^2-1}{2^{i-1}}\right)^{|A|/2}
= \left(1+\frac{z^2-1}{2^i}\right)^{|A|/2}.
\]

Setting $i=b$ and $z=\sqrt{2}$, we obtain $\mathbb{E}[2^{X_b/2}]\le\exp(|A|/2^{b+1})$. Markov's inequality now gives
\[
\Pr\!\left[X_b\ge\frac{2|A|}{2^b}+4t\right]
\le \exp\!\left(\frac{|A|}{2^{b+1}}\right)2^{-|A|/2^b-2t}
\le e^{-t},
\]
since $2^{-|A|/2^b}\le e^{-|A|/2^{b+1}}$ and $2^{-2t}\le e^{-t}$, both because $\ln2\ge1/2$.
\end{proof}

\begin{lemma}[Balance over the full palette]\label{lem:missing-color-balance}
Fix a family of at most $n^{c_0}$ sets of represented vertices before the randomization begins, where $c_0$ is a fixed constant. For every fixed constant $c>0$, there exists a constant $c_1$, depending only on $c$ and $c_0$, such that, with probability at least $1-n^{-c}$, after the procedure every set $A$ in the family and every color $\alpha\in[D+1]$ satisfy
\[
|\{v\in A:\varphi(v)=\alpha\}|\le c_1\left(\frac{|A|}{D+1}+\log n\right).
\]
Moreover, the procedure always preserves properness, the set of uncolored edges, and the validity of all designated colors.
\end{lemma}

\begin{proof}
Fix a set $A$ in the family, a color $\alpha\in[D+1]$, and $t\ge0$. We show that the probability that at least $2|A|/2^b+4t$ vertices of $A$ finally designate $\alpha$ is at most $e^{-t}$. If $D+1=2^b$, our algorithm performs one pass on $\Gamma_1=[D+1]$, and the bound follows directly from Lemma~\ref{lem:subpalette-balance}. Otherwise, our algorithm first randomizes designated colors within $\Gamma_1$ and then within $\Gamma_2$, using fresh coins in the second pass. Since the two subpalettes overlap, the second pass may change some multiplicities obtained in the first pass. We therefore distinguish two cases: colors outside $\Gamma_2$ retain their first-pass bounds, while colors inside $\Gamma_2$ receive new bounds from the second pass.

If $\alpha\notin\Gamma_2$, then $\alpha\in\Gamma_1$, since the two subpalettes cover $[D+1]$. Apply Lemma~\ref{lem:subpalette-balance} to the set of vertices of $A$ whose designated colors initially belong to $\Gamma_1$. This set has at most $|A|$ vertices, so its threshold in that lemma is at most $2|A|/2^b+4t$, and vertices outside this set cannot acquire $\alpha$ during the first pass. Therefore, after the first pass, the multiplicity of $\alpha$ in $A$ is at least $2|A|/2^b+4t$ with probability at most $e^{-t}$. The second pass changes designated colors only within $\Gamma_2$, so no vertex changes its designation to or from $\alpha$. Thus, the same bound holds after both passes.

If $\alpha\in\Gamma_2$, condition on the entire first pass. The vertices of $A$ whose designated colors now belong to $\Gamma_2$ form a fixed set of size at most $|A|$. The second pass uses fresh independent coins, so Lemma~\ref{lem:subpalette-balance} applies to this set regardless of the coloring and designated colors produced by the first pass. Vertices outside this set retain designated colors outside $\Gamma_2$ and cannot acquire $\alpha$. Hence, the conditional probability that the final multiplicity of $\alpha$ in $A$ is at least $2|A|/2^b+4t$ is at most $e^{-t}$. This holds for every outcome of the first pass, so the unconditional probability is also at most $e^{-t}$.

Choose $t=(c+c_0+3)\ln n$. There are at most $n^{c_0}$ sets and at most $D+1\le n$ colors, so a union bound makes the probability of any failure at most $n^{c_0+1}e^{-t}=n^{-(c+2)}\le n^{-c}$. Since $2^b>(D+1)/2$ and $\ln n\le\log n$, taking $c_1=4(c+c_0+3)$ gives $2|A|/2^b+4t\le c_1(|A|/(D+1)+\log n)$, proving the balance guarantee.

Properness and preservation of the uncolored edges follow from Lemma~\ref{lem:randomize-missing}, applied to each pass. Designated colors updated during a pass remain missing by that lemma. Designated colors outside the pass's subpalette also remain missing, since the pass never recolors an edge with any of those colors.
\end{proof}

\paragraph{Neighbors and nearby centers.} Recall that the nearby centers of a center $u$ are the other centers at distance at most two from $u$ in $H$. Fix the history before the round's missing-color randomization and suppose that every current center belongs to the verified deletion set $S$ of Lemma~\ref{lem:deletion}. Since every vertex has at most $4c'\ell_n$ neighbors in $S$, the center $u$ and its at most $D$ neighbors together account for at most $4c'(D+1)\ell_n$ nearby centers of $u$. For each current center $u$, consider its neighborhood $N_H(u)$ and the set of its nearby centers. These at most $2n\le n^2$ sets are fixed before the randomization begins. Let $C=4(c+5)$ be the constant in Lemma~\ref{lem:missing-color-balance} for $c_0=2$. With probability at least $1-n^{-c}$, every color is designated at most $C(D/(D+1)+\log n)$ times in each neighborhood and at most $C(4c'\ell_n+\log n)$ times among the nearby centers of each center, simultaneously for all centers and colors. Since $\log n\le\ell_n$, both bounds are at most $(4c'+1)C\ell_n=O(\log n)$.

\begin{corollary}\label{cor:missing-color-balance}
Fix the history before a round's missing-color randomization, including the proper partial coloring and the assignment of uncolored edges. Suppose all current centers belong to a set $S\subseteq V_+(H)$ satisfying the three conditions of Lemma~\ref{lem:deletion}. In particular, each vertex has at most $4c'\ell_n$ neighbors in $S$. For every fixed $c>0$, let $c_1=4(4c'+1)(c+5)$. With conditional probability at least $1-n^{-c}$ over the fresh randomization, the following holds simultaneously for every current center $u$ and every color $\alpha\in[D+1]$. At most $c_1\ell_n$ neighbors of $u$ and at most $c_1\ell_n$ nearby centers of $u$ designate $\alpha$.
\end{corollary}

\paragraph{Work and span.} The two subpalettes are intervals of consecutive colors, so a color is indexed by a $b$-bit string after subtracting the first color of its subpalette. Each pass tracks at most $2m_H$ vertices and takes $O(m_H\log n\log D)$ work and $O(\log n\log D)$ span by Lemma~\ref{lem:randomize-missing-cost}, so the two passes together satisfy the same bounds. To choose the initial designated colors, our algorithm creates the pairs $(u,\gamma)$ and $(v,\gamma)$ for each colored edge $(u,v)$ with color $\gamma$, and sorts all pairs by vertex and then by color. The colors used at each vertex then appear consecutively in increasing order. Our algorithm computes each color's position within its vertex's list using segmented prefix sums. Since the coloring is proper, the smallest missing color is the first position $j$ whose color is not $j$, or one more than the length of the list if no such position exists. This color belongs to $[D+1]$ because the list has length at most $D$. A vertex with no colored incident edges receives designated color $1$. Sorting takes $O(m_H\log n)$ work and $O(\log n)$ span. The prefix sums and a parallel minimum over each vertex's list take $O(m_H)$ work and $O(\log n)$ span. All these costs fit within the bounds above since $D\ge2$.

\subsection{Constructing Fan Options}\label{sec:fan-options}

Given the current coloring and designated missing colors, our algorithm constructs a family of fan options at each center. We give a more efficient CREW implementation of the construction of Giliberti et al.~\cite[Section~6.1 and Lemma~6.2]{GHY26}, obtaining at least $d_u/3$ fan options with pairwise disjoint leaf sets at each center $u$.\footnote{Giliberti et al. refer to our fan options as choices, our designated missing colors as marks, and our terminal colors as terminal marks. Their direct choice ending at an exit corresponds to our trivial c-fan, whose terminal color is missing at the center. Their two-blank choice corresponds to our t-fan consisting of two leaf-disjoint trails that start at distinct sources and stop before a common successor. A nested fan corresponds to a nontrivial c-fan whose short and long prefixes end at distinct leaves. In the latter two cases, both terminal leaves designate the same color, which appears at the center.} Their implementation determines subtree source counts through reachability computations, and their stated construction bounds yield $O((D+1)^3\log^2 n)$ work and $O(\log^2 n)$ span per center. Our implementation obtains these counts from tree Euler tours and prefix sums, and performs the remaining steps using sorting, pointer doubling, and list ranking, which significantly reduces the cost to $O(\deg_H(u)\log n)$ work and $O(\log n)$ span per center.

\begin{lemma}[Fan-option construction]\label{lem:fan-options}
Given a proper partial coloring of $H$, adjacency lists of $H$ stored as arrays, valid designated missing colors, and the assignment of uncolored edges to centers, there exists a deterministic CREW algorithm that constructs at least $d_u/3$ fan options with pairwise disjoint leaf sets at each center $u$, using $O(\deg_H(u)\log n)$ work and $O(\log n)$ span per center. The options at all centers can be constructed simultaneously using $O(m_H\log n)$ work and $O(\log n)$ span. Each trail is returned as an indexed sequence; a nontrivial c-fan stores its long prefix together with the ending index of its short prefix.
\end{lemma}

\begin{proof}
Fix a center $u$ with $d_u>0$, and let $N=\deg_H(u)$. Centers with no assigned uncolored edges require no options. Our algorithm uses one local record for each neighbor of $u$ and implements the construction of Giliberti et al.~\cite[Section~6.1]{GHY26}, but much more efficiently than they do, through the following steps.

\textit{(1) Computing successors.} For every neighbor $v$, our algorithm finds $\operatorname{succ}_u(v)$ by matching the query $\varphi(v)$ against the colors of the colored edges incident to $u$. It does so by sorting the query records and colored-edge records by color. Properness guarantees that each query matches at most one colored edge. Within each equal-color group, a segmented computation distributes the unique colored-edge target, or a null value if none exists, to the query records. Successor pointers store indices in the $N$ local neighbor records of $u$. These pointers form a directed graph in which every vertex has at most one outgoing edge. Our algorithm marks exactly the $d_u$ sources defined by the assigned uncolored edges.

\textit{(2) Identifying cycles and trees.} Our algorithm uses pointer doubling to follow exactly $2^{\lceil\log_2 N\rceil}$ successor steps from every vertex, with an undefined successor remaining undefined. Every resulting non-null pointer ends on a fan cycle. Conversely, every cycle vertex appears among these targets, since following a fixed number of successor steps permutes the vertices of each cycle. Sorting the targets and removing duplicates therefore identifies exactly the cycle vertices. Our algorithm retains the original successor pointers and removes all cycle edges in a separate copy, obtaining a rooted forest. Its roots are the vertices with no original successor and the cycle vertices.

\textit{(3) Computing subtree source counts.} We attach the roots of the resulting forest to a temporary root and order each vertex's children by identifier. This ordering defines a tree Euler tour with $O(N)$ records, one entry and one exit record for each original vertex. We use list ranking to determine the positions of these records along the tour and compute prefix sums by assigning weight one to the entry record of each original source and zero to all other records. Since each subtree occupies a contiguous interval of the tour, we obtain its source count by subtracting the prefix sum immediately before its root's entry from the prefix sum at its exit~\cite{JaJa92}. Only original sources contribute to these counts, so cutting cycle edges introduces no additional sources.

\textit{(4) Pairing arrivals.} After computing the subtree source counts, we discard the temporary root and its incident links. Each source starts a trail carrying one token and has no children, since no successor pointer enters a source. As each pairing removes two tokens, it follows by induction from the leaves that a child subtree supplies one unmatched token to its parent if its source count is odd and none otherwise. We can therefore determine all arrivals in parallel from the subtree counts without tracing the tokens back to their sources. At each vertex, we order the children with odd subtree source counts by identifier and pair consecutive children. Each pair identifies the terminal leaves of a t-fan whose trails stop just before their common successor and are recovered in step~(6). If a child remains unpaired, we record a continuation pointer from that child to the current vertex, unless the latter lies on a fan cycle, in which case the trail waits just before that vertex. An unmatched trail ending at a vertex with no original successor forms a trivial c-fan.

\textit{(5) Processing fan cycles.} We call a cycle vertex an \defn{entry} if a trail waits just before it. By step~(4), each entry has exactly one waiting trail, and cycles without entries require no further processing. Using the retained cycle pointers, we apply pointer doubling to identify the vertex of minimum identifier on each cycle. We then cut the edge entering this vertex in a separate copy and use list ranking to determine the positions of the cycle vertices in successor order. To obtain a cyclic ordering starting at an entry, we use a segmented minimum to find the entry of smallest identifier on each cycle and subtract its rank from every cycle rank modulo the cycle length.

If a cycle has exactly one entry, we extend its waiting trail around the cycle until just before revisiting the entry. This produces a nontrivial c-fan whose short prefix ends at the original waiting leaf and whose long prefix ends at the cycle predecessor of the entry. Otherwise, we pair consecutive entries in cyclic order, discarding the last waiting trail if the number of entries is odd. For each pair $(v,w)$, we extend the first trail through $v$ to the cycle predecessor of $w$, while the second trail stops just before $w$, forming a t-fan. Sorting the cycle vertices and entries by cycle identifier and shifted rank, followed by segmented prefix computations, allows us to assign the corresponding cycle segments to all trails in parallel. For each extended trail, we link its waiting leaf to its entry and retain only the successor links internal to its assigned segment. All remaining unspecified continuation pointers are set to null.

\textit{(6) Recovering the trails.} The continuation links and selected cycle segments now form disjoint chains. In particular, the extension for a nontrivial c-fan omits the edge returning to its entry. We mark the terminal leaf of each trail retained in a fan option and use pointer doubling to determine each vertex's chain terminal and its distance to that terminal. We then retain only the chains whose terminals are marked.

Each retained chain starts at a source, which computes the chain length as one plus its distance to the terminal. Using prefix sums, we allocate disjoint output intervals to the retained chains and store each chain's length and interval offset at its terminal. Each vertex $v$ then determines its position within its interval by subtracting its distance to the terminal from the chain length and writes the index of the edge $(u,v)$, its designated missing color $\varphi(v)$, and a pointer to the trail's terminal record to that position. For each trail, we record its terminal position and use the pairings from the preceding steps to identify the two trails forming each t-fan. For a nontrivial c-fan, we store only its long prefix and the position of its short-prefix terminal. Since the retained trails are leaf-disjoint, the output contains at most $N$ leaf records at $u$.

We now show that our construction produces at least $d_u/3$ fan options with pairwise disjoint leaf sets, following the counting argument of Giliberti et al.~\cite[Lemma~6.2]{GHY26}. If an uncolored edge $(u,v)$ is assigned to $v$, then $v$ is neither a source at $u$ nor a successor of any neighbor of $u$, so no trail visits it. At most one token enters each noncycle vertex, since paired tokens stop just before their common successor and only the unmatched token, if any, continues. Similarly, all waiting trails stop before entering a cycle. On a cycle with multiple entries, the segments extending from the first entry of each pair up to but excluding the second are pairwise disjoint. If there is only one entry, a single trail traverses the cycle to form the long prefix of a nontrivial c-fan. Thus, the resulting fan options have pairwise disjoint leaf sets, and the terminal leaves of each t-fan have a common successor outside both trails.

To bound the number of fan options, observe that tokens are discarded only on cycles with an odd number $r\ge3$ of waiting tokens. Each such cycle discards exactly one token, and hence at most $r/3$ tokens. Consequently, at least $2d_u/3$ of the original $d_u$ tokens are retained. Since each fan option uses at most two tokens, our construction produces at least $d_u/3$ fan options.

We now analyze the work and span of the construction. At each center $u$, the six steps use $O(N)$ records and a constant number of sorting, pointer-doubling, list-ranking, and prefix-sum computations. Using Cole's sorting algorithm~\cite{Cole88} and standard CREW primitives~\cite{JaJa92}, these computations require $O(N\log n)$ work and $O(\log n)$ span in total. To satisfy the CREW restriction, each pointer-doubling round reads from the previous round's arrays and writes one updated record per vertex into separate arrays. We handle duplicate targets and grouped information using sorting and prefix sums, with a single designated writer for each output entry. Moreover, since we recover the trails only after the continuation links form disjoint chains, we avoid storing overlapping trails separately. Finally, all centers can perform these computations simultaneously on CREW because they use separate local records and access the shared coloring and designated missing colors only for reading. Since the sum of $\deg_H(u)$ over all centers is at most $2m_H$, the total work is $O(m_H\log n)$ and the span is $O(\log n)$.
\end{proof}

\subsection{One Star at a Time}\label{sec:one-star}

In this case, our algorithm puts the vertices of $S$ back one at a time and colors all edges from the current center to vertices already present before moving to the next center. In each round, it uses the randomization and fan-option construction from the preceding subsections to color many edges of the current star in parallel. All operations use the graph currently present and the palette $[D+1]$, while $D$ and $m_H$ keep their values from the beginning of the recursive call.

\paragraph{The procedure $\proc{OneStar}(H,S)$.} The procedure puts the vertices of $S$ back one at a time, in increasing order of identifiers, and colors the uncolored edges of each vertex before putting back the next one. When it puts back a vertex $u$, the edges from $u$ to vertices already present are uncolored, form a star, and are assigned to $u$ as their center. It then repeats the following round until no edge incident to $u$ in the current graph remains uncolored.
\begin{itemize}[itemsep=1pt]
\item Choose valid designated missing colors for the current coloring and randomize them using fresh randomness (Section~\ref{sec:randomize}).
\item Construct fan options at $u$ with pairwise disjoint leaf sets (Section~\ref{sec:fan-options}), and keep one option per terminal color.
\item For each kept trivial c-fan $\hat{F}$, reserve its terminal color $\psi(\hat{F})$ for coloring its terminal edge after rotation, and set $\alpha_{\hat{F}}:=\psi(\hat{F})$. Assign each remaining kept option $\hat{F}$ a missing color $\alpha_{\hat{F}}$ at $u$ outside the reserved colors, with different options receiving different colors, and set its required pair to $\pi_{\hat{F}}=(\alpha_{\hat{F}},\psi(\hat{F}))$.
\item Before rotating, for each kept nontrivial c-fan with required pair $(\alpha,\beta)$, choose its short prefix if the short-prefix terminal lies outside $K_\chi(\{\alpha,\beta\},u)$, and its long prefix otherwise.
\item Rotate each kept trivial c-fan, the chosen prefix of each kept nontrivial c-fan, and both trails of each kept t-fan. Color the uncolored edge of each kept trivial c-fan with its reserved terminal color.
\item Let $\chi'$ denote the resulting coloring. For each kept nontrivial c-fan, test only the terminal leaf of the rotated prefix, and for each kept t-fan, test both terminal leaves. For each such option with required pair $(\alpha,\beta)$, choose a usable terminal leaf $t$ and flip the component $K_{\chi'}(\{\alpha,\beta\},t)$. Since the required pairs are color-disjoint, all these flips can be performed simultaneously by Lemma~\ref{lem:parallel-flips} (as also in~\cite[Lemma~14]{FM26}). Finally, for each such option, color $(u,t)$ with $\alpha$ in parallel.
\end{itemize}

\begin{lemma}[Correctness and progress of one round]\label{lem:one-star-round}
Suppose a round of $\proc{OneStar}$ starts with a proper partial coloring $\chi_0$ of the current graph in which every uncolored edge is assigned to $u$ and $\lambda_{\chi_0}=d_u>0$. The round preserves properness and leaves every remaining uncolored edge assigned to $u$. It always decreases the number of uncolored edges by at least one. Moreover, for every fixed $c>0$, there is a constant $c_1\ge1$ depending only on $c$ such that, with probability at least $1-n^{-c}$, the round reduces the number of uncolored edges by at least $d_u/(3c_1\log n)$.
\end{lemma}

\begin{proof}
The proof uses the single-center activation and counting arguments of Giliberti et al.~\cite[Lemma~5.1]{GHY26}. Their bound on terminal-color multiplicities comes from deterministic balancing~\cite[Lemma~6.1]{GHY26}, whereas our bound comes from the randomized designated missing colors of Section~\ref{sec:randomize}.

The procedure of Section~\ref{sec:randomize} preserves properness and the set of uncolored edges. Since all $d_u$ uncolored edges are assigned to $u$ and hence incident to it, the center misses at least $d_u+1$ colors. There are at most $d_u$ fan options, since each option contains at least one source and their leaf sets are disjoint. Thus, after reserving the terminal colors of the kept trivial c-fans, enough missing colors remain to assign distinct colors to all other kept options. Their required pairs are color-disjoint and avoid the reserved colors: their terminal colors are distinct and are colors of edges at $u$, while their assigned colors are distinct and missing at $u$.

The rotations preserve properness by Lemma~\ref{lem:rotation}, and each uncolored edge moved by a rotation remains assigned to $u$. Consider a kept nontrivial c-fan with required pair $(\alpha,\beta)$. Its full long prefix contains the leaf incident to the unique $\beta$-colored edge at $u$. Other kept options cannot change that edge, introduce $\alpha$ at $u$, or use either color to color a trivial c-fan. Consequently, their rotations and edge colorings leave the $\{\alpha,\beta\}$-colored graph unchanged. The prefix guarantee stated in Section~\ref{sec:prelim} therefore applies to the component test performed before rotation, and the chosen prefix gives a usable terminal.

Consider a kept t-fan with required pair $(\alpha,\beta)$. In $\chi'$, its two terminal edges are uncolored, both terminal leaves still miss $\beta$, and $u$ still misses $\alpha$. Since each of these three vertices misses one of the two colors, each is a path endpoint or an isolated vertex in the two-color graph. Therefore, $K_{\chi'}(\{\alpha,\beta\},u)$ contains at most one of the terminal leaves, so at least one is usable.

Flipping the component containing a usable terminal $t$ makes $\alpha$ missing at $t$ while preserving its availability at $u$, allowing $(u,t)$ to receive $\alpha$. Since the required pairs are color-disjoint, the flips affect disjoint edge sets and do not change the availability of colors belonging to other required pairs. The newly colored edges receive distinct colors at $u$, all outside the colors reserved for trivial c-fans. Flips change only colored edges, and filling an uncolored edge removes it from the uncolored set without changing any other assignment. Thus every remaining uncolored edge is still assigned to $u$. The flips and edge colorings preserve properness, and each kept option decreases the number of uncolored edges by one. Lemma~\ref{lem:fan-options} guarantees at least one option whenever $d_u>0$, and keeping one per terminal color retains at least one, regardless of the randomization outcome.

More importantly, for the stronger progress bound, apply Lemma~\ref{lem:missing-color-balance} to the neighborhood of $u$ in the current graph, which has size at most $D$ and is fixed before the coins of the round. With probability at least $1-n^{-c}$, every color is designated at most $c_1\log n$ times in this neighborhood, for a sufficiently large choice of the constant $c_1$ in the statement. The constant $c_1$ depends only on $c$, since the neighborhood bound does not use $c'$. Each option has a terminal leaf whose designated missing color is the option's terminal color, and different options have disjoint leaf sets. Consequently, at most $c_1\log n$ options share a terminal color. Since Lemma~\ref{lem:fan-options} provides at least $d_u/3$ options, the round keeps at least $d_u/(3c_1\log n)$ of them. Each kept option decreases the number of uncolored edges by one, proving the claimed progress bound.
\end{proof}

\begin{lemma}[One star at a time]\label{lem:one-star-cost}
Given a graph $H$ with maximum degree $D\ge2$, a set $S\subseteq V_+(H)$ satisfying Lemma~\ref{lem:deletion}, and a proper coloring of $H-S$ using colors in $[D+1]$, $\proc{OneStar}(H,S)$ computes a proper coloring of $H$ using the same palette. For every fixed constant $c>0$, it takes $O((n/D)m_H\log^3 n\log^2 D)$ work and $O((n/D)\log^3 n\log^2 D)$ span, simultaneously with probability at least $1-n^{-c}$.
\end{lemma}

\begin{proof}
Starting from a proper coloring of $H-S$, we reinsert the vertices of $S$ one at a time. Inserting a vertex $u$ introduces only uncolored edges assigned to $u$. By Lemma~\ref{lem:one-star-round}, each subsequent round preserves properness and reduces the number of uncolored edges until the current graph is fully colored, at which point we insert the next vertex. Since every edge incident to $S$ is introduced exactly once, when both endpoints are present, the procedure returns a proper coloring of $H$.

\textit{Number of rounds.} Every nonempty round decreases the number of uncolored edges currently present by at least one, and at most $m_H$ edges are introduced uncolored throughout the procedure. Thus, there are at most $m_H$ nonempty rounds for every outcome of the random coins. Apply Lemma~\ref{lem:one-star-round} with failure exponent $c+2$, and let $c_1$ be its corresponding constant. Conditioned on everything preceding a round, the current graph and coloring are fixed; in particular, the neighborhood of $u$ in the current graph is fixed before the fresh coins of that round. A union bound over at most $m_H\le n^2$ rounds gives probability at least $1-m_H\,n^{-(c+2)}\ge1-n^{-c}$ that every round colors at least $d_u/(3c_1\log n)$ edges. With the same probability, each round leaves at most $d_u(1-1/(3c_1\log n))$ uncolored edges at the current center. Since initially $d_u\le D$, after $r$ rounds at that center at most $D\exp(-r/(3c_1\log n))$ edges remain uncolored. Taking $r>3c_1\log n\ln D$ makes this quantity less than one. Thus, every star is colored in $O(\log n\log D)$ rounds, simultaneously with probability at least $1-n^{-c}$.

\textit{Work and span per round.} Choosing and randomizing the designated missing colors takes $O(m_H\log n\log D)$ work and $O(\log n\log D)$ span by Section~\ref{sec:randomize}. Constructing the fan options and keeping one per terminal color take $O(m_H\log n)$ work and $O(\log n)$ span by Lemma~\ref{lem:fan-options} and sorting.

To assign the missing colors, our algorithm creates an array indexed by $[D+1]$ for the current center, marks the colors of the edges at $u$ and those reserved for trivial c-fans, and uses prefix sums to assign distinct remaining colors to the other kept options. The used colors are distinct, the reserved colors are distinct, and these two sets are disjoint, so the marking uses exclusive writes. Since $D\le m_H$, the $O(D)$ work and $O(\log D)$ span required by this step are within the preceding bounds.

The required pairs are color-disjoint, and there are $O(d_u)$ component queries before and after rotation. After rotation we query $u$ for each pair. We also query only the terminal of the rotated prefix for a nontrivial c-fan and both terminals for a t-fan. Lemma~\ref{lem:batched-components} therefore answers these queries, including those at isolated vertices, in $O(m_H\log n)$ work and $O(\log n)$ span. The indexed trails contain at most $\deg_H(u)$ leaf records, so their rotations fit within these bounds. Once the components are identified, the simultaneous flips take $O(m_H)$ work and $O(1)$ span by Lemma~\ref{lem:parallel-flips}, and the edge colorings also fit within the bounds. Thus, randomizing the designated missing colors dominates the cost of a round.

\textit{Reinsertion cost.} We sort $S$ once by identifier and assign each vertex its insertion rank, with rank zero for vertices outside $S$. Each edge incident to $S$ is introduced at the larger of its endpoints' ranks. At each insertion, scanning the original edge records and constructing the current incidence lists by sorting takes $O(m_H\log n)$ work and $O(\log n)$ span, even if the insertion introduces no edges. These costs fit within the per-star bounds.

\textit{Total work and span.} Since each star requires $O(\log n\log D)$ rounds with high probability, the per-round bounds give $O(m_H\log^2 n\log^2 D)$ work and $O(\log^2 n\log^2 D)$ span per star. Since we process the vertices of $S$ sequentially and Lemma~\ref{lem:deletion} gives $|S|\le4c'(n/D)\ell_n=O((n/D)\log n)$, summing the per-star costs gives the stated work and span bounds.
\end{proof}

\subsection{All Stars at Once}\label{sec:all-stars}
Our procedure $\proc{AllStars}(H,S)$ reinserts all vertices of $S$ at once and colors their incident edges in rounds. Each round uses the missing-color randomization and fan-option construction of the preceding subsections. We activate nontrivial c-fans and t-fans through a random palette matching and activate trivial c-fans independently. We then sample active options, discard conflicts, and try to color one edge at each surviving center. Since conflicting options have centers at distance at most two, we use the number of uncolored edges assigned within this distance to decide when to increase the sampling probability.

\paragraph{The procedure $\proc{AllStars}(H,S)$.} 
Let $D=\Delta(H)\ge2$ and $m_H=|E(H)|$ be fixed at the beginning of the recursive call. We use the palette $[D+1]$ throughout. Let $c'$ be the fixed constant used for deletion in Lemma~\ref{lem:deletion}, and let $L=\lceil\log_2 D\rceil$ and $\tau=\min\{D,4c'\ell_n\}$. We have $L\le\tau\le D$, and every vertex has at most $\tau$ neighbors in $S$ by Lemma~\ref{lem:deletion}. We reinsert $S$, leaving all edges incident to $S$ uncolored. An edge with exactly one endpoint in $S$ is assigned to that endpoint, and an edge with both endpoints in $S$ is assigned to the endpoint with the larger identifier. Recall that $d_u$ counts the uncolored edges assigned to $u$. 

For each $x\in S$, let $U_x=\{u\in S:\operatorname{dist}_H(x,u)\le2\}$ and $k_x=\sum_{u\in U_x}d_u$. In particular, $x\in U_x$. Since two fan options can intersect only if their centers are at distance at most two, every option conflicting with an option at $x$ has its center in $U_x$. Moreover, at each center $u$, the options have pairwise disjoint leaf sets and each uses at least one uncolored edge assigned to $u$, so there are at most $d_u$ options at $u$. Consequently, $k_x$ bounds the number of options that can conflict with an option at $x$. Since rotations preserve the center of each uncolored edge they move and coloring an uncolored edge removes its assignment, each $d_u$, and hence each $k_x$, is nonincreasing.

Let $\rho(b)$ be the largest power of $1/2$ at most $1/(256b)$. In the first stage, while some $k_x>D$, let $b=\tau$. Once $k_x\le D$ for every $x\in S$, we enter the second stage and let $b=L$ for all remaining rounds. We skip the first stage if this condition already holds at reinsertion. In both stages, we repeat the following round until all edges are colored, using the value of $b$ for the current stage.
\begin{itemize}[itemsep=1pt]
\item Choose valid designated missing colors for the current coloring and randomize them using fresh coins (Section~\ref{sec:randomize}).
\item Construct fan options with pairwise disjoint leaf sets at each center (Section~\ref{sec:fan-options}). Give each nontrivial c-fan and t-fan $\hat{F}$ at a center $u$ the required pair $\pi_{\hat{F}}=(\varphi(u),\psi(\hat{F}))$, and keep one such option per ordered pair at each center. Keep all trivial c-fans.
\item Using fresh randomness independent of all preceding choices, sample a uniformly random oriented maximum matching $M$ of the palette (Lemma~\ref{lem:random-matching}). A kept nontrivial c-fan or t-fan is active if its required pair lies in $M$. Using fresh independent coins, activate each trivial c-fan with probability $1/(2(D+1))$.
\item Sample each active option independently with probability $\rho(b)$ using fresh coins. Discard every sampled option whose vertex set, including its center, intersects that of another sampled option. The remaining sampled options survive, and at most one option per center survives.
\item For each surviving nontrivial c-fan, independently choose its short or long prefix with equal probability. Rotate the chosen prefixes, both trails of each surviving t-fan, and each surviving trivial c-fan. Color the resulting uncolored edge of each surviving trivial c-fan with its terminal color.
\item In the resulting coloring $\chi'$, test only the terminal leaf of the rotated prefix for each surviving nontrivial c-fan and both terminal leaves for each surviving t-fan. For each such option with at least one usable terminal leaf, choose the usable terminal leaf $t$ with the smallest identifier and mark the edge $(u,t)$ with the option's required pair. Otherwise, mark no edge for that option.
\item For each pair $(\alpha,\beta)\in M$, form the graph consisting of the edges currently colored $\alpha$ or $\beta$ and the marked edges with that required pair. On each odd cycle, use a fresh independent fair coin to choose which of the two marked edges with the smallest identifiers to leave uncolored. Exclude the chosen edges from the recoloring, then recolor all resulting paths and even cycles alternately with $\alpha$ and $\beta$. This is the joint-coloring procedure of Giliberti et al.~\cite[Lemmas~7.2--7.3]{GHY26}, but with a randomized choice of the omitted edge on each odd cycle. As in Fineman and Mohammadi~\cite[Lemma~14]{FM26}, we exploit the color-disjointness of the pairs in $M$ to perform their recolorings in parallel.
\end{itemize}

\paragraph{Required pairs and activation.} Let $\alpha=\varphi(u)$ and $\beta=\psi(\hat{F})$ for an option $\hat{F}$ at $u$. A nontrivial c-fan or t-fan has required pair $\pi_{\hat{F}}=(\alpha,\beta)$, where $\alpha\ne\beta$ because $\alpha$ is missing at $u$ while $u$ has an edge colored $\beta$. The algorithm keeps one such option per ordered pair at each center and activates it if its required pair belongs to $M$. A trivial c-fan needs no required pair, since rotating it allows its uncolored edge to receive its terminal color $\beta$ directly. For these, we adapt the independent activation of Fineman and Mohammadi~\cite[Section~4.3]{FM26}. They use probability $1/(2\Delta)$ per trivial center. We keep all trivial c-fans and independently activate each with probability $1/(2(D+1))$, independently of $M$ and all preceding randomness. Several options at the same center may become active. However, if two or more of them are sampled, they are all discarded because they share their center. Hence, at most one option per center survives.

\paragraph{Random palette matching.} Nontrivial c-fans and t-fans at different centers may have required pairs that share a color. Following Fineman and Mohammadi~\cite[Section~4.2]{FM26}, the algorithm uses a random matching of the palette to decide which required pairs are used in a round. It samples a uniformly random maximum matching of $[D+1]$ and independently orders each matched pair uniformly at random. Let $M$ denote the resulting set of ordered pairs. A kept nontrivial c-fan or t-fan becomes active if its required pair lies in $M$. Since distinct ordered pairs sharing a color cannot both belong to $M$, the required pairs of active options are either identical or color-disjoint. Trivial c-fans are activated independently, as described above.

\begin{lemma}[Random palette matching; adapted from {\cite[Lemmas~35--37]{FM26}}]\label{lem:random-matching}
Let $M$ be obtained by sampling a uniformly random maximum matching of $[D+1]$ and ordering each matched pair independently and uniformly at random. There exists a randomized CREW algorithm that samples $M$ and constructs a table supporting constant-time membership queries using $O(D\log n)$ work and $O(\log n)$ span with high probability. For any fixed ordered pair $\pi$ of distinct colors,
\[
\frac{1}{2(D+1)}\le \Pr[\pi\in M]\le\frac{1}{2D}.
\]
For $D\ge3$ and any fixed ordered pair $\pi'$ color-disjoint from $\pi$,
\[
\Pr[\pi'\in M\mid\pi\in M]\le\frac{2}{D+1}.
\]
\end{lemma}

The proof of Lemma~35 of Fineman and Mohammadi~\cite{FM26} gives $O(\Delta\log n)$ work and $O(\log n)$ span for generating the palette matching and constructing its membership table on the ARBITRARY CRCW PRAM. We obtain the corresponding bounds with $D$ in place of $\Delta$ on CREW with high probability. Our algorithm generates a uniformly random permutation of $[D+1]$ by sorting independent random keys of $O(\log n)$ bits, with a sufficiently large constant in the bit length, retrying if two keys coincide. Conditioned on distinct keys, every permutation is equally likely. It then pairs consecutive colors and independently orients each pair using a fair coin. Each color records its partner and orientation in its own table entry, with a null entry for an unmatched color, so all writes are exclusive. With $4\lceil\log_2 n\rceil$ key bits, two keys coincide with probability at most $\binom{D+1}{2}n^{-4}\le n^{-2}$. For every integer $s\ge1$, the probability that the sampler requires more than $s$ attempts is therefore at most $n^{-2s}$, since the attempts are independent.

All $D(D+1)$ ordered pairs of distinct colors are equally likely to appear in $M$. Since $M$ contains exactly $\lfloor(D+1)/2\rfloor$ pairs, the probability that a fixed ordered pair belongs to $M$ is $1/(2D)$ for odd $D$ and $1/(2(D+1))$ for even $D$. Conditioned on the inclusion of one ordered pair, the remaining pairs form a uniformly random oriented maximum matching on the remaining $D-1$ colors. Applying the same argument, the conditional probability that a fixed color-disjoint ordered pair belongs to $M$ is $1/(2(D-2))$ for odd $D\ge3$ and $1/(2(D-1))$ for even $D\ge4$, both of which are at most $2/(D+1)$.

\paragraph{Conflicts.} Two distinct fan options \defn{conflict} if their vertex sets intersect. Since these sets include the centers, any two options at the same center conflict. At each center $u$, we keep one nontrivial c-fan or t-fan per ordered required pair, all of which have first color $\varphi(u)$. As each color appears in at most one pair of $M$, at most one such option at $u$ can be active, although several trivial c-fans may be active simultaneously. After conflict removal, the surviving options are vertex-disjoint, so at most one option per center survives. Note that here we avoid the path-fan conflict-removal step of Fineman and Mohammadi~\cite{FM26} by completing all fan rotations and coloring the terminal edges of surviving trivial c-fans before recoloring any alternating component. Thus, no recoloring can invalidate a pending fan rotation. Path-path interactions are resolved through joint coloring. Components associated with distinct pairs in $M$ can be recolored independently because their color pairs are disjoint. Options with the same required pair may share an alternating component, in which case we color their marked edges jointly by recoloring the augmented components. As shown in Lemma~\ref{lem:all-stars-coloring}, this eliminates the need for a separate path-path conflict-removal step.

\begin{lemma}[Progress in one round]\label{lem:all-stars-selection}
Fix the history before a round of $\proc{AllStars}$, including the proper partial coloring, the assignment of each uncolored edge to an endpoint in the verified deletion set $S$, and the stage parameter $b$. Fix $x\in S$ and let $A$ be either $U_x$ or $\{x\}$. Let $k=\sum_{u\in A}d_u$ and let $Y$ be the decrease in $k$ during the round. Let $r$ be the number of kept options centered in $A$, and let $z=r/(Db)$ and $a=2^{-14}$. Then, with probability at least $1/2$ over the missing-color randomization,
\[
\frac{k}{240L}\le r\le k,\qquad
\mathbb{E}[Y]\ge a z,\qquad
\mathbb{E}[Y^2]\le z+z^2.
\]
The expectations are conditional on the state after the options have been constructed and kept, before activation.
\end{lemma}

\begin{proof}
For each $v\in S$, let $C_v=\{u\in U_v:d_u>0\}$ be the set of current centers in $U_v$. In particular, $C_v$ includes $v$ if $d_v>0$. For every $v\in U_x$, consider the two sets $N_H(v)$ and $C_v$, both fixed before randomization. Since $H$ has maximum degree $D$, we have $|U_x|\le 1+D+D(D-1)=1+D^2$, so there are at most $2(1+D^2)$ such sets. Each neighborhood has size at most $D$. In the first stage, $|C_v|\le 1+(D+1)\tau$ since $v$ and each of its at most $D$ neighbors have at most $\tau$ neighbors in $S$. In the second stage, $|C_v|\le k_v\le D$.

By the proof of Lemma~\ref{lem:missing-color-balance}, for any fixed set $Q$ of represented vertices, color $\alpha\in[D+1]$, and $t\ge0$,
\[
\Pr\!\left[|\{w\in Q:\varphi(w)=\alpha\}|\ge\frac{4|Q|}{D+1}+4t\right]\le e^{-t}.
\]
The power-of-two subpalettes used there have size greater than $(D+1)/2$. Let $t=8\ln(D+1)$, so that $4t\le64L$. For $Q=N_H(v)$ we have $4|Q|/(D+1)\le4$, and for $Q=C_v$ we have $4|Q|/(D+1)\le 4b+4$ in either stage. Since $b\ge L\ge1$, a union bound over all these sets and the $D+1$ colors shows that, except with probability at most $2(1+D^2)(D+1)^{-7}<1/2$, every color is designated at most $80L$ times in each $N_H(v)$ and at most $80b$ times in each $C_v$ for $v\in U_x$. Fix an outcome satisfying these bounds.

At each current center $u\in A$, Lemma~\ref{lem:fan-options} gives at least $d_u/3$ options with disjoint leaf sets. Each option has a leaf designating its terminal color, so at most $80L$ options share that color. We keep every trivial c-fan and one nontrivial c-fan or t-fan per ordered required pair. Since the first color of every required pair at $u$ is $\varphi(u)$, we keep at least one option per terminal color. Thus $r\ge k/(240L)$. The upper bound follows because each option uses a distinct source at its center. If $k=0$, then $r=Y=0$ and the claim follows, so assume now $k>0$.

\textit{Conflicts.} Fix a kept option at $u\in A$. Its vertex set consists of $u$ and some of its neighbors, so every conflicting option has its center in $U_u$. In the first stage, there are at most $D$ options at $u$ and at most $D\tau$ options at adjacent centers. A conflicting option centered at distance two must share a leaf with the fixed option. Each of the at most $D$ leaves of the fixed option has at most $\tau$ neighbors in $S$, and at each such center at most one option contains that leaf, which gives at most $D\tau$ additional conflicts. In the second stage, all conflicting options together number at most $k_u\le D$. Thus there are at most $3Db$ possible conflicts in either stage.

Condition on the activation of the fixed option. If it has a required pair, at most $80b$ conflicting options have the same pair, since their centers lie in $C_u$, designate $\varphi(u)$, and keep only one option per required pair. Every other conflicting option is conditionally active with probability at most $2/(D+1)$. If either option is trivial, then the activations are independent. Distinct required pairs sharing a color cannot both belong to $M$, and Lemma~\ref{lem:random-matching} gives the bound for color-disjoint pairs. When $D=2$, there are no color-disjoint pairs. Thus the expected number of active conflicts is at most
\[
80b+\frac{2}{D+1}\,3Db\le86b.
\]
Given that the fixed option is active and sampled, the probability of a sampled conflict is at most $86b\rho(b)\le1/2$ by independence of the sampling coins and a union bound. Since every kept option is active with probability at least $1/(2(D+1))$, each survives with probability at least $\rho(b)/(4(D+1))$.

\textit{Expected decrease.} By Lemma~\ref{lem:all-stars-coloring} below, conditional on any surviving family, each surviving option decreases the count at its own center by one with probability at least $1/4$. Summing over the $r$ kept options in $A$ gives
\[
\mathbb{E}[Y]\ge \frac{r\rho(b)}{16(D+1)}
\ge a\,\frac{r}{Db},
\]
where $\rho(b)>1/(512b)$ and $D+1\le3D/2$.

\textit{Second moment.} Let $Z$ be the number of sampled active options centered in $A$ before conflict removal. Then $0\le Y\le Z$. We count all pairs of kept options in $A$, including those that do not conflict. Each option with a required pair has at most $80b$ other options in $A$ with that pair, since their centers lie in $C_x$ and designate the same first color. Their joint activation probability is at most $1/(2D)$. For all other pairs of distinct options, it is at most $1/D^2$, by the marginal bound $1/(2D)$ and the conditional bound $2/(D+1)$. These bounds depend only on the types and required pairs of the two options. Let $p=\rho(b)$. Expanding $Z^2$ over ordered pairs and using the independence of the sampling coins gives
\[
\mathbb{E}[Y^2]\le\mathbb{E}[Z^2]
\le\frac{rp}{2D}+p^2\left(\frac{80br}{2D}+\frac{r^2}{D^2}\right)
\le z+z^2,
\]
where the last inequality uses $p\le1/(256b)$ and $z=r/(Db)$.
\end{proof}

\paragraph{Rotating and coloring the surviving options.} Our algorithm rotates each surviving trivial c-fan, both trails of each surviving t-fan, and the randomly chosen prefix of each surviving nontrivial c-fan. It then colors the uncolored edge of each surviving trivial c-fan with its terminal color. Rotating a t-fan produces a u-fan with two candidate terminal leaves. In the resulting coloring, we test only the terminal leaf of the rotated prefix for each surviving nontrivial c-fan and both terminal leaves for each surviving t-fan. If at least one eligible terminal is usable, we choose the one with the smallest identifier, say $t$, and mark $(u,t)$ for joint coloring. Otherwise, we mark no edge for that option. Marking records the edge and its required pair without changing the coloring.

\begin{lemma}[Coloring the surviving options]\label{lem:all-stars-coloring}
For any fixed family of $k$ surviving options, the remaining steps of the round preserve properness and never increase the number of uncolored edges assigned to any center. For every outcome of the prefix choices and the odd-cycle coins, joint coloring colors at least two thirds of the marked edges. The expected decrease in the total number of uncolored edges is at least $k/3$. Moreover, each surviving option at a center $u$ decreases $d_u$ by one with probability at least $1/4$. The expectation and probability are over the independent prefix choices and odd-cycle coins.
\end{lemma}

\begin{proof}
Recall that the surviving options are vertex-disjoint, including their centers, so their rotations preserve properness by Lemma~\ref{lem:rotation}. Rotations preserve the number of uncolored edges and keep each moved uncolored edge assigned to the center of its rotation. After rotating a trivial c-fan, its terminal color is missing at both endpoints of its terminal edge, so that edge can be colored. The rotations and trivial-fan edge colorings act only on edges within their respective options and can therefore be analyzed in any order.

Fix a surviving nontrivial c-fan and all prefix choices of the other options. Analyze the other rotations and trivial-fan edge colorings first. They change no edge incident to a vertex of the fixed fan, so the fan remains valid. By the prefix rule stated in Section~\ref{sec:prelim}, at least one of its two prefixes produces a usable terminal. Since its prefix is chosen by an independent fair coin, the fan produces a marked edge with probability at least $1/2$, even after fixing all other prefix choices. This conditioning argument follows Giliberti et al.~\cite[Section~2.3 and Lemma~6.3]{GHY26}. Here it also applies to adjacent centers because the surviving options are vertex-disjoint, including their centers.

For a surviving t-fan with required pair $(\alpha,\beta)$, rotating both trails produces two uncolored terminal edges. After all rotations and trivial-fan edge colorings, its center still misses $\alpha$ and both terminal leaves still miss $\beta$. The center's two-color component is a path with the center as an endpoint, or an isolated vertex, and can contain at most one of the two terminal leaves. Hence, the t-fan always has a usable terminal and produces one marked edge.

The marked edges form a matching, since the surviving options are vertex-disjoint and each marks at most one edge. Consider a required pair $(\alpha,\beta)$ in the coloring after all rotations and trivial-fan edge colorings. Each marked edge with that pair joins a center missing $\alpha$ to a terminal missing $\beta$, so both endpoints have degree at most one in the current two-color graph. Adding just the marked edges assigned to $(\alpha,\beta)$ therefore gives a graph of maximum degree two. Its colored edges are precisely the edges currently colored $\alpha$ or $\beta$, including any edges just given either color by trivial c-fans.

We use the odd-cycle argument of Giliberti et al.~\cite[Lemma~7.2]{GHY26}. On an augmented cycle, each endpoint of a marked edge has exactly one old colored edge. The two old edges next to a marked edge have opposite colors, since the marked edge joins a vertex missing $\alpha$ to one missing $\beta$. Skipping the marked edges therefore leaves a cyclically alternating sequence of old edges, whose length is even. Thus, an odd cycle contains an odd number of marked edges. It cannot contain exactly one: removing that edge would leave an old two-color path joining its endpoints, contradicting the usability of its terminal. Every odd cycle consequently contains at least three marked edges. Omitting one marked edge from each odd cycle leaves at least two thirds of all marked edges available for coloring.

After excluding one marked edge from each odd cycle, while leaving that edge uncolored in $H$, every remaining path or even cycle can be colored alternately with its two colors. All existing edges of those colors are included, so no conflict is created with an edge outside the augmented graph. Distinct pairs in $M$ are color-disjoint, so the recolorings for different pairs are compatible. In particular, edges colored by trivial c-fans remain colored, although their colors may change during joint coloring.

Every surviving trivial c-fan colors one edge directly. Each remaining option produces a marked edge with probability at least $1/2$, and joint coloring colors at least two thirds of the marks for every outcome. Thus the expected decrease in the total number of uncolored edges is at least $k/3$. Now condition on the coloring and all marks immediately before the odd-cycle coins are tossed. On each odd cycle, leaving any one of its at least three marked edges uncolored suffices. Each of the two marked edges with the smallest identifiers is left uncolored with probability $1/2$, and every other marked edge is colored. Hence each marked edge is colored with conditional probability at least $1/2$. Each surviving nontrivial c-fan or t-fan at $u$ therefore decreases $d_u$ by one with probability at least $(1/2)(1/2)=1/4$. Since rotations preserve assignments and no subsequent step makes a colored edge uncolored, no $d_u$ increases.
\end{proof}

\begin{lemma}[All stars at once]\label{lem:all-stars-cost}
Let $H$ have maximum degree $D\ge2$, let $S\subseteq V_+(H)$ satisfy Lemma~\ref{lem:deletion}, and suppose $H-S$ is properly colored using colors in $[D+1]$. Then $\proc{AllStars}(H,S)$ terminates with probability~$1$ and returns a proper coloring of $H$ using the same palette. For every fixed constant $c>0$, it takes $O(D\log^2 D\log n)$ rounds, $O(m_H D\log^2 n\log^3 D)$ work, and $O(D\log^2 n\log^3 D)$ span, simultaneously with probability at least $1-n^{-c}$.
\end{lemma}

\begin{proof}
Putting back $S$ introduces only uncolored edges, so the initial partial coloring is proper. Initially every uncolored edge is assigned to an endpoint in $S$. Randomization preserves properness and the assigned uncolored edges. Each rotation keeps the moved uncolored edge assigned to its center, and any marked edge omitted on an odd cycle keeps that assignment. Thus every current center belongs to $S$ at the start of every round. Lemma~\ref{lem:all-stars-coloring} then guarantees properness throughout every round and ensures that the number of uncolored edges never increases, regardless of whether the missing-color balance holds.

\textit{Number of rounds in the first stage.} Fix $c>0$ and let $a=2^{-14}$ as in Lemma~\ref{lem:all-stars-selection}. We show that $O(DL^2\log n)$ rounds suffice for all $k_x$ to fall to at most $D$ with high probability. For this purpose, we use the second moment of the decrease in each $k_x$ while it exceeds $D$. Fix $x\in S$ and a history at the start of a round with $k_x>D$. Let $k=k_x$, let $Y$ be the decrease in $k_x$ during the round, and let $X=Y/k$. Apply Lemma~\ref{lem:all-stars-selection} with $A=U_x$ and $b=\tau$. First condition on any outcome of the missing-color randomization satisfying the lemma. Let $r$ and $z$ be as in the lemma. Since $k/(240L)\le r\le k$ and $z=r/(D\tau)$, we have
\[
\mathbb{E}[X]\ge\frac{a}{240D\tau L},
\qquad
\mathbb{E}[X^2]\le\frac{1+z}{ak}\mathbb{E}[X]
\le\frac{2}{aD}\mathbb{E}[X].
\]
Specifically, $\mathbb{E}[Y^2]\le z(1+z)\le(1+z)\mathbb{E}[Y]/a$ and $(1+z)/k=1/k+r/(kD\tau)\le2/D$. Let $\theta=aD/2$. Applying $e^{-s}\le1-s+s^2/2$ for $s\ge0$ gives
\[
\mathbb{E}[e^{-\theta X}]
\le1-\theta\mathbb{E}[X]+\frac{\theta^2}{2}\mathbb{E}[X^2]
\le1-\frac{\theta}{2}\mathbb{E}[X]
\le1-\frac{a^2}{960\tau L}.
\]
For every other outcome, $X\ge0$ still holds, so $e^{-\theta X}\le1$. Let $\gamma=a^2/1920$. Since the favorable outcomes have conditional probability at least $1/2$, averaging over the missing-color randomization yields
\[
\mathbb{E}[e^{-\theta X}\mid\text{history}]
\le \exp\left(-\frac{\gamma}{\tau L}\right).
\]

Let $K_j$ be the value of $k_x$ after $j$ rounds, with $K_0$ its initial value and $K_j=0$ after termination. Let $W_j=(K_j/D)^\theta$ if $K_j>D$ and $W_j=0$ otherwise. Since $K_j$ is nonincreasing, $W_j$ remains zero once it reaches zero. While $K_j>D$, the algorithm is still in the first stage and $W_{j+1}\le W_j(1-X)^\theta\le W_j e^{-\theta X}$, where $X$ is the fractional decrease in that round. Hence $\mathbb{E}[W_{j+1}\mid\text{history}]\le W_j\exp(-\gamma/(\tau L))$ in either case. Since $K_0\le D|U_x|\le D(1+D^2)$ and $W_T\ge1$ whenever $K_T>D$, iteration gives
\[
\Pr[K_T>D]\le\mathbb{E}[W_T]
\le (1+D^2)^\theta\exp\left(-\frac{\gamma T}{\tau L}\right).
\]
Let
\[
T_1=\left\lceil\frac{\tau L}{\gamma}
\left(\theta\ln(1+D^2)+(c+3)\ln n\right)\right\rceil .
\]
The probability that $K_{T_1}>D$ is at most $n^{-(c+3)}$ for each $x$. A union bound over all $x\in S$ shows that the first stage lasts more than $T_1$ rounds with probability at most $n^{-(c+2)}$. Since $\tau=O(\log n)$ and $\tau\le D$, $T_1=O(D\tau L^2+\tau L\log n)=O(DL^2\log n)$.

\textit{Number of rounds in the second stage.} Fix the history before a second-stage round and let $\chi_0$ denote the coloring at the beginning of that round. For each current center $u$, let $d'_u$ be its count after the round. Apply Lemma~\ref{lem:all-stars-selection} with $x=u$, $A=\{u\}$, and $b=L$. The favorable event for $u$ has conditional probability at least $1/2$, and $d_u$ cannot increase on any outcome. Hence
\[
\mathbb{E}[d_u-d'_u\mid\text{history}]
\ge\frac12\cdot\frac{a}{DL}\cdot\frac{d_u}{240L}
=\frac{a d_u}{480DL^2}.
\]
Summing over all centers gives an expected decrease of at least $a\lambda_{\chi_0}/(480DL^2)$ in the total number of uncolored edges. The favorable events for different centers need not hold simultaneously.

Let $\lambda_j$ be the number of uncolored edges after $j$ rounds of the second stage, with $\lambda_j=0$ after termination. Conditional on any state at the start of this stage, we have $\lambda_0\le m_H\le n^2$. Iterating the conditional expectation bound and applying Markov's inequality give
\[
\Pr[\lambda_T>0]\le\mathbb{E}[\lambda_T]
\le n^2\left(1-\frac{a}{480DL^2}\right)^T
\le n^2\exp\!\left(-\frac{aT}{480DL^2}\right).
\]
Let $T_2=\lceil(480/a)(c+4)DL^2\ln n\rceil$. Then the probability that the second stage lasts more than $T_2$ rounds is at most $n^{-(c+2)}$, uniformly over its starting state. Thus, $T_1+T_2=O(DL^2\log n)$ rounds suffice except with probability at most $2n^{-(c+2)}$.

\textit{Initialization and stage tests.} Reinserting $S$ and assigning the uncolored edges takes $O(m_H)$ work and $O(1)$ span, since each edge reads the membership bits of its endpoints and writes its own record. To construct the sets $U_x$, we compact the neighbors of each vertex that belong to $S$ into an indexed list. For each $x\in S$, we generate $(x,x)$, all pairs $(x,u)$ with $u\in N_H(x)\cap S$, and all pairs $(x,u)$ obtained by following an edge $(x,v)$ and then choosing $u\in N_H(v)\cap S$. Each oriented edge contributes at most $\tau$ two-step records. Since $|S|\le2m_H$, there are $O(m_H\tau)$ records in total. Prefix sums allocate disjoint output intervals, and sorting by $(x,u)$ and compacting equal records gives one entry per distinct pair. The resulting lists remain fixed throughout the call. Their construction takes $O(m_H\tau\log n)=O(m_H\log^2 n)$ work and $O(\log n)$ span. We can compute the two dyadic sampling probabilities once by finding the smallest powers of two at least $256\tau$ and $256L$, respectively, and using their reciprocals.

We compute the initial $d_u$ by summing the assignment indicators over each vertex's incident edges. At most one option per center survives, so a single processor per center can update $d_u$ after each round. Immediately after reinsertion and after each first-stage round, each list entry $(x,u)$ reads $d_u$. Segmented sums give the counts $k_x$, and a reduction tests whether any $k_x>D$. These tests take $O(m_H\tau)$ work and $O(\log n)$ span on CREW and are needed only until the second stage begins.

\textit{Work and span per round.} Choosing and randomizing the designated missing colors takes $O(m_H\log n\log D)$ work and $O(\log n\log D)$ span by Section~\ref{sec:randomize}. Constructing the fan options takes $O(m_H\log n)$ work and $O(\log n)$ span by Lemma~\ref{lem:fan-options}. There are at most $\lambda_\chi\le m_H$ options, since each option uses at least one uncolored edge assigned to its center, and no two options use the same such edge. Assigning required pairs to nontrivial c-fans and t-fans takes constant work per option. Sorting these options by center and ordered pair keeps one option per pair within the same bounds, while all trivial c-fans are retained. Sampling the palette matching and constructing its membership table take $O(D\log n)$ work and $O(\log n)$ span with high probability by Lemma~\ref{lem:random-matching}. These bounds fit within the round bounds since $D\le m_H$. Each kept nontrivial c-fan or t-fan then checks whether its required pair belongs to the matching in constant work and span.

The independent activation probability $1/(2(D+1))$ for trivial c-fans can be implemented exactly by rejection sampling. For each trivial c-fan, draw independent uniform bit strings of length $\lceil\log_2(2(D+1))\rceil$, interpret them as integers, and accept the first integer smaller than $2(D+1)$. Activate the fan precisely when the accepted integer is zero. Each trial succeeds with probability at least $1/2$. Our algorithm generates a batch of $O(\log n)$ trials per fan in parallel and uses a parallel minimum to find the first accepted trial, retrying for any fan whose entire batch is rejected. With $4\lceil\log_2 n\rceil$ trials per batch, for each integer $s\ge1$ the probability of any fan needing more than $s$ batches in a fixed round is at most $m_H n^{-4s}\le n^{2-4s}$. For each fixed target exponent a constant number of batches suffices with the desired probability. Each batch across all fans still awaiting acceptance takes $O(m_H\log n)$ work and $O(\log n)$ span on CREW, reusing the same trial buffers. Since $b\le D\le n-1$, sampling an active option with the dyadic probability $\rho(b)$ requires only $O(\log n)$ random bits. Thus sampling all active options and generating the fair prefix coins take $O(m_H)$ work and $O(1)$ span using independent random words.

For conflict removal, our algorithm creates a record $(x,\hat{F})$ for every vertex $x$ of every sampled option $\hat{F}$, including its center. The leaf records total at most $\sum_{u\in S}\deg_H(u)\le2m_H$, and the center records add at most one per option, so there are $O(m_H)$ records altogether. Sorting by vertex identifies groups containing more than one option. Our algorithm flags the records in these groups, then groups the records by option and takes the logical OR of their flags to decide which options to discard. The grouping and reductions use exclusive writes and take $O(m_H\log n)$ work and $O(\log n)$ span on CREW. The surviving options contain $O(m_H)$ leaf records, so their indexed rotations and the trivial-fan edge colorings fit within these bounds. After all rotations and trivial-fan edge colorings, Lemma~\ref{lem:batched-components} answers the component queries for the centers and the eligible terminals specified below, including isolated vertices, in $O(m_H\log n)$ work and $O(\log n)$ span. For a surviving nontrivial c-fan, the only eligible terminal is the last leaf of the prefix actually rotated, namely $v_j$ for the short prefix or $v_k$ for the long prefix. For a surviving t-fan, both terminal leaves are eligible. For each eligible $t$ with required pair $(\alpha,\beta)$, the edge $(u,t)$ is uncolored and $t$ still misses $\beta$. The edge from $u$ to the other terminal of a nontrivial c-fan is colored, so that terminal is ineligible. For each option, we compare the component labels of its center $u$ and each eligible terminal $t$ in $H_{\chi'}(\{\alpha,\beta\})$. If any eligible terminal has a label different from that of $u$, we mark the edge to the one with the smallest identifier. Otherwise, we mark no edge.

For joint coloring, each currently colored edge belongs to at most one selected two-color graph, using the sparse representation of Fineman and Mohammadi~\cite[Lemma~13]{FM26}. An edge just colored by a trivial c-fan is included in the unique pair graph containing its color if that color is matched in $M$. If its color is unmatched, the edge belongs to no pair graph and retains its color. Adding the marked edges still gives only $O(m_H)$ edge and incidence records altogether. Lemma~\ref{lem:degree-two} identifies the components and their lengths. A segmented reduction retains the two smallest marked-edge identifiers on each odd cycle. One processor per odd cycle tosses a fair coin and records which of these two edges to leave uncolored. After excluding these edges from the recoloring, another component-ranking computation assigns alternating colors to the remaining paths and even cycles. Each edge writes its own color. Thus, joint coloring takes $O(m_H\log n)$ work and $O(\log n)$ span on CREW.

\textit{Total work and span.} Let $T=T_1+T_2$. For each integer $s\ge1$, let $E_s$ be the event that in one of the first $T$ rounds the palette sampler requires more than $s$ attempts or some trivial c-fan requires more than $s$ activation batches. Conditional on the history before each round reached, these probabilities are at most $n^{-2s}$ and $n^{2-4s}$, respectively. Rounds that are never reached contribute zero. A union bound gives
\[
\Pr[E_s]\le T\bigl(n^{-2s}+n^{2-4s}\bigr)\le 2Tn^{-2s}.
\]
Since $D\le n-1$ and $c$ is fixed, there is a constant $K\ge1$ such that $T\le n^K$ for all $n\ge3$. Let $s=\lceil(K+c+3)/2\rceil$. Then $\Pr[E_s]\le2n^{-(c+3)}\le n^{-(c+2)}$. The parameters $T_1,T_2,s$ are used only in the analysis. Both samplers retry until acceptance and terminate with probability~$1$. The tail estimates for the two stages tend to zero as the number of rounds tends to infinity. Thus both stages also terminate with probability~$1$.

The probability that either stage exceeds its round limit or that $E_s$ occurs is at most $3n^{-(c+2)}\le n^{-c}$. Outside these events, each of the $O(DL^2\log n)$ rounds takes $O(m_H L\log n)$ work and $O(L\log n)$ span, including the stage test when needed. Since $L=\Theta(\log D)$, multiplying by the number of rounds and including initialization gives $O(m_H D\log^2 n\log^3 D)$ work and $O(D\log^2 n\log^3 D)$ span, simultaneously with probability at least $1-n^{-c}$.
\end{proof}

\section{Overall Work and Span}\label{sec:analysis}

We combine the recursive algorithm with Lemmas~\ref{lem:one-star-cost} and~\ref{lem:all-stars-cost} to prove Theorem~\ref{thm:main} and Corollary~\ref{cor:all-stars}. In Section~\ref{sec:faster-span}, we use Corollary~\ref{cor:all-stars} for the low-degree case of Theorem~\ref{thm:faster-span}(i). Throughout this section, $n$, $m$, and $\Delta$ refer to the original graph $G$, and empty recursive subgraphs are omitted. For each nonempty call on $H$, let $D_H=\Delta(H)$ be its maximum degree at the beginning of the call. Graphs with $\Delta\le1$ are colored directly, so in the first two proofs we assume $\Delta\ge2$.

\begin{proof}[Proof of Theorem~\ref{thm:main}]

\textit{Correctness.} We prove correctness by induction on $D_H$. If $D_H\le1$, the edges of $H$ form a matching and can be colored directly. Otherwise, the deletion and splitting steps produce two subgraphs $H_1$ and $H_2$ whose edge sets partition $E(H-S)$ and satisfy $D_{H_i}\le\lfloor D_H/2\rfloor$ and $(D_{H_1}+1)+(D_{H_2}+1)\le D_H+1$. By induction, the recursive calls properly color $H_1$ and $H_2$ using disjoint subpalettes, so combining their colorings yields a proper coloring of $H-S$. By Lemmas~\ref{lem:one-star-cost} and~\ref{lem:all-stars-cost}, the chosen procedure, $\proc{OneStar}$ or $\proc{AllStars}$, colors the remaining edges while preserving properness and using only the colors assigned to $H$. Furthermore, by the independent retry bounds, every rejection sampler terminates with probability~$1$. Every nonempty round of $\proc{OneStar}$ colors at least one edge, so $\proc{OneStar}$ finishes after at most $m_H$ rounds, and the probability that $\proc{AllStars}$ needs more than $r$ rounds tends to zero as $r\to\infty$. Since the recursion tree is finite, the algorithm terminates with probability~$1$ and returns a proper $(\Delta+1)$-edge coloring of $G$.

\textit{Probability of the local bounds.} Fix any constant $c>0$ and apply Lemmas~\ref{lem:deletion}, \ref{lem:one-star-cost}, and~\ref{lem:all-stars-cost} with failure probability at most $n^{-(c+3)}$ per invocation. The algorithm uses the fixed deletion constant $c'=80$, and the sampling probability $\rho(b)$ in $\proc{AllStars}$ depends only on $D$, $n$, and the current stage, so the target exponent $c$ affects only the analysis. Lemma~\ref{lem:deletion} gives the desired bound by allowing $\lceil(c+3)/2\rceil$ attempts in the cost analysis. Since each child has at most half its parent's maximum degree, the recursion tree has depth at most $\lfloor\log_2\Delta\rfloor$ and fewer than $2n$ possible positions. Each position contains at most two randomized procedures, namely deletion and the chosen star-coloring procedure. Their guarantees hold conditional on the input to each invocation. A union bound therefore shows that all local work and span bounds hold simultaneously with probability at least $1-4n\cdot n^{-(c+3)}\ge1-n^{-c}$. We derive the remaining bounds assuming that this event holds.

\textit{Cost of one call.} In a nonbase call on $H$, if $D_H\le\sqrt{n}$, we use $\proc{AllStars}$. By Lemma~\ref{lem:all-stars-cost}, this takes $O(m_H D_H\log^2 n\log^3 D_H)$ work and $O(D_H\log^2 n\log^3 D_H)$ span. If $D_H>\sqrt{n}$, we use $\proc{OneStar}$. By Lemma~\ref{lem:one-star-cost}, this takes $O(m_H(n/D_H)\log^3 n\log^2 D_H)$ work and $O((n/D_H)\log^3 n\log^2 D_H)$ span. In this case $\log n<2\log D_H$, so $\log^3 n\log^2 D_H\le 2\log^2 n\log^3 D_H$. Since $D_H\le\Delta$, the star-coloring step in either case takes $O(m_H\min\{D_H,n/D_H\}\log^2 n\log^3\Delta)$ work and $O(\min\{D_H,n/D_H\}\log^2 n\log^3\Delta)$ span.

Since each edge of $H-S$ belongs to exactly one child graph and contributes one incidence record at each endpoint, the two children together have at most $2m_H$ incidence records. Constructing their separate local records by sorting takes $O(m_H\log n)$ work and $O(\log n)$ span. We assign the children disjoint intervals of consecutive colors and translate their local color labels using the corresponding interval offsets upon return. Each child edge stores a pointer to its parent record, allowing us to copy the resulting colors back in $O(m_H)$ work and $O(1)$ span, with a single write per edge.

Since $\min\{D_H,n/D_H\}\ge1$, these costs, together with those of vertex deletion and edge splitting, fit within the star-coloring bounds above. Thus, the same bounds apply to the entire call excluding its recursive calls. They also hold for nonempty base calls with $D_H=1$, since $\log\Delta\ge1$.

\textit{Summing along a recursive path.} Consider any path in the recursion tree starting at the root. The maximum degree decreases by at least a factor of two from each call to the next. If $\Delta\le\sqrt{n}$, then $D_H\le\sqrt{n}$ for every call on the path, so $\min\{D_H,n/D_H\}=D_H$ and every nonbase call uses $\proc{AllStars}$. Consequently, the sum of the degrees along the path, including any base call, is at most $2\Delta$.

If $\Delta>\sqrt{n}$, the calls with $D_H>\sqrt{n}$ form a prefix of the path. For these calls, $\min\{D_H,n/D_H\}=n/D_H$, and these values at least double from one call to the next while remaining below $\sqrt{n}$. Their sum is therefore at most $2\sqrt{n}$. For the remaining calls, $\min\{D_H,n/D_H\}=D_H$, and the degrees decrease geometrically from a value at most $\sqrt{n}$, so their sum is also at most $2\sqrt{n}$. Combining the two cases, every path starting at the root satisfies
\begin{equation}\label{eq:recursive-path-sum}
\sum_{\text{calls }H\text{ on the path}}\min\{D_H,n/D_H\}
\le 4\min\{\Delta,\sqrt{n}\}.
\end{equation}

\textit{Span.} The two recursive calls run in parallel, so their contribution to the span is the maximum of their spans. Thus the total span is bounded by the largest sum of local spans along a root-to-leaf path. Applying~\eqref{eq:recursive-path-sum} gives $O(\min\{\Delta,\sqrt{n}\}\log^2 n\log^3\Delta)$ span.

\textit{Work.} Since the two child graphs have disjoint edge sets contained in their parent's edge set, the recursive calls containing any original edge $e\in E$ form a single path starting at the root. If a call deletes an endpoint of $e$, the path ends at that call. Charging the local work of each call equally to its $m_H$ edges, we obtain
\[
\begin{aligned}
\sum_{\text{calls on }H}m_H\min\{D_H,n/D_H\}
&=\sum_{e\in E}\ \sum_{\substack{\text{calls on }H\\e\in E(H)}}\min\{D_H,n/D_H\}\\
&\le 4m\min\{\Delta,\sqrt{n}\},
\end{aligned}
\]
where the inequality follows by applying~\eqref{eq:recursive-path-sum} to the path associated with each edge. Multiplying by the common factor $\log^2 n\log^3\Delta$ gives an overall work bound of $O(m\min\{\Delta,\sqrt{n}\}\log^2 n\log^3\Delta)$.

Under the edge-incidence representation described in Section~\ref{sec:prelim}, the initial indexing requires $O(m\log n)$ work and $O(\log n)$ span, both within the stated bounds. Moreover, since each recursive call maintains separate local incidence records and the parallel child calls color disjoint edge sets, the algorithm satisfies the CREW restriction throughout. Thus, the total work and span bounds hold simultaneously with probability at least $1-n^{-c}$.
\end{proof}

\begin{proof}[Proof of Corollary~\ref{cor:all-stars}]
We modify our recursive algorithm to use $\proc{AllStars}$ in every nonbase call, regardless of the maximum degree. The correctness and probability arguments in the proof of Theorem~\ref{thm:main} remain unchanged. By Lemma~\ref{lem:all-stars-cost} and the bounds for deletion, splitting, and record construction, each nonempty call on $H$ takes $O(m_H D_H\log^2 n\log^3\Delta)$ work and $O(D_H\log^2 n\log^3\Delta)$ span, excluding its recursive calls. Since the maximum degree decreases by at least a factor of two along every recursive path, the sum of the degrees on any such path is at most $2\Delta$. Applying the same path-sum argument for span and charging each call's local work to its edges as in the proof of Theorem~\ref{thm:main} gives $O(m\Delta\log^2 n\log^3\Delta)$ total work and $O(\Delta\log^2 n\log^3\Delta)$ total span, simultaneously with probability at least $1-n^{-c}$ for every fixed constant $c>0$.
\end{proof}

\section{Derandomizing the Algorithm}\label{sec:det-general}

To prove Theorem~\ref{thm:det-general}, we keep the recursion of Section~\ref{sec:algorithm}. We use the same idea for deleting vertices and balancing the designated missing colors. In both cases, we repeatedly split overlapping sets nearly in half. We also choose compatible fan options and their prefixes deterministically. Since it suffices to bound the total decrease in the number of uncolored edges per round, we can avoid the two-stage sampling procedure of Section~\ref{sec:all-stars}.

\paragraph{Making the choices deterministically.} Following Luby~\cite{Lub88} and Ghaffari et al.~\cite[Appendix~A]{GGR23}, we give each outcome a score and fix one bit of a random seed at a time. The two conditional expectations average to the current one, so choosing the better value at each step gives a score at least as large as the original expectation. Each term in a score is a product of two weighted sums of signs, possibly with constant terms. Thus each score has degree at most two in the signs, so pairwise independence suffices by Section~\ref{sec:prelim}.

We give the signs distinct nonzero binary identifiers of the same length $O(\log n)$ and use a uniformly random seed of that length. Let $\sigma_i$ be $+1$ if the number of positions in which both the seed and identifier $i$ have a one is even, and $-1$ otherwise. Each sign is fair. For any two identifiers, changing a bit of the seed where the identifiers differ flips exactly one of the two signs, so they are independent.

We fix the bits from left to right. Setting a bit to one reverses the sign of each coefficient whose identifier has a one in that position. After absorbing the fixed bits into the coefficients, we group the terms in each product by the remaining suffixes of their identifiers, using the zero identifier for constants. Equal suffixes give signs whose product is one, while different suffixes give a product of mean zero. We therefore multiply the two coefficient sums in each group and add the results. Sorting once by product identifier and, within each product, by bit-reversed sign identifier keeps each group consecutive throughout the computation. For $N$ records, segmented sums~\cite{Cole88,JaJa92} take $O(N)$ work and $O(\log n)$ span per bit, giving $O(N\log n)$ work and $O(\log^2 n)$ span overall.

For selection, our scores count individual choices and pairs of distinct choices, with weights. Starting with probabilities $x_i$ that are powers of $1/2$, we replace each fractional $x_i$ by $x_i(1+\sigma_i)$, either zero or twice its value, leaving integral values unchanged. Pairwise independent fair signs preserve $x_i$ and $x_ix_j$ for $i\ne j$ in expectation. Thus, we can fix the signs deterministically at each step without decreasing the expected score. All probabilities below use $O(\log n)$ bits, so $O(\log n)$ steps suffice to round them to zero or one.

\begin{lemma}[Balancing integer rows]\label{lem:det-signs}
Let $A$ be an integer matrix given by its nonzero entries, with at most $n^6$ rows and $n^6$ columns and entries of absolute value at most two. Let $N$ count its rows, columns, and nonzero entries. For any integer $h=O(\ell_n)$ that is a power of two, we can deterministically assign signs to the columns so that each row $(a_i)_i$ with $r$ nonzero entries satisfies
\[
\left|\sum_i a_i\sigma_i\right|\le\frac{r}{32h}+O(\ell_n h).
\]
The algorithm takes $O(N\ell_n^3 h^2)$ work and $O(\ell_n^4 h^2)$ span on CREW.
\end{lemma}

\begin{proof}
We use the walks of Ghaffari et al.~\cite{GGR23} and Giliberti et al.~\cite[Section~8]{GHY26}. Each column starts at zero and stops at $-1$ or $1$. We increase the step size as fewer columns remain undecided.

\textit{One stage.} Let $a_0=2^{16}h$. Split each row's nonzero entries into blocks of size $\ell_n a_0^2$, possibly with a shorter last block. All occurrences of a column share its walk. In each stage $a=a_0,a_0/2,\ldots,2$, let $K=\ell_n a$ and $M=\ell_n a^2$. Represent each column's value by $x_i/K$. In each of $T=2^{16}K^2$ steps, add a sign $\delta_i$ to $x_i$ if $|x_i|<K$, and let $\delta_i=0$ otherwise. Each block starts with at most $M$ undecided columns. We show that at most $M/4$ remain, as needed for the next stage.

\textit{Choosing the steps.} For one block, let $Y=\sum_i a_i x_i$, $Q=\sum_i x_i^2$, and let $\nu$ count its undecided columns. Primes denote values after one step. We want $Y$ to change little while the columns approach $\pm K$. With pairwise independent fair steps for the undecided columns, $Q$ increases by $\nu$ in expectation, since $Q'-Q=\nu+2\sum_i x_i\delta_i$.

We keep two scores per block, one for each direction $\epsilon\in\{-1,1\}$ of change in $Y$. We also penalize increases in $Q$ below $\nu/2$. Let $\eta=1/(64M)$. In each stage, initialize both scores to $T$ and multiply each by $1+z+z^2$ at every step, where
\[
z=\epsilon\eta(Y'-Y)+16\eta^2(\nu/2-(Q'-Q))
=-8\eta^2\nu+\eta\sum_i(\epsilon a_i-32\eta x_i)\delta_i.
\]
Since $K,\nu\le M$, the coefficients inside the sum have absolute value at most $5/2$ and $|z|<1/2$. The cross terms between distinct columns have mean zero, so $\mathbb{E}[z]=-8\eta^2\nu$ and $\mathbb{E}[z^2]\le\eta^2\nu\bigl((5/2)^2+64\eta^2\nu\bigr)\le7\eta^2\nu$. Thus the expected multiplier is at most one. By conditional expectations we choose the increments so the total score does not increase, then round each score up to an integer. For $B$ blocks the total starts at $2BT$ and gains at most $2B$ per step, so it never exceeds $4BT$. If $B=0$, any signs suffice.

\textit{Progress and balance.} Since $1+z+z^2\ge e^z$ for $|z|\le1/2$, we have $T\exp(\sum_t z_t)\le 4 B T$ for either direction. Since only initially undecided columns move, we have $Q_T-Q_0\le MK^2$. Summing the changes in $Y$ and $Q$ over the stage gives
\[
\eta|Y_T-Y_0|+8\eta^2\sum_{t=1}^T\nu_t
\le\ln(4B)+16\eta^2MK^2\le11\ell_n,
\]
where $\nu_t$ counts undecided columns before step $t$, $B\le n^{12}$ and $K^2=M\ell_n$. The first term bounds the change in $Y/K$ by $704K$. Every column still undecided at the end was counted in every $\nu_t$, so the second term bounds their number by $11\ell_n/(8\eta^2T)=11M/128<M/4$.

When we halve $K$, we also halve each $x_i$, rounding toward zero. This preserves fixed signs and changes $Y/K$ by at most $2M/K\le2K$. After the last stage at most $\ell_n$ columns per block remain undecided. Giving them arbitrary signs adds at most $4\ell_n$ to the error. Since $\sum_a a\le2a_0$, the error per block is at most $2^{11}\ell_n a_0$. Summing over at most $r/(\ell_n a_0^2)+1$ blocks gives the claimed bound.

The scores are polynomially bounded and the multipliers have common denominator $(64M)^4$, so $O(\log n)$-bit words suffice. Each step chooses signs using $O(N)$ records. Since $\sum_a K^2=O(\ell_n^2 h^2)$, the stated costs follow.
\end{proof}

\paragraph{Repeated halving.} As groups shrink, a small additive error becomes more important than a small relative error. For $t$ halvings, $1\le t\le\ell_n$, let $h_j=\min\{2^{\lceil\log_2 t\rceil},2^{\lfloor j/2\rfloor}\}$ when $j$ halvings remain after the current one. If a group has size $x$ and one child has size $x'$, the difference between the child counts is $2x'-x$. In both applications, this is a signed row sum with at most $x$ nonzero entries. Lemma~\ref{lem:det-signs} gives $|2x'-x|\le x/(32h_j)+O(\ell_n h_j)$.

Since $\sum_{j=0}^{t-1}1/h_j\le\sum_{j=0}^{t-1}(1/t+2^{-\lfloor j/2\rfloor})\le5$, products of the factors $1\pm1/(32h_j)$ stay between $1/2$ and $2$. Each additive error is then reduced by a factor of $2^j$ up to these constants, and $\sum_j h_j2^{-j}\le3$. Thus the initial and final counts satisfy
\begin{equation}\label{eq:det-halving}
\frac{x_0}{2^{t+1}}-O(\ell_n)\le x_t\le\frac{2x_0}{2^t}+O(\ell_n).
\end{equation}

\paragraph{Deleting vertices.} Consider a nonbase call on $H$ with $D=\Delta(H)$ and $m_H=|E(H)|$. Start with $V_+(H)$ and repeatedly keep the vertices with positive signs. Use one column per retained vertex and indicator rows for the retained set and its intersections with all nonempty neighborhoods.

For a sufficiently large constant $C$, let $t$ be the largest nonnegative integer with $D/2^t\ge C\ell_n$, taking $t=0$ if $D<C\ell_n$. Let $S$ be the set left after $t$ halvings. If $t=0$, deleting $S$ removes all edges. Otherwise, by~\eqref{eq:det-halving}, each vertex of degree at least $D-1$ has at least two neighbors in $S$. Since $D/2^t<2C\ell_n$, in either case $\Delta(H-S)\le D-2$, $|S|=O((n/D)\log n)$, and $\max_v|N_H(v)\cap S|=O(\log n)$. Each halving uses $O(m_H)$ records with $h_j=O(\log D)$. By Lemma~\ref{lem:det-signs}, the $O(\log D)$ halvings take $O(m_H\log^3 n\log^3 D)$ work and $O(\log^4 n\log^3 D)$ span in total. We then apply Lemma~\ref{lem:split} to $H-S$ and color the two children recursively in parallel using disjoint subpalettes.

\paragraph{Balancing the designated missing colors.} In $\proc{AllStars}$, we reinsert $S$ and assign each uncolored edge to one center as in Section~\ref{sec:all-stars}. For each current center, we balance the designations in its neighborhood and among its nearby centers. These sets have sizes at most $D$ and $O(D\log n)$, respectively. We list adjacent centers and pairs of centers with a common neighbor, removing duplicates by sorting. This uses $O(m_H\log n)$ records since $\sum_v|N_H(v)\cap S|^2=O(m_H\log n)$.

We use the notation $\chi_0,\chi,\chi'$ of Section~\ref{sec:restore}, with deterministic balancing in place of missing-color randomization. We use the initial designations and palette passes of Section~\ref{sec:randomize}. At the start of each pass, let $W$ consist of all represented vertices whose designated colors lie in its subpalette. In each set $A$ to be balanced, we group the vertices of $A\cap W$ by the bits already processed. We want roughly half of each group to have zero as the next bit.

In each phase, every $v\in W$ queries $K_\eta(p,v)$, where $\eta$ is the current coloring and $p$ is the pair containing $\varphi(v)$, even if $v$ is isolated in $H_\eta(p)$. We use one row per group and one column per distinct queried component. A vertex contributes $+1$ to its component's coefficient in each of its groups if its next bit is zero and $-1$ otherwise. Only path endpoints and isolated vertices contribute, so each coefficient has absolute value at most two. Flipping a component reverses all its contributions. Thus the signed row sum is exactly the difference between the two child counts. We apply Lemma~\ref{lem:det-signs} with $h=h_j$ when $j$ phases remain after this one. We flip the components receiving negative signs and update all participating designations in them, including those outside the sets being balanced.

After $b=\lfloor\log_2(D+1)\rfloor$ phases, each final group corresponds to one color, so by~\eqref{eq:det-halving} its size is $O(|A|/2^b+\log n)=O(\log n)$. The second pass, if needed, leaves colors outside its subpalette unchanged. We use Lemmas~\ref{lem:batched-components} and~\ref{lem:parallel-flips} for the queries and flips. Reusing each vertex's component label in all its groups gives $O(m_H)$ queries and $O(m_H\log n)$ records per phase. Since $h_j=O(\log D)$, balancing takes $O(m_H\log^4 n\log^3 D)$ work and $O(\log^4 n\log^3 D)$ span per round.

\paragraph{Selecting compatible fan options.} Since balancing preserves the uncolored edges and their assignments, $\lambda_\chi=\lambda_{\chi_0}=\sum_{u\in S}d_u$. Suppose $\lambda_\chi>0$. By Lemma~\ref{lem:fan-options}, we construct at least $d_u/3$ options with disjoint leaf sets at each center $u$. Each option has a leaf designating its terminal color, and only $O(\log n)$ neighbors of $u$ designate any given color. Keeping one option per terminal color thus leaves $\Omega(d_u/\log n)$ options at $u$. Let $R$ be the total number kept, so $R=\Omega(\lambda_\chi/\log n)$.

We first choose which color pairs to use and then which options to keep. Give each kept option $\hat{F}$ at $u$ the label $(\varphi(u),\psi(\hat{F}))$. For a nontrivial c-fan or a t-fan, this is its required pair $\pi_{\hat{F}}$. For a trivial c-fan, the label is used only for selection and its two colors may coincide.

\textit{Counting conflicts.} As in Section~\ref{sec:all-stars}, two options conflict if their vertex sets intersect. Let $f$ count conflicting pairs at distinct centers and let $f_{\mathrm{id}}$ count those with identical labels. Each vertex occurs as a leaf $O(\log n)$ times, at most once per neighboring center. An option has at most $D$ leaves, of which only $O(\log n)$ are centers, each with at most $D$ options. Thus $f=O(RD\log n)$. A conflicting option with the same label must be at one of the $O(\log n)$ nearby centers designating the same first color. Each has at most one such option, so $f_{\mathrm{id}}=O(R\log n)$. At each vertex we pair leaf occurrences with one another and with options centered there, removing duplicates by sorting. The $O(m_H)$ leaf occurrences and options thus give $O(m_H\log n)$ records.

\textit{Choosing labels.} Let $p$ and $q$ be the largest powers of $1/2$ at most $1/(16D)$ and $R/(4(R+f_{\mathrm{id}}+pf))$, respectively. Thus $p=\Theta(1/D)$ and $q=\Omega(1/\log n)$. Consider selecting each distinct label independently with probability $p$. Give each option with a selected label one point. For each such option and each other selected label, subtract one point per distinct color shared by the two labels. Subtract $q$ for each of the $f$ conflicts whose two options have selected labels.

Each color belongs to at most $2(D+1)-1=2D+1$ distinct labels, so each option can lose at most $4D$ points for shared colors. The conflict penalty applies with probability $p$ for identical labels and $p^2$ otherwise. Hence the expected score is at least $pR - 4Dp^2R - qp (f_{\mathrm{id}}+pf) \ge pR/2$. Round the label probabilities without decreasing the expected score. Keep only selected labels sharing no color with another selected label. The shared-color penalties cover every option discarded this way. Thus, if $R'$ options and $f'$ conflicts remain, then $R'-qf'\ge pR/2$. At most one option remains per center since all its labels have the same first color.

\textit{Choosing options.} If we select each remaining option independently with probability $q$, the expected number selected minus the expected number of conflicts between selected options is
\[
qR'-q^2 f'\ge pqR/2=\Omega\!\left(\frac{\lambda_\chi}{D\log^2 n}\right).
\]
Round without decreasing this score and flag the option with larger identifier in each selected conflict. The unflagged selected options are vertex-disjoint, and at least the displayed number survive. Any two required pairs are identical or color-disjoint.

We count a label with two equal entries only once for that color. To compute the shared-color penalty for a color, multiply the sum of its labels' probabilities by the same sum weighted by their option counts. Subtract the weighted sum of squared probabilities to exclude each label's pairing with itself. For identical-label conflicts use the label's probability only once. Thus both steps use $O(m_H\log n)$ records and together take $O(m_H\log^3 n)$ work and $O(\log^3 n)$ span.

\paragraph{Choosing the prefixes.} We rotate and color the surviving trivial c-fans and rotate both trails of each surviving t-fan. By vertex-disjointness and Lemma~\ref{lem:rotation}, these operations preserve properness and leave the surviving nontrivial c-fans unchanged. We start with their short prefixes and use the alternating paths of the unsuccessful fans to decide which prefixes to change.

\begin{lemma}[Choosing prefixes deterministically]\label{lem:det-prefixes}
Given $g\ge1$ vertex-disjoint nontrivial c-fans whose required pairs are identical or color-disjoint, we can deterministically choose their prefixes so that $\Omega(g/\log D)$ of them have a usable terminal leaf after all rotations, using $O(m_H\log^2 n)$ work and $O(\log^3 n)$ span on CREW.
\end{lemma}

\begin{proof}
A fan succeeds if the terminal leaf of its chosen prefix is usable after all rotations in the sense of Definition~\ref{def:usable}. In a temporary copy of the coloring, rotate every short prefix. If at least half the fans succeed, keep these choices. Otherwise, for each unsuccessful fan $F$, let $P_F$ be the path for its required pair joining its center to its short-prefix terminal. Let $A_F$ contain $F$ and every other fan whose two prefix choices give different colors to some edge of $P_F$, counting $\bot$ as a possible value.

\textit{Why one switch suffices.} We claim that $F$ succeeds if exactly one fan in $A_F$ switches to its long prefix, regardless of the choices outside $A_F$. If $F$ itself switches, first make all changes outside $A_F$. These changes preserve $P_F$ and leave $F$ valid by vertex-disjointness. Thus the short prefix still fails and the long one succeeds by the prefix rule following Definition~\ref{def:usable}. If the switch in $A_F$ is made by another fan $G$, every changed edge of $P_F$ meets the center of $G$. Let $v$ be the leaf of one such edge. Since the fans are vertex-disjoint, $v$ is internal to $P_F$ and no other edge at $v$ changes. Thus $v$ now misses the old edge color. Follow $P_F$ from $v$ away from the center of $G$. This unchanged segment ends at one original endpoint. Both ends now have degree one in the two-color graph, so the segment forms an entire component. The original endpoints are therefore separated and the short-prefix terminal is usable.

\textit{Choosing the switches.} For a fixed pair, the paths are distinct components since their endpoints belong to disjoint fans. Different pairs are color-disjoint, so the paths are edge-disjoint. Using Lemma~\ref{lem:batched-components}, we query each fan's center and short-prefix terminal for its required pair. The component labels identify the paths $P_F$, and the indexed trails identify the fans that can change their edges. Sorting and removing duplicates gives all sets $A_F$ using $O(m_H)$ records. Each fan can change at most $D$ edges, so $\sum_F|A_F|\le g(D+1)$. Of the more than $g/2$ sets, at least $g/4$ have size at most $4(D+1)$. Group these sets by size into the $O(\log D)$ intervals $[s,2s)$ for powers of two $s\ge1$. The largest class contains $\Omega(g/\log D)$ sets.

For each set in this class, count its switches and subtract the number of ordered pairs of distinct switches. With $z$ switches the score is $z-z(z-1)=z(2-z)$, which equals one for $z=1$ and is nonpositive otherwise. If each fan switches independently with probability $1/(4s)$, a set of size $k$ has expected score
\[
\frac{k}{4s}-\frac{k(k-1)}{16s^2}\ge\frac18.
\]
Rounding without decreasing the total expected score gives exactly one switch in at least an eighth of the sets. To count ordered pairs in expectation, square the sum of switch probabilities and subtract the sum of their squares. Thus one record per membership suffices, giving the stated costs over $O(\log n)$ rounding steps.
\end{proof}

\paragraph{Coloring all stars together.} If any nontrivial c-fans survive, we apply Lemma~\ref{lem:det-prefixes} and rotate the chosen prefixes. In the resulting coloring $\chi'$, we mark the terminal edge of each rotated prefix if its terminal leaf is usable. For each surviving t-fan, we mark the edge to the usable terminal leaf with the smallest identifier. We mark each edge with its option's required pair and apply the joint-coloring procedure of Section~\ref{sec:all-stars} to the distinct required pairs of the marked edges, leaving the marked edge with the smallest identifier uncolored on each odd cycle.

By the proof of Lemma~\ref{lem:all-stars-coloring}, every surviving t-fan has a usable terminal leaf, and joint coloring preserves properness and colors at least two thirds of the marked edges for any choice of the omitted edge on each odd cycle. Each surviving trivial c-fan already colors one edge. Thus, by Lemma~\ref{lem:det-prefixes}, $k$ survivors give a decrease of $\Omega(k/\log D)$, hence $\Omega(\lambda_\chi/(D\log^2 n\log D))$. Starting with fewer than $n^2$ uncolored edges, $O(D\log^3 n\log D)$ rounds suffice. Balancing dominates each round, giving
\begin{equation}\label{eq:det-all-stars}
O(m_HD\log^7 n\log^4 D)\text{ work and } O(D\log^7 n\log^4 D)\text{ span}.
\end{equation}

\paragraph{Coloring one star at a time.} In $\proc{OneStar}$, we change only the missing-color randomization step of Section~\ref{sec:one-star}. We use the same palette passes as above, balancing only the neighborhood of the current center in the graph already present. Paired colors agree on earlier bits, so each queried component contributes to at most one group. Two opposite contributions already split evenly. Within each group, order the remaining contributing components by identifier, weighting each by its one or two contributions. Send the prefix whose weight is closest to half the total to one child and the rest to the other. As before, update all participating designations in flipped components.

Since each weight is at most two, each child receives at most $x/2+1$ of its parent's $x$ vertices. After $b$ phases, each color in the subpalette is therefore designated by at most $D/2^b+2<4$ neighbors. Thus at most three options share a terminal color. By Lemma~\ref{lem:fan-options} and the proof of Lemma~\ref{lem:one-star-round}, each round colors at least $d_u/9$ edges. Each star takes $O(\log D)$ rounds, each using $O(m_H\log n\log D)$ work and $O(\log n\log D)$ span by the same cost analysis as in Section~\ref{sec:one-star}. Since $|S|=O((n/D)\log n)$, the total is
\begin{equation}\label{eq:det-one-star}
O(m_H(n/D)\log^4 n)\text{ work and } O((n/D)\log^4 n)\text{ span}.
\end{equation}

\begin{proof}[Proof of Theorem~\ref{thm:det-general}]
As in Section~\ref{sec:analysis}, let $D_H=\Delta(H)$ at the beginning of each call. Comparing~\eqref{eq:det-all-stars} and~\eqref{eq:det-one-star}, in each nonbase call we use $\proc{AllStars}$ if $D_H^2\ell_n^3\ell_{D_H}^4\le n$ and $\proc{OneStar}$ otherwise. The correctness argument of Section~\ref{sec:analysis} applies unchanged, since deleting $S$ lowers the maximum degree by at least two, Lemma~\ref{lem:split} allows us to assign disjoint subpalettes to the two children, and both procedures complete the coloring while preserving properness. As before, we skip empty children, color matchings directly, and maintain separate records for parallel calls. We use sorting to group repeated write requests and break ties by identifier, ensuring that the algorithm satisfies the CREW restriction.

To bound both the span and the work per edge, consider any recursive path starting at the root. Along its nonbase calls, we sum the smaller of $D_H\ell_n^7\ell_{D_H}^4$ and $(n/D_H)\ell_n^4$. Since each child has at most half its parent's maximum degree, the first expression decreases by at least a factor of two and the second at least doubles. Consequently, we switch from $\proc{OneStar}$ to $\proc{AllStars}$ at most once, and the sum over each part of the path is at most twice its largest term. The smaller expression is bounded by $\Delta\ell_n^7\ell_\Delta^4$ and by the geometric mean
\[
\sqrt{n}\,\ell_n^{11/2}\ell_{D_H}^2\le\sqrt{n}\,\ell_n^{15/2}.
\]
Thus, the sum along any recursive path is $O(\min\{\Delta\log^7 n\log^4\Delta,\sqrt{n}\log^{15/2}n\})$. The additional cost of deletion, splitting, and indexing along the path is $O(\log^4 n\log^4\Delta)$, which fits within this bound.

Since the two recursive calls run in parallel, the maximum sum of the local spans along a path gives $O(\min\{\Delta\log^7 n\log^4\Delta,\allowbreak\sqrt{n}\log^{15/2}n\})$ span. As in Section~\ref{sec:analysis}, we charge each call's local work equally to its edges. The calls containing any original edge form a single path starting at the root. Applying the same path bound to each edge and summing over all $m$ edges gives $O(m\min\{\Delta\log^7 n\log^4\Delta,\allowbreak\sqrt{n}\log^{15/2}n\})$ work.
\end{proof}

\section{Faster Deterministic Coloring for Low Degrees}\label{sec:det-low}

In Section~\ref{sec:faster-span}, we speed up the high-degree algorithm and lower the degree cutoff. To keep the low-degree regime from determining the overall deterministic span bound, we first improve the span bound of Theorem~\ref{thm:det-general} for graphs of polylogarithmic maximum degree, at the cost of a larger polynomial work bound. Our deterministic algorithm matches the span bound of the randomized algorithm in Corollary~\ref{cor:all-stars} up to an additive $O(\log^3 n)$ term. We use the recursion of Section~\ref{sec:algorithm} and make two changes. First, in each nonbase call on $H$ with $D=\Delta(H)$, we deterministically find a set $S$ whose deletion lowers the maximum degree by at least two and such that every vertex has only $O(\log D)$ neighbors in $S$, improving the $O(\log n)$ guarantee of Section~\ref{sec:det-general}. Second, we speed up the deterministic balancing step of Chae et al.~\cite[Lemma~B.7]{CGHLLPY26} for polylogarithmic palette sizes and use it in the multi-center procedure of Lemma~\ref{lem:multi-center}.

\begin{theorem}\label{thm:det-low}
Given an $n$-vertex simple graph $G$ of polylogarithmic maximum degree $\Delta\ge2$, our deterministic CREW PRAM algorithm computes a proper $(\Delta+1)$-edge coloring using polynomial work and $O(\Delta\log^2 n\log^3\Delta+\log^3 n)$ span.
\end{theorem}

\begin{proof}
We color matchings directly. Consider a nonbase recursive call on $H$ with $D=\Delta(H)\ge2$. As before, we use the palette $[D+1]$ throughout the call.

\textit{Deleting vertices.} Since we reinsert all vertices of $S$ together, we do not need the bound on $|S|$ used by $\proc{OneStar}$. It suffices to impose two local conditions on the number of neighbors of each vertex in $S$. If $D\le256\ell_D$, let $S=V_+(H)$. Otherwise, consider assigning each vertex of $V_+(H)$ an independent uniform symbol in $[D]$ and including it in $S$ if its symbol is at most $128\ell_D$. For each vertex $v$, let $X_v=|N_H(v)\cap S|$ and define the bad event
\[
B_v=\{X_v>256\ell_D\}\cup\{\deg_H(v)\ge D-1,\ X_v<2\}.
\]
We have $\mathbb{E}[X_v]=128\ell_D\deg_H(v)/D\le128\ell_D$, and if $\deg_H(v)\ge D-1$, then $\mathbb{E}[X_v]\ge64\ell_D$. Applying Lemma~\ref{lem:chernoff} with $\delta=1$ for the upper tail and $\delta=1/2$ for the lower tail gives $\Pr[B_v]\le e^{-128\ell_D/3}+e^{-8\ell_D}\le2D^{-8}$.

We omit impossible events. Each remaining event depends on at most $D$ symbols, each of which appears in at most $D$ events. Thus, $|\Gamma(B_v)|\le D^2$, including $B_v$ itself, and
\[
\sum_{A\in\Gamma(B_v)}\sqrt{\Pr[A]}\le D^2\sqrt{2D^{-8}}=\frac{\sqrt{2}}{D^2}<\frac14,
\]
since $D>256\ell_D$. To test $B_v$, a counter reads the symbols in vertex order and counts the neighbors of $v$ included in $S$. It uses at most $D+3\le D^8/2\le1/\Pr[B_v]$ states, including two terminal states. We can construct all transition tables in parallel. Thus, Lemma~\ref{lem:det-lll} gives an assignment avoiding all bad events using polynomial work and $O(\log^2 n(\log\log n)^{O(1)})$ span.

In either case, every vertex has at most $256\ell_D$ neighbors in $S$, and every vertex outside $S$ of degree at least $D-1$ loses at least two incident edges. Thus, $\Delta(H-S)\le D-2$.

\textit{Splitting and coloring recursively.} By Lemma~\ref{lem:split}, we split $H-S$ into two edge-disjoint subgraphs with maximum degrees $D_1,D_2\le\lfloor D/2\rfloor$ satisfying $(D_1+1)+(D_2+1)\le D+1$. We color these subgraphs recursively in parallel using disjoint subpalettes. Their colorings together give a proper coloring of $H-S$.

\textit{Coloring the stars.} We reinsert all vertices of $S$, leaving precisely the edges incident to $S$ uncolored. Let $q=D+1$. The coloring of $H-S$ gives a proper partial coloring of $H$ from $[q]$, and $S$ meets every uncolored edge. Since $H$ is simple with maximum degree $q-1$, for every $s\in S$ and $v\in N_H(s)$ we have $\deg_H(v)+\operatorname{mult}_H(s,v)=\deg_H(v)+1\le q$. Thus, Lemma~\ref{lem:multi-center} applies with
\[
d_{\mathrm{ctr}}=\max_{v\in V(H)}|N_H(v)\cap S|=O(\log D).
\]
The procedure uses $O(q\log q\,(d_{\mathrm{ctr}}+\log q)\log n)$ phases. After a one-time preprocessing step, all steps of a phase other than balancing take $O(\log n)$ span~\cite[proof of Lemma~B.6]{CGHLLPY26}. We show how to reduce the deterministic span of each bit round of balancing from $O(\log^2 n)$ to $O(\log n)$.

\textit{Faster deterministic balancing.} At the beginning of a phase, let $k_s$ be the number of uncolored edges incident to $s\in S$ and let $K=\sum_{s\in S}k_s$. As in Lemma~\ref{lem:multi-center}, an uncolored edge joining two centers contributes twice to $K$. If $K=0$, we are done. Otherwise, all centers are initially eligible, and we choose a designated missing color at every represented vertex.

We use the palette passes of Sections~\ref{sec:randomize} and~\ref{sec:det-general}. Let $b=\lfloor\log_2 q\rfloor$. We use the first and last $2^b$ colors of the palette, skipping the second pass if the subpalettes coincide. In each pass, we index its colors by binary strings of length $b$. In bit round $j$, we pair colors differing only in their $j$-th bit. A sign of $+1$ leaves a component unchanged and a sign of $-1$ flips it. Each vertex whose designated color lies in the subpalette queries the component of the pair containing that color. We use Lemmas~\ref{lem:batched-components} and~\ref{lem:parallel-flips} for the queries and flips, updating the designated colors even at isolated vertices. This preserves properness, the validity of all designations, and the bits already fixed in the pass.

For polylogarithmic $q$, a polynomial-size list of sign vectors suffices to achieve the bias we need. Let $r=\ell_q$ and $\varepsilon=2^{-8r^2}$. Since $q\le\Delta+1$, we have $r=O(\log\log n)$ and $1/\varepsilon=2^{O((\log\log n)^2)}=n^{o(1)}$. Thus, $nq/\varepsilon$ is polynomial in $n$. By the small-bias construction of Section~\ref{sec:prelim}, we can construct such a list with $nq$ coordinates and bias at most $\varepsilon$ using polynomial work and $O(\log^2 n)$ span. We construct the list once per call. In each bit round, we index each represented component by its color-pair index and the rank of its smallest vertex identifier among the represented vertices of $H$. This uses at most $nq$ coordinates. Unqueried isolated vertices require no records.

Following Chae et al.~\cite[Lemma~B.7]{CGHLLPY26}, for each center $s\in S$, let $\Gamma_s^{\mathrm{nbr}}$ and $\Gamma_s^{\mathrm{ctr}}$ be the multisets of designated missing colors of its neighbors and its nearby centers, respectively. We have $|\Gamma_s^{\mathrm{nbr}}|\le q-1$ and $|\Gamma_s^{\mathrm{ctr}}|\le q(d_{\mathrm{ctr}}+1)$, since each of the at most $q$ vertices in $\{s\}\cup N_H(s)$ accounts for at most itself and $d_{\mathrm{ctr}}$ adjacent centers.

In each bit round, we group the entries in the current subpalette by the bits already fixed in this pass. At each eligible center, we test every nonempty prefix class of each multiset. Fix one such class and let $k$ be its number of entries, counting multiplicities. Since $d_{\mathrm{ctr}}\le D=q-1$, we have $1\le k\le q(d_{\mathrm{ctr}}+1)\le q^2$.

Let $Y=\sum_i a_i\sigma_i$ be the number of entries with bit $j$ equal to zero minus the number with bit $j$ equal to one after the flips, where $\sigma_i$ is the sign of component $i$ and $a_i$ is its contribution to the difference before the flips. Each entry contributes only to the component of the pair containing its designated color, so $\sum_i|a_i|\le k$. Each vertex contributes at most one entry to the tested multiset, and only path endpoints and isolated vertices can miss a color of the pair. Thus, $|a_i|\le2$ and $\sum_i a_i^2\le2k$. A test fails if $|Y|>32\sqrt{rk}$. For a uniformly chosen vector from the list, we claim that
\[
\mathbb{E}[Y^{2r}]
\le (2r-1)!!\left(\sum_i a_i^2\right)^r+2\varepsilon k^{2r}
\le 2(4rk)^r.
\]
For every term in the expansion of $Y^{2r}$ in which each index occurs an even number of times, we can pair the $2r$ positions so that the two positions in each pair have the same index. Since every such term has a nonnegative coefficient, summing over all pairings gives an upper bound on their total contribution. Each pairing contributes $(\sum_i a_i^2)^r$, and there are $(2r-1)!!\le(2r)^r$ pairings. In every other term, the product of the signs reduces to a product over a nonempty set of distinct coordinates, whose expectation has absolute value at most $2\varepsilon$ by the bias guarantee. The sum of the absolute values of the coefficients of these terms is at most $(\sum_i|a_i|)^{2r}\le k^{2r}$, and $2\varepsilon k^{2r}\le1$ since $k\le q^2\le2^{2r}$. Thus, by Markov's inequality,
\[
\Pr[|Y|>32\sqrt{rk}]
\le\frac{2(4rk)^r}{(1024rk)^r}
=2\cdot256^{-r}\le\frac{1}{64qr},
\]
where the last inequality follows from $q\le2^r$ and $r\ge2$.

Each eligible center $s$ has at most $2q$ tests per bit round, each of weight $k_s/K$. These weights remain fixed throughout balancing since flips preserve the set of uncolored edges. Thus, the expected total weight of the failed tests in a round is at most
\[
\sum_{s\in S}2q\cdot\frac{k_s}{K}\cdot\frac{1}{64qr}
=\frac{1}{32r}.
\]

We evaluate all vectors in parallel and choose one minimizing the total weight of the failed tests, breaking ties by the index of the vector. Since the minimum is at most the average, this weight is at most $1/(32r)$. We compute the component contributions by sorting and segmented sums. For each vector, we compute $Y$ for every test, compare $Y^2$ with $1024rk$, and sum the integer weights $k_s$ of the failed tests. A parallel minimum identifies the chosen vector, and we perform the corresponding flips. Since there are polynomially many vectors and tests and all sums have polynomial magnitude, each bit round takes polynomial work and $O(\log n)$ span on CREW. We can reuse the list since the argument holds for every fixed state at the beginning of a round.

We drop each eligible center with a failed test for the remainder of the phase, keeping its designation in the corresponding multisets of other centers. Over at most $2r$ bit rounds, the dropped centers account for at most $2r\cdot K/(32r)=K/16$ uncolored incidences. Thus, the remaining centers retain at least $15K/16$, exceeding the required $3K/4$.

To bound the multiplicities at a surviving center $s$, consider either multiset. Since every test at $s$ passes, each child count $k'$ of a prefix class containing $k$ entries satisfies
\[
k'\le\frac{k}{2}+16\sqrt{rk},
\qquad
\sqrt{k'}\le\sqrt{\frac{k}{2}}+16\sqrt{r}.
\]
Let $k_{\mathrm{init}}$ be the number of entries in the subpalette at the beginning of a pass and let $k_{\mathrm{fin}}$ be the multiplicity of any color in that subpalette at the end of the pass. Iterating the inequality over the $b$ bit rounds gives
\[
\sqrt{k_{\mathrm{fin}}}
\le\sqrt{\frac{k_{\mathrm{init}}}{2^b}}
+16\sqrt{r}\sum_{j=0}^{b-1}2^{-j/2}.
\]
Since $2^b>q/2$ and $r=O(\log q)$, we obtain $k_{\mathrm{fin}}=O(k_{\mathrm{init}}/q+\log q)$. Thus, every color in the subpalette occurs $O(\log q)$ times in $\Gamma_s^{\mathrm{nbr}}$ and $O(d_{\mathrm{ctr}}+\log q)$ times in $\Gamma_s^{\mathrm{ctr}}$. The subpalettes cover the entire palette, and the second pass, if needed, leaves the multiplicities of colors outside its subpalette unchanged. This gives both multiplicity guarantees of Chae et al.~\cite[Lemma~B.7]{CGHLLPY26}.

The remaining steps of the multi-center procedure are unchanged. Thus, each phase takes $O(\log q\log n)$ span. The preprocessing for the sign vectors and the prefix choices~\cite[Lemma~B.10]{CGHLLPY26} takes $O(\log^2 n)$ span once per call. Multiplying the phase count by the span per phase and including this preprocessing, we complete the coloring of $H$ using polynomial work and $O(q\log^2 q\,(d_{\mathrm{ctr}}+\log q)\log^2 n)=O(D\log^2 n\log^3 D)$ span.

\textit{Total work and span.} As in Section~\ref{sec:analysis}, there are fewer than $2n$ recursive calls. The local work of each call is polynomial, so the total work is polynomial. Along any recursive path, the maximum degree decreases by at least a factor of two, so the sum of the degrees is at most $2\Delta$. Thus, coloring the stars contributes $O(\Delta\log^2 n\log^3\Delta)$ span. Since $\log\Delta=O(\log\log n)$, deletion, splitting, and record construction together contribute $O(\log\Delta\log^2 n(\log\log n)^{O(1)})=O(\log^3 n)$ span along the path. The recursive calls run in parallel, so the total span is $O(\Delta\log^2 n\log^3\Delta+\log^3 n)$.
\end{proof}

In Section~\ref{sec:faster-span}, we use Theorem~\ref{thm:det-low} to color low-degree graphs and the faster balancing procedure above to complete the coloring of the residual multigraph in the high-degree regime.

\section{Faster RNC and Quasi-NC Algorithms}\label{sec:faster-span}

Our goal in this section is to improve the randomized and deterministic span bounds while retaining polynomial work and $n^{O(\log^2 n)}$ work, respectively. Corollary~\ref{cor:all-stars} and Theorem~\ref{thm:det-low} already give us the algorithms we need for the low-degree regime. The main challenge is to speed up the high-degree algorithms of Chae et al.~\cite{CGHLLPY26} and lower the degree cutoff. We use their structural results on regular completion and contraction of odd sets, as well as several of their coloring procedures. We give separate analyses of how to extract color classes, how to color the remaining edges, including the withheld matching, and how to derandomize these steps. Informally, Chae et al.~\cite[Section~4]{CGHLLPY26} use several successive weighted perfect matching computations to construct a list of color classes for each block and then choose one class from the list. We choose the weights so that a single computation per block suffices, even when we process many blocks in parallel. We also reduce the residual degree $d_{\mathrm{res}}$ at the end of extraction from $\Theta(\log^4 n)$ to $\Theta(\log^2 n)$. To color the matching set aside during extraction, their analysis~\cite[Section~5.2]{CGHLLPY26} requires $\Delta$ to be at least a sufficiently large multiple of $d_{\mathrm{res}}^2\log n$. We show that a sufficiently large multiple of $d_{\mathrm{res}}^2$ suffices. Together, these improvements lower the cutoff from $\Theta(\log^9 n)$ to $\Theta(\log^4 n)$. For the complexity-class statements, we may first remove isolated vertices and relabel the remaining vertices consecutively, since isolated vertices do not affect the edge coloring problem.

\paragraph{Overview.} We handle graphs of bounded order directly. Let $h=\lceil\log_2\ell_n\rceil$ and let $C$ be a sufficiently large integer constant. For $\Delta\le C\ell_n^4$, Corollary~\ref{cor:all-stars} and Theorem~\ref{thm:det-low} give $O(\ell_n^6 h^3)$ span. We show that for $\Delta>C\ell_n^4$ the randomized and deterministic span bounds are $O(\ell_n^6 h^2)$ and $O(\ell_n^7)$, respectively. Following Chae et al.~\cite{CGHLLPY26}, we make the graph regular and contract certain odd sets. We extract color classes from the contracted graph, setting aside a matching for later. We then color the residual multigraph, the withheld matching, and the interiors of the contracted sets, in this order. We make three changes.
\begin{enumerate}[itemsep=1pt]
\item We use a common potential to assign weights within each block. These weights account for the combined effect of the classes chosen in parallel on the graph that remains.
\item At the smaller residual degree, the failure probabilities for distributing the residual edges among smaller palettes can be too large for a union bound over all vertices. Since each choice affects only a few tests, we use the Lov\'asz local lemma.
\item For each withheld edge, we maintain a list of ways to color it. We bound how often two switches belong to the same connected component of a candidate's agreement forest to show that enough choices remain for every edge.
\end{enumerate}
For the steps we use from Chae et al.~\cite[Sections~3--7]{CGHLLPY26}, we follow their notation, constants, and numbering unless stated otherwise. We first give the randomized algorithm and then derandomize the steps that use randomness.

In the rest of this section, we assume $\Delta>C\ell_n^4$ unless stated otherwise. For convenience, we summarize the main parameters below.
\begin{center}
\begin{tabular}{@{}lll@{}}
\toprule
Parameter & Meaning & Order \\
\midrule
$g$ & Number of color groups & $\Theta(\ell_n h)$ \\
$k_{\mathrm{sub}}$ & Number of subpalettes per group & $\Theta(h)$ \\
$b$ & Minimum block degree after splitting & $\Theta(\ell_n)$ \\
$p$ & Power in the potential & $\Theta(\ell_n)$ \\
$S_0$ & Parameter for grouping the blocks & $\Theta(\ell_n^3)$ \\
$d_{\mathrm{stop}},d_{\mathrm{res}}$ & Stopping parameter and residual degree & $\Theta(\ell_n^2)$ \\
$Q$ & Number of active colors & $\Theta(\ell_n^2)$ \\
$K$ & Number of outside colors & $\Theta(\Delta)$ \\
\bottomrule
\end{tabular}
\end{center}

\subsection{Preparing the graph}\label{sec:faster-prepare}

Following Chae et al.~\cite[Lemmas~3.1 and~3.4]{CGHLLPY26}, we construct a simple $\Delta$-regular completion of $G$ on $4n$ vertices and contract disjoint odd sets $U$ with $|U|=O(\Delta)$ and $|\partial U|<(1-\delta_{\mathrm{cut}})\Delta$, where $\delta_{\mathrm{cut}}=2^{-35}$. We use the blocks of~\cite[Definition~2.2]{CGHLLPY26}. The objects of a block are edges and individual incidences to an auxiliary vertex called the hub. In a block of degree $d$, each nonhub vertex is incident to exactly $d$ objects. Initially, deficit incidences make up the degree of each contracted vertex. A complete class covers every nonhub vertex exactly once, so its real edges form a matching. Let $\alpha=2^{-26}$. In the graph induced by the uncontracted vertices, call a vertex eligible if it has at least $(1-\alpha)\Delta$ neighbors of degree at least $(1-\alpha)\Delta$. An edge between eligible vertices qualifies if there are at least $\Delta^2/(16C_{\mathrm{int}})$ walks of length three between its endpoints, with $C_{\mathrm{int}}$ as in~\cite[Section~3]{CGHLLPY26}. As in~\cite[Section~3.2]{CGHLLPY26}, we find a maximal matching of qualifying edges and extend it to a maximal matching on the eligible vertices.

We put each edge of the extended matching in the reserve independently with probability $\alpha$. We replace each reserve edge by one incidence to the hub at each endpoint. We defer the edges of the initial matching that lie outside the reserve. A deferred edge can be used either as an edge or as two separate incidences. We call the remaining objects, including the dummy copies added below, fixed. Throughout the extraction, we use the original neighborhoods in the graph induced by the uncontracted vertices. For each such neighborhood, we distinguish both incidences of every deferred edge meeting it. Initially there are at most $2\Delta$ such incidences. Each reserve decision contributes at most two endpoints to a given neighborhood, and the sum of the squared contributions is at most $2\Delta$. By Lemma~\ref{lem:bounded-differences} and a union bound, the number of reserve endpoints in every neighborhood differs from its mean by at most $\alpha\Delta/100$ with high probability. Thus each neighborhood contains at most $2\alpha\Delta$ reserve endpoints and at least $\alpha\Delta/20$ if it contains at least $\Delta/10$ endpoints of the extended matching.

\paragraph{Preparing the tables.} We modify the construction of the tables and dummy edges in~\cite[Lemmas~3.10--3.11]{CGHLLPY26}. Let $d_{\mathrm{stop}}$ be a sufficiently large integer multiple of $\ell_n^2$. We stop extracting classes when the degree first drops to at most $2d_{\mathrm{stop}}$. Let $d_{\mathrm{res}}$ be the degree at that point.

A row is an uncontracted vertex with a contracted neighbor of multiplicity at least $\delta_{\mathrm{cut}}\Delta/4$, and the columns are the contracted vertices. We call a row--column pair heavy if its multiplicity is at least $\Delta/(2C_{\mathrm{mult}}h)$. We use the table constants of~\cite[Section~3.3]{CGHLLPY26}, increasing $C_{\mathrm{mult}}$ if needed. Let $g$ be a sufficiently large integer multiple of $\ell_n h$ rounded up to a power of two. We construct $g$ tables on the heavy pairs as in~\cite[Lemma~3.10]{CGHLLPY26}, using the same rounding parameter of order $\ell_n^2$, a walk of $\Theta(\ell_n)$ steps, and the same constant band lengths. Each table specifies how to distribute the heavy copies in one color group. Its support joins a row to a column whenever their entry is positive. If there are no heavy pairs, all tables are zero.

Each row and column has at most $2C_{\mathrm{mult}}h$ heavy neighbors, fewer than the rounding parameter. For every heavy pair, the multiplicity divided by $\Delta$ is at least $1/(2C_{\mathrm{mult}}h)$, so the initial rounding error of $O(1/\ell_n^2)$ in the mean of a scaled entry gives a relative error of $o(1)$. The cycle removal and shift arguments are unchanged. Since $g/(2C_{\mathrm{mult}}h)$ is a sufficiently large multiple of $\ell_n$, Lemma~\ref{lem:chernoff} and a union bound show that the average entry of each heavy pair is within a factor of $1\pm\varepsilon_{\mathrm{rel}}/2$ of its multiplicity divided by $\Delta$. In each table, the sum at a row is its heavy degree divided by $\Delta$, and the sum at a column is at most its heavy degree divided by $\Delta$ plus $\delta_{\mathrm{cut}}/128$. Every positive entry is at least $1/k_{\mathrm{tab}}$, and each support component has at most $C_{\mathrm{tab}}$ vertices.

We pre-clear each pair of adjacent contracted vertices that belongs to a common support component of some table or has multiplicity at least $\Delta/(2C_{\mathrm{mult}}h)$. We add $2d_{\mathrm{stop}}$ dummy copies of each such pair, replacing one deficit incidence at each endpoint per copy. The number of deficit incidences used at any vertex is at most $2d_{\mathrm{stop}}\bigl(g(C_{\mathrm{tab}}-1)+2C_{\mathrm{mult}}h\bigr)=O(\ell_n^3 h)=o(\Delta)$, which is within the allowance in the proof of~\cite[Lemma~3.11]{CGHLLPY26}. The completion and contraction arguments require only that $\Delta$ be sufficiently large, and the reserve estimates require only $\Delta=\Omega(\ell_n)$ with a sufficiently large constant. Thus the resulting initial block satisfies the structural guarantees of~\cite[Definition~3.12 and Lemma~3.13]{CGHLLPY26}. We first fix the structural constants and then those for the tables and the residual coloring. We next choose the constants in $b$, $p$, $d_{\mathrm{stop}}$, and $S_0$, in this order. We choose the cutoff constant $C$ last.

\subsection{Extracting color classes}\label{sec:faster-extract}

We track the three grounded Laplacians of~\cite[Definition~4.1]{CGHLLPY26}, namely those of the fixed objects, their double cover with a common hub, and the block with every deferred edge separated. In the double cover, each nonhub vertex $v$ has two copies $v^+,v^-$, each fixed edge $(u,v)$ gives the two edges $(u^+,v^-)$ and $(u^-,v^+)$, and both copies of each hub incidence meet the same hub. We ground the hub as in Section~\ref{sec:prelim}. For each of these matrices, let $\mathcal{L}_0$ be its initial value, which is positive definite. We also track the number of remaining distinguished incidences for each neighborhood, every pair multiplicity involving a contracted vertex, and the remaining deficit count of each contracted vertex. A degree-$d$ block is well-conditioned if each neighborhood has at most $3d$ remaining distinguished incidences and each of the three matrices $\mathcal{L}$ satisfies
\[
\left(1-\frac{\delta_{\mathrm{cut}}}{64}\right)\frac{d}{\Delta}\mathcal{L}_0
\preceq\mathcal{L}\preceq
\left(1+\frac{\delta_{\mathrm{cut}}}{64}\right)\frac{d}{\Delta}\mathcal{L}_0.
\]

\paragraph{Choosing a class.} In the expansion of a block, we replace each ordinary object by $1/\alpha$ copies and each deferred edge by $1/\alpha-1$ joined copies and one separate incidence at each endpoint. By~\cite[Lemma~4.2]{CGHLLPY26}, the expansion of a well-conditioned block of degree $d$ admits a distribution on complete classes in which every expanded object is selected with probability $\alpha/d$. We use this distribution only in the analysis. By the reduction of~\cite[Lemma~4.5]{CGHLLPY26}, we can find a maximum-weight complete class with one application of Lemma~\ref{lem:wpm}.

Selecting a joined copy colors the deferred edge. Selecting either separate incidence withholds the edge for later coloring. If the other incidence is unused, it keeps its original neighborhood labels and is treated as an ordinary hub incidence in subsequent expansions. Neither incidence is a fixed object. In the separated Laplacian and the neighborhood counts, a joined copy removes both incidences and a separate copy removes only its own.

An ordinary object is removed with probability $(1/\alpha)(\alpha/d)=1/d$. For either incidence of a deferred edge, we can select any of the $1/\alpha-1$ joined copies or its own separate copy, again giving probability $1/d$. Thus each monitored deletion is additive in the selected objects, is at most the corresponding block statistic, and has expectation equal to that statistic divided by $d$. A class decreases a pair multiplicity or a deficit count by at most one.

\begin{lemma}[Extracting color classes]\label{lem:faster-extraction}
With high probability, we can extract $\Delta-d_{\mathrm{res}}$ classes using polynomial work and $O(\ell_n^6)$ span, with $d_{\mathrm{stop}}<d_{\mathrm{res}}\le2d_{\mathrm{stop}}$. The structural conclusions~(a)--(e) of~\cite[Theorem~4.8]{CGHLLPY26} hold with this residual degree and with $h$ in place of $\log n$ in the multiplicity bounds.
\end{lemma}

\begin{proof}
\textit{Batches.} Let $b$ be a sufficiently large integer multiple of $\ell_n$, let $p$ be a sufficiently large even multiple of $\ell_n$ for the trace powers below, and let $S_0$ be a sufficiently large integer multiple of $\ell_n^3$ controlling the number of blocks processed together. We require $d_{\mathrm{stop}}\ge4b^2$.

Let $R$ be the current degree, initially $\Delta$. While $R>2d_{\mathrm{stop}}$, let $k=\lfloor R/b\rfloor$. We split the block into $k$ blocks of degrees $t_i$, giving $R-kb$ of them degree $b+1$ and the rest degree $b$. This is possible since $R-kb<b\le k$. Let $P=\lceil R/S_0\rceil$. We divide the blocks into groups of size $P$, except possibly for a smaller last group. We process the groups successively, choosing one complete class from each block of a group in parallel. We give the classes distinct fresh colors, pool the remainders, and decrease $R$ by $k$.

At each internal node of the split tree, we order the target degrees from largest to smallest and send the first half, rounded down, to one child and the rest to the other. Both child ratios lie in $[1/3,2/3]$. At a node of degree $d$, let $\xi$ be a sufficiently small fixed multiple of $\sqrt{b/d}$ rounded down to a power of two, so $\xi\le1/64$. Since $d\xi^2=\Theta(b)$, we can apply~\cite[Lemma~4.3]{CGHLLPY26} by choosing the constant in $b$ sufficiently large. At each split the relative error of a matrix divided by the degree and the additive error of a neighborhood count divided by the degree are at most $36\xi$. Along a branch the degrees decrease by a factor of at least $3/2$ and end at $b$ or $b+1$. Thus the values of $\sqrt{b/d}$ sum to $O(1)$ along each branch. We choose the constant in $\xi$ small enough that $\sum 36\xi\le\delta_{\mathrm{cut}}/512$ along any branch, before fixing the constant in $b$.

Since $k\ge R/(2b)$, there are $O(b\ell_n)$ batches, and the final degree lies in $(d_{\mathrm{stop}},2d_{\mathrm{stop}}]$. Summing $1/(R-k)-1/R\ge1/(2bR)$ gives
\begin{equation}\label{eq:faster-schedule}
\sum_{\text{batches}}\frac1R\le\frac{2b}{d_{\mathrm{stop}}},
\qquad
\sum_{\text{batches}}\frac P R=O\left(\frac{b\ell_n}{S_0}+\frac{b}{d_{\mathrm{stop}}}\right).
\end{equation}

\textit{What we need to control.} For each statistic we compare the actual deletion in a group with its mean under the distribution of~\cite[Lemma~4.2]{CGHLLPY26}. Our goal is to keep the sum of these differences small. We use the same calculation for matrices and counts, treating a count as a one-dimensional matrix.

For a grounded Laplacian $\mathcal{L}$, let $W=\Delta\mathcal{L}_0^{-1/2}\mathcal{L}\mathcal{L}_0^{-1/2}$. For a count, let $W$ be the count itself. The quantity we want to preserve between batches is $W/R$. Let $u$ be a sufficiently small positive rational constant for matrices and neighborhood counts, and let $u=\varepsilon_{\mathrm{mult}}/(2C_{\mathrm{mult}}h)$ for multiplicities and deficits. Let $W_i$ be the statistic of block $i$. For a group $J$, let $B_J$ be the sum of the decreases in $W_i$ over all $i\in J$, divided by $u(R-k)$. Its expectation is
\[
A_J=\E B_J=\frac{1}{u(R-k)}\sum_{i\in J}\frac{W_i}{t_i}.
\]
For each test, let $Y=0$ initially and add $A_J-B_J$ to $Y$ after processing group $J$, carrying $Y$ over to the next batch. Over a batch the change in $W/R$ differs from $u\sum_J(A_J-B_J)$ by
\[
\frac{1}{R-k}\sum_{i=1}^k\left(\frac{k}{R}-\frac1{t_i}\right)W_i .
\]
Since $t_i\in\{b,b+1\}$ and $\sum_i(t_i-b)=R-kb$, adding and subtracting $kb/R$ gives $\sum_i|kt_i/R-1|\le2k(R-kb)/R\le2$. Since $\|W_i\|\le3t_i$, the discrepancy has norm $O(1/R)$. By~\eqref{eq:faster-schedule}, the total discrepancy is $O(b/d_{\mathrm{stop}})=o(u)$. Thus keeping $\|Y\|<1$ bounds the change from the initial normalized value by $2u$ at every batch boundary.

For matrices and neighborhood counts we choose $2u\le\delta_{\mathrm{cut}}/256$. At the beginning of a batch the normalized matrix differs from $I$ by at most $2u$ in norm and the normalized neighborhood count is at most $2+2u$, provided $\|Y\|<1$ so far. Along any branch the products of the factors $1\pm36\xi$ lie between $1-\delta_{\mathrm{cut}}/256$ and $1+\delta_{\mathrm{cut}}/256$, since $\prod(1-36\xi)\ge1-\sum36\xi$, $\prod(1+36\xi)\le e^{\sum36\xi}$, and $\sum36\xi\le\delta_{\mathrm{cut}}/512$. Thus the matrix error stays below $\delta_{\mathrm{cut}}/64$ and the neighborhood count divided by the degree stays below $3$. Starting at the root, we can therefore apply the splitting lemma at every node.

We also keep one test per neighborhood for newly withheld edges. For each separate incidence selected when withholding a deferred edge, we charge the number of endpoints of that edge in the neighborhood. This may count an edge twice. Let $B_J$ be the total charge in group $J$ divided by $\alpha\Delta$, and again let $A_J=\E B_J$. At most $3t_i/2$ deferred edges of block $i$ meet the neighborhood, and each separate incidence is selected with probability $\alpha/t_i$. Thus the total charge in the group is at most $6(b+1)|J|$ and its expectation is at most $6\alpha|J|$. Since we extract at most $\Delta$ classes, $|Y|<1$ bounds the total charge over all groups by $7\alpha\Delta$.

\textit{Choosing all classes in a group.} Let $\kappa$ be a common upper bound on $\|B_J\|$ over the choices for a given test and group. For matrices, neighborhood counts, and charges we can take $\kappa=O(|J|b/R)$ and have $\|A_J\|=O(|J|/R)$. For multiplicities and deficits we can take $\kappa=O(|J|h/R)$, since a class deletes at most one copy. Consequently, for every test,
\[
0\preceq A_J,B_J\preceq\kappa I,\qquad
\kappa\|A_J\|=O(|J|^2b/R^2),
\]
where we used $h^2\le b$. The bounds on $\kappa$ can be chosen rationally in advance. For each test, we include both $\operatorname{tr}((2I+Y)^p)$ and $\operatorname{tr}((2I-Y)^p)$ in our potential. As long as $\|Y\|<1$, both matrices have eigenvalues at least one. If a test ever reaches $\|Y\|\ge1$, one of its terms is at least $3^p$. We show how to keep the potential below this value.

Fix a sign $\sigma\in\{-1,1\}$ and let $T=2I+\sigma Y$. Since $|J|/R\le1/S_0+1/R$ and $R>2d_{\mathrm{stop}}$, our choices of $d_{\mathrm{stop}}$ and $S_0$ ensure that $p\kappa=O(pb/d_{\mathrm{stop}}+pb/S_0)\le1/16$. We use the following estimate, proved just after the lemma. Its right-hand side is a constant plus a sum of weights of the selected objects.
\begin{equation}\label{eq:faster-power}
\begin{aligned}
\operatorname{tr}\bigl((T+\sigma(A_J-B_J))^p\bigr)
&\le \operatorname{tr}T^p+p\operatorname{tr}\bigl(T^{p-1}\sigma(A_J-B_J)\bigr)\\
&\quad+4p^2\kappa\operatorname{tr}\bigl(T^{p-1}(A_J+B_J)\bigr).
\end{aligned}
\end{equation}

The middle term on the right of~\eqref{eq:faster-power} has mean zero. Since $T\succeq I$, we have
\[
\operatorname{tr}(T^{p-1}A_J)\le\|A_J\|\operatorname{tr}(T^{p-1})
\le\|A_J\|\operatorname{tr}(T^p).
\]
Thus the expected upper bound is at most $(1+O(p^2|J|^2b/R^2))\operatorname{tr}(T^p)$.

For each expanded object $o$, let $B_o$ be its contribution to $B_J$ if selected, including the normalization for the current test. Since $B_J$ is the sum of $B_o$ over the selected objects, the contribution of this test and sign to the weight of $o$ is
\[
(-p\sigma+4p^2\kappa)\operatorname{tr}(T^{p-1}B_o).
\]
All other terms are independent of the choice of classes. We sum these weights over all tests and both signs before choosing any class in the group. A choice in one block places no restriction on the choices in the other blocks. Thus we can minimize the sum of the upper bounds by one weighted perfect matching per block, in parallel. Before rounding, this minimum is at most the expectation, even though we never construct the distribution on complete classes.

\textit{Total increase.} Since $|J|\le P$ and the group sizes in a batch sum to $k\le R/b$, we have
\[
\sum_J\frac{|J|^2b}{R^2}\le\sum_{\text{batches}}\frac P R
=O\left(\frac{b\ell_n}{S_0}+\frac{b}{d_{\mathrm{stop}}}\right).
\]
The initial potential is $n^{O(1)}2^p\le(9/4)^p$ by the choice of $p$, which depends only on the number and dimensions of the tests. By the preceding estimate, choosing the constant in $d_{\mathrm{stop}}$ and then the one in $S_0$ sufficiently large bounds the product of all growth factors by $(6/5)^p$. Even allowing a total additive error of one before multiplication, the potential is at most $((9/4)^p+1)(6/5)^p<3^p$. This proves inductively that $\|Y\|<1$ for all tests, so the next batch again starts within the required tolerances.

\textit{Computing the weights.} Each expanded object $o$ belongs to some complete class, since it is selected with positive probability. For a choice containing $o$, we have $0\preceq B_o\preceq B_J\preceq\kappa I$. In an orthonormal eigenbasis of $T$ we obtain
\[
0\le\operatorname{tr}(T^{p-1}B_o)\le 3^{p-1}\operatorname{tr}(B_o).
\]
The last trace is at most the matrix dimension times $\kappa$. Since $p=O(\ell_n)$ and there are polynomially many tests, all weights are polynomially bounded.

We choose all tolerance constants to be rational so that the weights can be computed exactly before rounding. To compute the traces for a given test, we apply the same similarity transformation to all matrices in that test. This replaces $\mathcal{L}_0^{-1/2}\mathcal{L}\mathcal{L}_0^{-1/2}$ by $\mathcal{L}_0^{-1}\mathcal{L}$ and preserves the trace of each product. We can now evaluate the weights exactly by rational matrix powering. The determinant of $\mathcal{L}_0$ and the denominators of the increments give a common denominator of polynomial bit length even after raising it to the power $p$. By the parallel arithmetic bounds of Section~\ref{sec:prelim}, inversion and repeated squaring take $O(\ell_n^2)$ span.

We round all weights on a common inverse-polynomial grid by comparing with all grid values in parallel. Since there are polynomially many objects over all groups, we can make the sum of the absolute rounding errors at most $1/2$. In each group we compare the class choices minimizing the rounded sum with those minimizing the exact sum. Each sum changes by at most the total rounding error of this group. Thus rounding increases the upper bounds by at most twice this error, giving a total additive error of at most one over all groups.

We scale, negate, and add a fixed amount per covered nonhub endpoint to obtain nonnegative integer weights. Every class covers the same number of these endpoints. If needed, we pad small matching instances with $n$ forced zero-weight edges.

\textit{Finishing extraction.} The reserve edges, the edges withheld during extraction, and all remaining deferred edges form the withheld matching, a subset of the extended matching on eligible vertices. Each neighborhood contains at most $7\alpha\Delta$ newly withheld endpoints, at most $2\alpha\Delta$ reserve endpoints, and at most $3d_{\mathrm{res}}\le6d_{\mathrm{stop}}$ endpoints from the remaining deferred edges, hence at most $11\alpha\Delta$ in total.

The projection and relabeling argument of~\cite[Theorem~4.8]{CGHLLPY26} now applies. Each uncontracted vertex misses at most one extracted color, and only if it is an endpoint of the withheld matching. A contracted vertex retains at least $(\delta_{\mathrm{cut}}/2)d_{\mathrm{res}}$ deficit incidences. At most $2d_{\mathrm{stop}}$ copies of a pre-cleared pair remain, so we can label them all dummy copies. We then delete all dummy copies. All other monitored multiplicities divided by the degree differ from their initial normalized values by at most $\varepsilon_{\mathrm{mult}}/(C_{\mathrm{mult}}h)$.

\textit{Work and span.} There are $O(b\ell_n^2)=O(\ell_n^3)$ successive split levels and at most $O(b\ell_n)(1+S_0/b)=O(\ell_n^4)$ successive groups. By Lemma~\ref{lem:wpm}(i) and the reductions of~\cite[Lemmas~4.3 and~4.5]{CGHLLPY26}, each level or group takes polynomial work and $O(\ell_n^2)$ span. We amplify the matching computations in parallel and take a union bound over the calls conditional on earlier successes.

We stop an attempt if a required inverse does not exist, a weight falls outside the prescribed range, or a matching call returns no valid matching. We also check after each group that the potential is below $3^p$, using the same rational computations. We verify the reserve and table guarantees, the projected classes, the degrees, and the final multiplicity and neighborhood bounds by sorting and counting. If any check fails, we stop the attempt. The checks take $O(\ell_n^2)$ span per level or group. We choose the constants so that an attempt fails with probability at most $n^{-2}$ and restart independently upon failure. Thus a constant number of attempts suffices with high probability.
\end{proof}

\begin{proof}[Proof of the trace estimate~\eqref{eq:faster-power}]
Recall that $T\succeq I$, $0\preceq A_J,B_J\preceq\kappa I$, and $p\kappa\le1/16$. For a symmetric matrix $A$, let $S=T+xA$ and let $f(x)=\operatorname{tr}(S^p)$. First consider any interval on which $S\succeq I/2$. Since $S'=A$, applying the product rule to $\operatorname{tr}(S^p)$ gives $p$ terms, all equal by the cyclic property of the trace. Thus, $f'(x)=p\operatorname{tr}(S^{p-1}A)$. Applying the product rule again gives
\[
f''(x)=p\sum_{i=0}^{p-2}\operatorname{tr}(S^iAS^{p-2-i}A).
\]
In an orthonormal eigenbasis of $S$ with eigenvalues $\lambda_j$, each trace in the sum equals $\sum_{j,k}\lambda_j^i\lambda_k^{p-2-i}A_{jk}^2$. This sum is nonnegative and, by the weighted arithmetic--geometric mean inequality and the symmetry of $A$, is at most $\sum_{j,k}\lambda_j^{p-2}A_{jk}^2=\operatorname{tr}(S^{p-2}A^2)$. Hence,
\[
0\le f''(x)\le p(p-1)\operatorname{tr}(S^{p-2}A^2).
\]
In particular, the function $S\mapsto\operatorname{tr}(S^p)$ is convex on the set of symmetric matrices $S\succeq I/2$. Now suppose that $0\preceq A\preceq\kappa I$ and $|x|\le2$. Since $T\succeq I$ and $p\kappa\le1/16$, we have $S\succeq(1-2\kappa)I\succeq I/2$. Using $A^2\preceq\kappa A$ and $S^{p-2}\preceq2S^{p-1}$, we obtain
\[
f''(x)\le2p(p-1)\kappa\operatorname{tr}(S^{p-1}A)\le2p\kappa f'(x).
\]
Since $f'$ is nondecreasing, integrating over $[0,2]$ gives $f'(2)-f'(0)\le4p\kappa f'(2)$. Thus, $f'(x)\le f'(2)\le2f'(0)$ for $|x|\le2$, where the last inequality uses $p\kappa\le1/16$. It follows that $f''(x)\le4p\kappa f'(0)$ throughout this interval. Taylor's theorem at $x=0$ therefore gives
\[
f(\pm2)\le f(0)\pm2f'(0)+8p\kappa f'(0).
\]

Finally, $T+\sigma(A_J-B_J)$ is the midpoint of $T+2\sigma A_J$ and $T-2\sigma B_J$, both of which are at least $I/2$ in the positive semidefinite order. By convexity,
\[
\operatorname{tr}\bigl((T+\sigma(A_J-B_J))^p\bigr)
\le \frac{1}{2}\operatorname{tr}\bigl((T+2\sigma A_J)^p\bigr)
+\frac{1}{2}\operatorname{tr}\bigl((T-2\sigma B_J)^p\bigr).
\]
Applying the Taylor bound with $A=A_J$ and $x=2\sigma$ to the first term and with $A=B_J$ and $x=-2\sigma$ to the second gives~\eqref{eq:faster-power}.
\end{proof}

\subsection{Coloring the residual multigraph}\label{sec:faster-residual}

Let $d=d_{\mathrm{res}}$. The residual multigraph consists of the real edges left after extraction, excluding the withheld matching. Of the $d+1$ unused colors, we use $d$ to color the subgraph induced by the rows and columns. We then use the other uncontracted vertices as centers to color the remaining edges.

\begin{lemma}[Coloring the residual multigraph]\label{lem:faster-residual}
Given the guarantees of Lemma~\ref{lem:faster-extraction}, we can properly color the residual multigraph using polynomial work and $O(\ell_n^6 h^2)$ span with high probability.
\end{lemma}

\begin{proof}
\textit{Multiplicities.} In the subgraph induced by the rows and columns, call every pair other than a heavy pair light. We normalize the initial multiplicities by $\Delta$ and the residual ones by $d$. By Lemma~\ref{lem:faster-extraction}, a heavy pair's normalized multiplicity changes by at most $2\varepsilon_{\mathrm{mult}}$ times its initial value, and each light pair has multiplicity at most $d/(C_{\mathrm{mult}}h)$. For two columns this uses pre-clearing, and for two rows it follows from simplicity. As in~\cite[Lemma~5.3]{CGHLLPY26}, we multiply each table row by the ratio of its residual to its original normalized heavy degree. Each such ratio lies in $1\pm2\varepsilon_{\mathrm{mult}}$. Since $\varepsilon_{\mathrm{mult}}\le\varepsilon_{\mathrm{rel}}/200$, the mean entry of each heavy pair is now within a factor of $1\pm\varepsilon_{\mathrm{rel}}$ of its normalized residual multiplicity. The support is unchanged, and every positive entry is at least $1/(2k_{\mathrm{tab}})$. Each row sum equals the normalized residual heavy degree of the row and is at least $\delta_{\mathrm{cut}}/8$, since the initial value is at least $\delta_{\mathrm{cut}}/4$. Each column sum is at most its normalized residual heavy degree plus $\delta_{\mathrm{cut}}/64$.

\textit{Groups and subpalettes.} We use the allocation in the proofs of~\cite[Lemmas~5.4--5.5]{CGHLLPY26}, with smaller groups. Let $\bar d=d/g=\Theta(\ell_n/h)$. We split the $d$ colors as evenly as possible among $g$ groups. In group $i$ of size $d_i$, the parts are the connected components of the support of table $i$, including singletons. Let $k_{\mathrm{sub}}$ be a sufficiently large integer multiple of $h$. We divide group $i$ as evenly as possible among $k_{\mathrm{sub}}$ subpalettes of average size $\bar d'=d_i/k_{\mathrm{sub}}=\Theta(\ell_n/h^2)$. In particular, both $\bar d/h$ and $\bar d'$ are of order $\ell_n/h^2$, which grows faster than $h$.

With smaller groups, the failure probabilities can be too large for a union bound over all vertices. Since each choice affects only a few tests, we apply the deterministic local lemma (Lemma~\ref{lem:det-lll}) separately in each of the following four steps, fixing the output of each step before proceeding.
\begin{enumerate}[label=(\roman*),itemsep=2pt]
\item Assign each light copy independently to a uniformly chosen group. Require every vertex's light degree in each group to be within $\varepsilon_{\mathrm{rel}}\bar d$ of its mean, and each light pair to have at most $2\bar d/(C_{\mathrm{mult}}h)$ copies there. The two means are at most $\bar d$ and $\bar d/(C_{\mathrm{mult}}h)$, respectively. For the first test we may add constants in $[0,1]$ to raise the mean to $\bar d$ without changing the deviation. Thus Lemma~\ref{lem:chernoff} gives failure probability $\exp(-\Omega(\bar d/h))$ per test.

For each heavy pair, reserve an $\varepsilon_{\mathrm{rsv}}$ fraction of its copies, rounded up. Divide the other copies among the groups in proportion to its rescaled entries. We take floors and round up the entries with largest fractional parts to preserve the total, breaking ties by group index. An entry of zero receives no copies in this division. By the mean bound above, the number assigned to group $i$ is its entry times $(1-\varepsilon_{\mathrm{rsv}})(1\pm2\varepsilon_{\mathrm{rel}})\bar d$, with an additive error of at most two, one for reserving and one for rounding.

At each row, multiply its degree in the subgraph induced by the rows and columns by $d_i/d$ and round these targets as above, preserving their sum. Each target is at most $d_i$. Consider the deficit of a row in group $i$, namely its target minus the number of copies assigned so far. If the normalized residual heavy degree of the row is $x$, then its deficit is
\[
\varepsilon_{\mathrm{rsv}}\bar d x
\ \pm\ (3\varepsilon_{\mathrm{rel}}\bar d+4k_{\mathrm{tab}}+2).
\]
Indeed, the light copies contribute an error of at most $\varepsilon_{\mathrm{rel}}\bar d$. The heavy copies contribute at most $2\varepsilon_{\mathrm{rel}}\bar d+4k_{\mathrm{tab}}$, since the row has at most $2k_{\mathrm{tab}}$ positive entries. Replacing $d_i$ by $\bar d$ and rounding the target cost at most two more. Since $x\ge\delta_{\mathrm{cut}}/8$ and $\varepsilon_{\mathrm{rel}}=\varepsilon_{\mathrm{rsv}}\delta_{\mathrm{cut}}/4000$, the deficit lies between $\varepsilon_{\mathrm{rsv}}\bar d x/2$ and $2\varepsilon_{\mathrm{rsv}}\bar d x$ for sufficiently large $n$.

The deficits at the row sum to its number of reserved copies, which is at least $\varepsilon_{\mathrm{rsv}}dx$. Divide the reserved copies of each pair at this row in proportion to these deficits. Each group receives a fraction of at most $2/g$ before rounding. The bipartite rounding of~\cite[Lemma~5.4]{CGHLLPY26} preserves both the number of reserved copies of each pair and the deficit to be filled in each group, changing each allocation by less than one. We call these copies exceptional. Since each vertex has $O(h)$ heavy neighbors, it receives at most $2\varepsilon_{\mathrm{rsv}}\bar d+O(h)\le3\varepsilon_{\mathrm{rsv}}\bar d$ exceptional copies in any group.

We now verify (G1)--(G4) of~\cite[Lemma~5.4]{CGHLLPY26}, with $h$ in place of $\log n$ in (G3). Each row meets its target. At a column, the normalized residual degree is at most $1-\delta_{\mathrm{cut}}/2$. Adding the bounds for the light, nonexceptional heavy, and exceptional copies gives degree at most
\[
\left(1-\frac{\delta_{\mathrm{cut}}}{2}+\frac{\delta_{\mathrm{cut}}}{64}
+4\varepsilon_{\mathrm{rel}}+3\varepsilon_{\mathrm{rsv}}\right)\bar d+O(h)
\le (1-\varepsilon_{\mathrm{dsg}})d_i.
\]
This gives (G1). For (G2), each row designates a column with a positive entry in its table for this group. The pair has at least $\bar d/(3k_{\mathrm{tab}})\ge\varepsilon_{\mathrm{dsg}}d_i$ nonexceptional copies, so at most $1/\varepsilon_{\mathrm{dsg}}\le k_{\mathrm{dsg}}$ rows designate any column.

For (G3), all nonexceptional heavy copies are internal to parts. Each vertex has at most $2C_{\mathrm{tab}}\bar d/(C_{\mathrm{mult}}h)\le3C_{\mathrm{tab}}d_i/(C_{\mathrm{mult}}h)$ light copies into any one other part. Finally, pre-clearing leaves no column--column edge inside a part, and the internal row--row edges form a simple graph of maximum degree less than $C_{\mathrm{tab}}$. This gives (G4).
\item Set aside the internal row--row edges and, for each row, all nonexceptional copies of its designated pair. Give each part an independent fair sign per subpalette, putting its rows and columns on opposite sides. For (S1), require each remaining edge between parts to cross in $(1\pm\varepsilon_{\mathrm{tab}})k_{\mathrm{sub}}/2$ subpalettes, using one test per pair of parts and edge type present. For (S2), at each vertex and for each subpalette, require that the numbers of nonexceptional external edges that cross and do not cross the bipartition differ by at most $\varepsilon_{\mathrm{tab}}d_i$. After fixing the sign of the vertex's part, this difference is a sum of independent signs with coefficients of absolute value at most $3C_{\mathrm{tab}}d_i/(C_{\mathrm{mult}}h)$ by (G3). Their absolute values sum to at most $d_i$, so their squares sum to at most $3C_{\mathrm{tab}}d_i^2/(C_{\mathrm{mult}}h)$. The exceptional edges contribute at most $3\varepsilon_{\mathrm{rsv}}\bar d\le\varepsilon_{\mathrm{tab}}d_i$. Thus the difference for all external edges is at most $2\varepsilon_{\mathrm{tab}}d_i$ when the test passes. Applying Lemma~\ref{lem:chernoff} to (S1) and Lemma~\ref{lem:bounded-differences} to (S2) gives failure probability at most $\ell_n^{-100}$ per test for sufficiently large $C_{\mathrm{mult}}$ and a sufficiently large constant in $k_{\mathrm{sub}}$.
\item Assign each remaining copy independently and uniformly to a subpalette in which it crosses. Copies within a part cross in every subpalette. A vertex's target degree in each subpalette is its remaining degree before this assignment times the fraction of the group's colors in that subpalette. Each internal copy goes to the subpalette with probability $1/k_{\mathrm{sub}}$. By (S1), each crossing external copy goes to it with probability $(1\pm2\varepsilon_{\mathrm{tab}})2/k_{\mathrm{sub}}$. By (S2), twice the number of crossing external copies at the vertex differs from its external degree by at most $2\varepsilon_{\mathrm{tab}}d_i$. Thus the expected degree differs from the remaining degree divided by $k_{\mathrm{sub}}$ by at most $5\varepsilon_{\mathrm{tab}}\bar d'$. Rounding the subpalette sizes changes this last target by at most one. Require a deviation from the mean of at most $\varepsilon_{\mathrm{tab}}\bar d'$. Since the mean is at most $2\bar d'$, Lemma~\ref{lem:chernoff} gives failure probability $\exp(-\Omega(\bar d'))$, again adding constants if needed. Thus the degree differs from its target by at most $6\varepsilon_{\mathrm{tab}}\bar d'+1$ and is at most $2\bar d'$.

\item In each part there are fewer than $C_{\mathrm{tab}}^2<k_{\mathrm{sub}}$ internal row--row edges for sufficiently large $n$. Give them distinct residues modulo $k_{\mathrm{sub}}$. Independently for each part, choose a uniform offset modulo $k_{\mathrm{sub}}$ and add it to all its residues. The edges with resulting residue $j$ form a matching for subpalette $j$, with at most one edge per part. For (S3), consider each row $v$ and subpalette $j$. Among the row neighbors of $v$ whose edges to $v$ were assigned to $j$ in step~(iii), count those covered by this matching. They all lie in other parts, and each is covered with probability at most $C_{\mathrm{tab}}/k_{\mathrm{sub}}$ by (G4). Thus the mean is at most $2\bar d'C_{\mathrm{tab}}/k_{\mathrm{sub}}\le\varepsilon_{\mathrm{tab}}\bar d'/16$. The contributions from different parts are independent and each is at most two. Dividing by two and applying Lemma~\ref{lem:chernoff} gives failure probability $\exp(-\Omega(\bar d'))$ at threshold $\varepsilon_{\mathrm{tab}}\bar d'$.
\end{enumerate}

Each test in these four steps reads $O(d+k_{\mathrm{sub}})$ variables. In steps~(i)--(iii), each variable occurs in $O(g)$, $O(C_{\mathrm{tab}}d_i)$, and $O(k_{\mathrm{sub}})$ tests, respectively. In step~(iv), the test for $(v,j)$ reads a part's offset only if an edge from $v$ to a row in that part was assigned to $j$. Since each edge was assigned to just one subpalette, each offset occurs in at most $C_{\mathrm{tab}}d_i$ tests by (G1). Thus the dependency degree is $O(\ell_n^4)$. Each failure probability is at most $\ell_n^{-100}$, so the sum of their square roots in any closed dependency neighborhood is $O(\ell_n^{-46})<1/4$.

In each step we use counters with $O(d+k_{\mathrm{sub}})=O(\ell_n^2)$ states, reading the variables in a common order. For (S1), we use subpalette order and store the first sign of the tested pair until we read the second. For (S2), the sign of the vertex's own part disappears on taking absolute values. In step~(iii), a uniform symbol from $[k_{\mathrm{sub}}!]$ implements any list size by reduction modulo that size. The alphabet size is $2^{O(h\log h)}=n^{o(1)}$. The mean degree can be computed exactly with denominator $k_{\mathrm{sub}}!$, so the counter need only record the degree.

To omit impossible events, make a copy of the states at each position and join consecutive layers by all transitions allowed by some input symbol. An event is possible exactly when a path leads from the initial state to a state reporting failure in the last layer. We test this for all events in parallel by repeated squaring of the Boolean adjacency matrices with ones added on the diagonal in $O(\ell_n^2)$ span. For every remaining event the number of states of its counter is less than the reciprocal of its failure probability. Thus Lemma~\ref{lem:det-lll}, using~\cite{Harris23} with $\varepsilon=1/2$ and $r=1$, gives polynomial work and $O(\ell_n^2 h^{O(1)})=O(\ell_n^3)$ span for the four choices.

\textit{Coloring a subpalette.} We give the details of the last step of~\cite[Lemma~5.5]{CGHLLPY26} for our smaller subpalettes. Let $d'_j$ be the size of subpalette $j$ in group $i$. At each row, multiply its degree in the group by $d'_j/d_i$ and round the targets, preserving their sum. Each target is at most $d'_j$. Count the edges assigned in step~(iii) and the matching edge from step~(iv), if any. We use the designated copies to fill the difference.

The number needed differs from $d'_j/d_i$ times the number of designated copies at the row by at most $6\varepsilon_{\mathrm{tab}}\bar d'+3$. Indeed, step~(iii) costs at most $6\varepsilon_{\mathrm{tab}}\bar d'+1$, rounding costs at most one, and the matching contributes an error of at most one. For the last bound, both the matching degree and the proportional share of the internal row--row degree are at most one by (G4), since $C_{\mathrm{tab}}d'_j/d_i\le 2C_{\mathrm{tab}}/k_{\mathrm{sub}}\le1$ by our choice of $k_{\mathrm{sub}}$.

By (G2), the proportional share of designated copies is at least $\varepsilon_{\mathrm{dsg}}d'_j$. Since $\varepsilon_{\mathrm{tab}}=\varepsilon_{\mathrm{dsg}}/(2000(k_{\mathrm{dsg}}+1))$ and $|d'_j-\bar d'|<1$, for sufficiently large $n$ we have
\[
(k_{\mathrm{dsg}}+1)(6\varepsilon_{\mathrm{tab}}\bar d'+3)
\le \varepsilon_{\mathrm{dsg}}d'_j/2.
\]
Thus each row receives at least $\varepsilon_{\mathrm{dsg}}d'_j/2\ge1$ designated copies. The numbers needed sum to exactly the number set aside at the row. At a column we add the error from step~(iii) to the errors from the at most $k_{\mathrm{dsg}}$ rows designating it. By (G1) and the displayed bound, its degree is at most $(1-\varepsilon_{\mathrm{dsg}}/2)d'_j$.

Delete the endpoints of the matching of step~(iv) from this subpalette. The remaining graph is bipartite. By (S3), each remaining row loses at most $\varepsilon_{\mathrm{tab}}\bar d'$ edges. For each edge it loses, add one temporary copy of its designated pair to restore its degree. Each column gains at most $k_{\mathrm{dsg}}\varepsilon_{\mathrm{tab}}\bar d'$ edges, so its degree stays below $d'_j$.

Use~\cite[Lemma~2.8]{CGHLLPY26} to color this bipartite multigraph with $d'_j$ colors and take one color class. Replace each temporary copy in the class by a real copy of the same pair assigned to this subpalette. Such a copy exists, and the class cannot already contain it since it is a matching. Add the matching from step~(iv). The resulting class covers every vertex of degree $d'_j$ in the original subpalette, since every such vertex is a row and its degree was restored unless it was already covered by the matching. After removing this class, the remaining edges of the original subpalette form a bipartite multigraph of maximum degree at most $d'_j-1$. We color them with the other $d'_j-1$ colors by the same lemma. We process the groups and their subpalettes in parallel. The rounding and bipartite colorings together take $O(h)$ successive rounds of perfect matching computations.

\textit{Remaining edges.} Every uncolored edge now meets an uncontracted vertex that is not a row. We use these vertices as centers. In the residual multigraph, an uncontracted neighbor of a center $u$ has multiplicity one and degree at most $d$. A contracted neighbor $v$ satisfies
\[
\deg(v)+\operatorname{mult}(u,v)
\le \left(1-\frac{\delta_{\mathrm{cut}}}{2}+\frac{\delta_{\mathrm{cut}}}{4}
+\frac{\varepsilon_{\mathrm{mult}}}{C_{\mathrm{mult}}h}\right)d\le d.
\]
Let $q=d+1$. The degree-plus-multiplicity condition of Lemma~\ref{lem:multi-center} therefore holds for every center and every neighbor, including those joined by colored edges. The residual multigraph has maximum degree at most $q-1$ and a proper partial coloring from the $q$ residual colors. Since $d_{\mathrm{ctr}}\le d$, the randomized procedure of Lemma~\ref{lem:multi-center} completes the coloring in $O(q\log^2 q\,(d_{\mathrm{ctr}}+\log q)\ell_n^2)=O(\ell_n^6 h^2)$ span with high probability. In each balancing test, a designated missing color at a vertex $v$ contributes only to the component of $v$ for the color pair containing that color. We follow the terminology of Chae et al.~\cite[Lemma~B.3]{CGHLLPY26}, whose exits, nested fans, and two-path choices are the multigraph counterparts of our trivial c-fans, nontrivial c-fans, and t-fans, respectively. Since the retained choices are vertex-disjoint, coloring the exits preserves the designated missing colors at the leaves of all other retained choices. For each retained nested fan, we test only the terminal leaf of the prefix actually rotated, as we do for nontrivial c-fans in Section~\ref{sec:all-stars}. All the computations use polynomial work.
\end{proof}

\subsection{Coloring the withheld matching}\label{sec:faster-repair}

Let $Q$ be the smallest power of two at least $d_{\mathrm{res}}+1$. As in~\cite[Section~5.2]{CGHLLPY26}, let the active palette consist of the residual colors and enough extracted colors to bring its size to $Q$. Let $K=\Delta+1-Q$ be the number of outside colors. Each uncontracted vertex designates a missing residual color, which exists since at most $d_{\mathrm{res}}$ residual edges are incident to it. The following lemma is the reason we can use the smaller degree cutoff.

\begin{lemma}[Coloring the withheld matching]\label{lem:faster-repair}
Under the conclusions of Lemmas~\ref{lem:faster-extraction} and~\ref{lem:faster-residual}, suppose that both $K$ and $K/Q^2$ are sufficiently large. Then we can color the withheld matching with polynomial work and $O(\ell_n^3\log Q)$ span with high probability.
\end{lemma}

\begin{proof}
\textit{Candidates.} If the withheld matching is empty, we are done. Otherwise, orient each edge $(x,y)$ of the matching. A candidate for $(x,y)$ is an ordered pair of distinct outside colors $a,b$ for which there are vertices $u,v,w,w'$ satisfying $\chi(x,u)=\chi(w,w')=a$ and $\chi(x,w)=\chi(y,v)=b$. All six vertices must be distinct and uncontracted, and none of $u,v,w,w'$ may be an endpoint of the withheld matching. Since the coloring is proper, $(x,y)$ and $(a,b)$ determine all four auxiliary vertices. We maintain a list for each $(x,y)$ and delete candidates permanently as the algorithm proceeds.

Let $\varepsilon_{\mathrm{wit}}=2^{-17}$. Every endpoint of the withheld matching is eligible, and each uncontracted vertex misses at most one extracted color. Since $K\ge\Delta/2$, each neighborhood in the graph induced by the uncontracted vertices contains at most $11\alpha\Delta\le\varepsilon_{\mathrm{wit}} K$ endpoints of the withheld matching. By~\cite[Lemma~5.6]{CGHLLPY26}, each list initially has at least $K^2/2$ candidates, and a vertex occurs in either fixed position $u$ or $w'$ at most $2\varepsilon_{\mathrm{wit}} K^2$ times over all lists. For positions $v$ and $w$, each adjacent endpoint determines $(x,y)$ and $b$, leaving at most $K$ choices of $a$. Thus the same upper bound holds for all four positions.

\textit{Bit rounds.} Index the active colors by binary strings of length $\ell_Q$. In round $j$, for $0\le j<\ell_Q$, pair the colors differing only in bit $j$, numbering the bits from zero. We call the decision to flip a two-color component a switch. For the analysis, give each switch an independent fair sign. The designated missing color of each uncontracted vertex changes only with the switch for the pair containing that color, including at an isolated vertex. Thus, each switch controls the designated missing colors of at most two vertices, since only path endpoints and isolated vertices can miss a color of the pair. By Lemmas~\ref{lem:batched-components} and~\ref{lem:parallel-flips}, we can perform the chosen switches in parallel. They preserve the validity of all designated missing colors, the bits fixed earlier, and the outside colors defining every candidate.

Before choosing the signs, discard a candidate if any two of its six switches coincide, except that $x,y$ may share a switch and $v,w$ may share a switch. Let $E_1,E_2,E_3$ be the events that after switching, the designated missing colors at the endpoints of $(x,u)$, $(y,v)$, and $(w,w')$, respectively, agree in bit $j$. We retain a candidate exactly when all three agreements hold. The three pairs form a forest on the switches even when both allowed coincidences occur. Thus, under independent fair signs, the three agreements are independent fair events for each fixed candidate. We choose the signs subject to the tests below and perform the switches only after all the tests pass. Both the lower bound on the list size for each edge and the upper bound on the number of occurrences of a vertex in each auxiliary position count only candidates that have survived all rounds so far. Every candidate left at the end is \emph{ready} in the sense of Chae et al.~\cite[Section~5.2]{CGHLLPY26}. We need no upper bound on the occurrences of a vertex among all ready candidates.

\textit{Bounding fluctuations.} A single switch may affect many candidates, making it difficult to apply the bounded differences inequality directly. Our key observation is that fixing the outcome of one switch in each connected component of the agreement forest does not change the probability that all the agreements hold. Thus, it suffices to bound how often two switches occur in the same connected component. Recall that the three agreements are
\[
u\xleftrightarrow{E_1}x\quad y\xleftrightarrow{E_2}v\quad w\xleftrightarrow{E_3}w'.
\]
Here, each vertex represents the switch controlling its designated missing color. The vertices $x$ and $y$ may share a switch, as may $v$ and $w$, in which case we identify the corresponding switches in the diagram. Consider a test on $m_{\mathrm{test}}$ items, each requiring the same nonempty subset of the three agreements. Let $\pi$ be the probability that an item passes under independent fair signs, so $\pi$ is $1/2$, $1/4$, or $1/8$ for one, two, or three agreements, respectively. Let $Z$ count the items passing, and suppose any two distinct switches belong to the same tree of the tested agreements in at most $R_*$ items. We require
\begin{equation}\label{eq:faster-count}
|Z-\pi m_{\mathrm{test}}|\le m_{\mathrm{test}}/\ell_K^2+72\ell_K^{12}R_*.
\end{equation}
For $m_{\mathrm{test}}>0$, fix the values of all switches appearing in more than $m_{\mathrm{test}}/\ell_K^6$ items. There are at most $6\ell_K^6$ such switches. At most $36\ell_K^{12}R_*$ items have two fixed switches in one tree. In every other item, root each tree at its unique fixed switch if it has one, and anywhere otherwise. Revealing the remaining signs from the root outwards gives success probability exactly $\pi$. Thus the conditional mean changes by at most $36\ell_K^{12}R_*$.

Changing any remaining sign affects at most $m_{\mathrm{test}}/\ell_K^6$ items, and the sum of these bounds, using the actual occurrence counts, is at most $6m_{\mathrm{test}}$. Applying Lemma~\ref{lem:bounded-differences} to the remaining signs gives, for every fixing,
\[
\Pr\bigl[|Z-\E[Z\mid\text{fixed signs}]|>\theta\mid\text{fixed signs}\bigr]
\le 2\exp\left(-\frac{\theta^2\ell_K^6}{3m_{\mathrm{test}}^2}\right).
\]
Taking $\theta=m_{\mathrm{test}}/\ell_K^2$, we find that~\eqref{eq:faster-count} fails with probability at most $K^{-30}$ for sufficiently large $K$. Empty tests can be omitted. We only condition on the frequently used signs in the analysis.

\textit{Sublists.} For each column of the table below, consider the sublist of candidates with the indicated data fixed. Here $(x,y)$ denotes the oriented uncolored edge. In the third column we fix $w$ and $w'$ in the indicated order. We use just two agreements to bound the number passing all three.
\[
\begin{array}{@{}c|cccccc@{}}
\text{Fixed data}&(x,y),u&(x,y),v&(w,w')&u,v&(x,y),w'&u,w'\\
\hline
\text{Index}&b&a&b&a&b&a\\
\text{Agreements tested}&E_2E_3&E_1E_3&E_1E_2&E_1E_3&E_1E_3&E_1E_3
\end{array}
\]
Each sublist initially has at most $K$ candidates. The fixed data and the indexed color recover the candidate, since a color determines a neighbor, two adjacent uncontracted vertices determine their edge color, and either endpoint determines $(x,y)$. For example, given $u,w',a$, we follow the edges of color $a$ from $u$ and $w'$ to recover $x$ and $w$, respectively, and read $b$ on $(x,w)$.

In every column we can take $R_*=48$. Two switches in one tree are joined by a nonempty subpath of the diagram. There are at most six subpaths, two orientations, and two choices of vertex per switch. In each of these $48$ cases the endpoints determine the index.
\begin{itemize}[itemsep=1pt]
\item With $(x,y)$ and $u$ fixed, the vertices $v,w,w'$ vary injectively with $b$. With $(w,w')$ fixed, the vertices $x,y,u$ vary injectively with $b$. Each possible subpath has at least one such endpoint.
\item With $(x,y)$ and $v$ fixed, both $u$ and $w'$ vary injectively with $a$. With $(x,y)$ and $w'$ fixed, both $w$ and $u$ vary injectively with $b$, since distinct $w$ give distinct colors on $(w,w')$.
\item In the fourth and sixth columns we test $E_1$ and $E_3$. The endpoints of either tested edge determine $a$ directly.
\end{itemize}
Let $N_j$ be the largest sublist size before the discards in round $j$, with $N_{\ell_Q}$ denoting the final maximum. Since passing all three agreements requires passing the two tested ones, applying~\eqref{eq:faster-count} after the discards gives $N_{j+1}\le(1/4+\ell_K^{-2})N_j+O(\ell_K^{12})$. Since $N_0\le K$, $\ell_Q\le\ell_K$, and $(1+4/\ell_K^2)^{\ell_Q}=O(1)$, iteration gives $N_j=O(K/4^j+\ell_K^{12})$. For each $(x,y)$ we also count distinct colors $a$ passing $E_1$ and distinct colors $b$ passing $E_2$ after the discards. Again $R_*=48$ suffices since the varying neighbor determines the color. The same calculation with $1/2$ in place of $1/4$ leaves $O(K/2^j+\ell_K^{12})$ distinct colors of either kind before round $j$.

\textit{Discarded candidates.} For a fixed $(x,y)$, coincidences with $x$ or $y$ cost $O(N_j)$ candidates since each switch controls at most one other vertex and fixing $w$ also fixes $v$. For each surviving $a$, a coincidence of $u$ with $v,w$ or $w'$ costs at most three candidates, since these vertices vary injectively with $b$. For each surviving $b$, a coincidence of $w'$ with $v$ or $w$ costs at most two. These are all the prohibited coincidences. Since $2^j\le Q\le\sqrt{K}$ and $\ell_K^{12}=o(\sqrt{K})$, the loss per edge is $O(K/2^j)$.

\textit{Full lists.} We now test all three agreements, counting candidates for each $(x,y)$ and, separately, all candidates having a given vertex in a given auxiliary position. The six possible nonempty subpaths $E_1,E_2,E_3,E_1E_2,E_2E_3,E_1E_2E_3$ have respective endpoint pairs
\[
(u,x),\quad (y,v),\quad (w,w'),\quad (u,v),\quad (y,w'),\quad (u,w').
\]
Since either $x$ or $y$ determines the oriented matching edge $(x,y)$, these pairs give exactly the fixed data in the six columns of the table, in order. For two given switches we have at most six paths, two orientations, and two choices of vertex for each switch. Each of the $6\cdot2\cdot2\cdot2=48$ choices leaves at most $N_j$ candidates. Thus $R_*=48N_j$ suffices even for counts over several lists.

Let $m_j$ denote such a count before the discards in round $j$. By~\eqref{eq:faster-count} and the bound on discards, we have $m_{j+1}\ge(1/8-\ell_K^{-2})m_j-O(\ell_K^{12}N_j+K/2^j)$ for an edge. For an auxiliary position, discards only decrease the count, so we have $m_{j+1}\le(1/8+\ell_K^{-2})m_j+O(\ell_K^{12}N_j)$. Thus, the $Q^2/K$ term below is needed only for the lower bound on the number of candidates per edge. Since $\ell_Q\le\ell_K$, we have $(1\pm8/\ell_K^2)^{\ell_Q}=1+O(1/\ell_K)$. After multiplying the counts by $8^j/K^2$, the total additive error is at most
\[
\begin{aligned}
&O\left(\sum_{j<\ell_Q}\frac{8^j}{K^2}
 \left(\frac{\ell_K^{12}K}{4^j}+\ell_K^{24}+\frac K{2^j}\right)\right)\\
&\qquad=O\left(\frac{\ell_K^{12}Q}{K}+\frac{\ell_K^{24}Q^3}{K^2}+\frac{Q^2}{K}\right).
\end{aligned}
\]
Since $Q\le\sqrt{K}$, this is $O(\ell_K^{24}/\sqrt{K}+Q^2/K)$. For sufficiently large $K$ and $K/Q^2$, the initial counts therefore give at least $K^2/(4Q^3)$ retained candidates per edge and at most $5\varepsilon_{\mathrm{wit}} K^2/Q^3$ per vertex in each auxiliary position. All retained candidates agree on every bit.

\textit{Choosing the switches.} At the beginning of each bit round, record $N_j$ before the discards and then make the discards. For each edge we choose one representative per distinct color in each single-color test. We fix the resulting lists, representatives, thresholds, and sets of switches read by the tests before choosing the signs. These remain fixed throughout the resampling rounds. Each candidate enters only constantly many tests. Each vertex occurs in $O(K^2)$ candidates, so a switch enters $O(K^2)$ tests and a test reads $O(K^2)$ switches. The dependency degree is $O(K^4)$ and the failure probability is at most $K^{-30}$. Thus, Lemma~\ref{lem:parallel-lll} gives $O(\ell_n)$ resampling rounds with high probability. We resample only the tentative signs. Testing the counts and finding a maximal independent set take $O(\ell_n^2)$ span per resampling round by Section~\ref{sec:prelim}, giving $O(\ell_n^3)$ span per bit round.

\textit{Coloring the edges.} Trim the lists to their minimum size $t\ge K^2/(4Q^3)$. Join candidates on different lists if they share an auxiliary vertex. Each candidate has at most $16\cdot5\varepsilon_{\mathrm{wit}} K^2/Q^3\le t/256$ neighbors. Thus each list has size at least five times the maximum degree of this conflict graph. By the independent transversal algorithm of Harris~\cite{Harris23} with unit weights, we can deterministically select one candidate per list with no intersections using polynomial work and $O(\ell_n^2 h^{O(1)})$ span on EREW, and hence on CREW.

For each selected candidate, recolor $(x,u)$, $(y,v)$, and $(w,w')$ with the respective common designated missing colors. These edges are disjoint and each new color is missing at both endpoints. We can now give $(x,w)$ color $a$ and $(x,y)$ color $b$. Since different candidates are vertex-disjoint, all these operations preserve properness. There are $\ell_Q$ bit rounds and one final selection, giving the stated span. All lists and tests have polynomial size.
\end{proof}

\subsection{Completing the randomized algorithm}\label{sec:faster-rand-end}

\begin{proof}[Proof of Theorem~\ref{thm:faster-span}(i)]
For $\Delta>C\ell_n^4$, we have $Q\le4d_{\mathrm{stop}}+2$ and $K\ge\Delta/2>(C/2)\ell_n^4$. Since $d_{\mathrm{stop}}=\Theta(\ell_n^2)$, choosing $C$ last makes $K/Q^2$ as large as required by Lemma~\ref{lem:faster-repair}. Lemmas~\ref{lem:faster-extraction}--\ref{lem:faster-repair} therefore give a proper coloring of the contracted graph.

In each contracted set, the boundary edges have distinct colors by properness at the contracted vertex. Since the completed graph is $\Delta$-regular, each vertex's internal degree plus the number of its boundary colors equals $\Delta$. By the contraction step, each set has $O(\Delta)$ vertices and at most $(1-\delta_{\mathrm{cut}})\Delta$ boundary edges. Thus~\cite[Lemma~6.3 and Corollary~6.4]{CGHLLPY26} apply, since $\Delta$ exceeds the required constant multiple of $\ell_n^2$. We color the interiors in parallel, preserving the boundary colors, and restrict the resulting coloring to $G$.

Preparation, extraction, residual coloring, coloring the withheld matching, and completing the interiors take polynomial work and a total of $O(\ell_n^3+\ell_n^6+\ell_n^6 h^2+\ell_n^3\log Q+\ell_n^3\log\Delta)=O(\ell_n^6 h^2)$ span with high probability. For uniform choices from a nonbinary alphabet, we generate $O(\ell_n)$ independent rejection trials in parallel per choice and use the first accepted trial. With enough trials, a union bound makes the probability that any choice fails at most $n^{-3}$. We fix the work and span limits of each attempt so that the probability of failing to return a verified coloring within these limits is at most $n^{-2}$. We restart independently on failure. The probability of needing more than $j$ attempts is at most $n^{-2j}$, so a constant number suffices with high probability.

For $2\le\Delta\le C\ell_n^4$, Corollary~\ref{cor:all-stars} gives $O(m\ell_n^6 h^3)$ work and $O(\Delta \ell_n^2\log^3\Delta)=O(\ell_n^6 h^3)$ span with high probability. We handle edgeless graphs and matchings directly. Thus the overall span is $O(\log^6 n(\log\log n)^3)$ with polynomial work, simultaneously with high probability. For a bounded-time $\mathsf{RNC}$ implementation, we stop the selected branch at its span limit for failure exponent two and report failure if it has not finished, which happens with probability at most $n^{-2}$.
\end{proof}

\subsection{Derandomizing the high-degree algorithm}\label{sec:faster-det}

The potential used to choose the color classes is already deterministic, as are the four local-lemma choices in the residual coloring and the final choice of disjoint candidates. We use the deterministic weighted perfect matching algorithm of Svensson and Tarnawski in Lemma~\ref{lem:wpm}(ii), which takes $n^{O(\ell_n^2)}$ work and $O(\ell_n^3)$ span per parallel round. We describe how to fix the remaining random choices.

\paragraph{Finding good choices.} To obtain $k$-wise independence, we enumerate all polynomials of degree less than $k$ over a binary field of polynomial size and evaluate them at distinct points, one per variable. We choose the field large enough to represent all points and the required dyadic probabilities. We can construct it by testing all binary polynomials of the desired degree $O(\ell_n)$ for irreducibility in parallel, trying all possible factors of at most half that degree. Each polynomial used as a seed is equally likely in the analysis. For $O(\ell_n)$-wise independence, we test $n^{O(\ell_n)}$ seeds in parallel and select a successful one by a binary reduction in $O(\ell_n^2)$ additional span. For $O(\ell_n^2)$-wise independence, these bounds become $n^{O(\ell_n^2)}$ and $O(\ell_n^3)$, respectively.

For the reduction, use one leaf per seed and store a bit indicating success. At each internal node take the OR of the two bits of its children. If the root reports success, mark it and, at each level, mark the first successful child of the marked node. The processors at the marked leaf copy its assignment in parallel. Thus each level takes constant span, and we use the longer addresses allowed in Section~\ref{sec:prelim} without having to store a seed in one word. We repeat the search separately at each step, so the work adds over the searches.

The following two estimates explain how many independent choices suffice. For an integer $r\ge1$ and a sum $X$ of independent variables in $[0,1]$ with mean $\mu$, integrating the tail bounds of Lemma~\ref{lem:chernoff} gives
\begin{equation}\label{eq:faster-scalar}
\|X-\mu\|_{2r}=O(\sqrt{r\mu}+r).
\end{equation}
For the matrix tests, let $Z_{\mathrm{mat}}=\sum_i(X_i-\E X_i)A_i$, where the $X_i$ are independent Bernoulli variables and the $A_i$ are symmetric matrices of order $n_0$ with $\|A_i\|\le1/\lambda$ and $\sum_i A_i^2\preceq I/\lambda$ for some $\lambda>0$. The increments have norm at most $1/\lambda$, and the sum of their expected squares is at most $I/\lambda$. Applying the matrix Freedman inequality~\cite[Lemma~2.11]{CGHLLPY26} to both signs gives $\Pr[\|Z_{\mathrm{mat}}\|>u]\le2n_0\exp(-c\lambda\min\{u^2,u\})$. Integrating against $2r u^{2r-1}$ and using $\operatorname{tr}Z_{\mathrm{mat}}^{2r}\le n_0\|Z_{\mathrm{mat}}\|^{2r}$ gives
\begin{equation}\label{eq:faster-matrix}
\E\operatorname{tr}Z_{\mathrm{mat}}^{2r}\le2n_0^2\bigl((C_2r/\lambda)^r+(C_2r/\lambda)^{2r}\bigr).
\end{equation}
By Section~\ref{sec:prelim}, both moments are unchanged under $2r$-wise independence, since each term in the expansion involves at most $2r$ choices. Let $r$ be a sufficiently large integer multiple of $\ell_n$. For a scalar test, Markov's inequality applied to $|X-\mu|^{2r}$ gives probability at most $2^{-2r}$ of a deviation exceeding twice the upper bound in~\eqref{eq:faster-scalar}. For $0<\gamma\le1$ and $\lambda\gamma^2$ a sufficiently large multiple of $\ell_n$, Markov's inequality gives $\operatorname{tr}Z_{\mathrm{mat}}^{2r}\le\gamma^{2r}$, hence $\|Z_{\mathrm{mat}}\|\le\gamma$, except with probability at most $2^{-2r}$. A union bound over the polynomially many scalar and matrix tests gives a seed satisfying all of them. As in Lemma~\ref{lem:faster-extraction}, we use similarity and rational powering to test the traces in $O(\ell_n^2)$ span.

\paragraph{Preparing and splitting blocks.} For the reserve counts in~\cite[Section~3]{CGHLLPY26}, divide the contributions by two since both endpoints may be counted. Equation~\eqref{eq:faster-scalar} gives error $O(\sqrt{\ell_n\Delta}+\ell_n)=o(\alpha\Delta)$.

For the tables, we use the cycle elimination of~\cite[Section~7]{CGHLLPY26}. Let $k_{\mathrm{tab}}=\lceil16000/\delta_{\mathrm{cut}}^2\rceil$ be the constant used in their construction. In each step, take the symmetric difference of a subset of the fundamental cycles of a spanning forest. Each non-bridge belongs to at least one such cycle, so its inclusion is a nonempty parity of the cycle choices. We test the list of bias $1/4$ from Section~\ref{sec:prelim} in parallel. Some list entry therefore gives an even edge set containing at least a quarter of the non-bridges. We retain the two opposite alternating updates with equal weight. Thus each entry keeps its mean and the expected cycle potential of~\cite[Lemma~3.10]{CGHLLPY26} contracts by a factor of at most $1-1/(4k_{\mathrm{tab}}^2)$ per step. The initial potential is $O(k_{\mathrm{tab}}^2 n^2)$ and every cyclic table has potential at least one. After $64k_{\mathrm{tab}}^2 \ell_n$ steps the fraction still cyclic is $O(k_{\mathrm{tab}}^2n^2 e^{-16\ell_n})$, at most $n^{-10}$ for sufficiently large $n$. We discard the cyclic tables and apply all band shifts to the remaining ones.

Counting repetitions, each initial table gives $2^{64k_{\mathrm{tab}}^2\ell_n}=\Theta(n^{64k_{\mathrm{tab}}^2})$ list entries before discarding. This is polynomial in $n$, but the exponent is about $2^{174}$ for $\delta_{\mathrm{cut}}=2^{-35}$. Chae et al.~\cite[Section~7]{CGHLLPY26} avoid this expansion by choosing the signs for all list positions jointly.

To choose the $g$ tables, we round the uniform distribution on the remaining list positions to dyadic probabilities within $n^{-10}$ in total variation. Discarding and rounding together change each scaled mean by $O(n^{-10})$, negligible compared with the lower bound $1/(2C_{\mathrm{mult}}h)$ on the normalized multiplicity of a heavy pair. For each heavy pair, the expected sum $\mu$ over the $g$ tables is at least a sufficiently large multiple of $\ell_n$. Dividing the error in~\eqref{eq:faster-scalar} by $\mu$ gives $O(\sqrt{\ell_n/\mu}+\ell_n/\mu)$. By choosing the constant in $g$ sufficiently large, we can make this at most $\varepsilon_{\mathrm{rel}}/8$, including the factor of two in the scalar test. Together with the rounding and shift bounds of~\cite[Lemma~3.10]{CGHLLPY26}, this gives the required relative error of at most $\varepsilon_{\mathrm{rel}}/2$. We process all tables in parallel at each of the $O(\ell_n)$ steps, each taking $O(\ell_n^2)$ span including the search for even edge sets. The band shifts run in parallel, and choosing the reserve and the final tables takes $O(\ell_n^2)$ span in total. Thus preparation takes $O(\ell_n^3)$ span.

For a split at degree $d$, we use the two choices in~\cite[Lemma~4.3]{CGHLLPY26}, including the auxiliary triangle at the hub. First choose the free objects with probability $\xi$. Fix this set before choosing the required objects from the remaining ones, using a dyadic probability within $\xi/128$ of the desired child ratio. This requires only $O(\ell_n)$ bits. In both searches we normalize each Laplacian by the corresponding parent Laplacian, including those of the graph with the auxiliary triangle and its double cover. In the second search we center the tests at their means given the free set. We include the voltage tests only in this search.

The resistance bounds in that proof give norm $O(1/d)$ for each normalized positive semidefinite summand, grouping the lifts of one object together. Their sum is at most the identity, so their squares sum to at most $O(1/d)I$. After division by $d$, the neighborhood coefficients have magnitude and squared sum $O(1/d)$. The voltage coefficients have squared sum $O(1/d)$ by the energy estimate in that proof, and magnitude $O(1/d)$ by Cauchy--Schwarz since the tested vertex and lifted edge resistances are both $O(1/d)$. Thus~\eqref{eq:faster-matrix} applies to both choices, including the scalar tests in dimension one, with $\lambda=\Omega(d)$ and $\gamma=\xi/256$. Since $d\xi^2$ is a sufficiently large multiple of $\ell_n$, the first search gives a free Laplacian between $\xi/2$ and $3\xi/2$ times its parent for each test. In the second search, the mean is the chosen probability times the difference between the parent and free Laplacians. The error is at most $\xi/256$ times the parent Laplacian, and every voltage has magnitude at most $\xi/256$. The corresponding errors in the neighborhood counts are at most $\xi d/256$ in each search. These bounds give the inequalities used for the exact degree correction in~\cite[Lemma~4.3]{CGHLLPY26}. The seed searches take $O(\ell_n^2)$ span and Lemma~\ref{lem:wpm}(ii) takes $O(\ell_n^3)$ span per split level.

\paragraph{Choosing the switches.} In each bit round of Lemma~\ref{lem:faster-repair}, we need a single assignment satisfying all the count tests. Since later resamplings depend on earlier choices, we enumerate seeds for the entire table of signs used in this round. We show that $O(\ell_n^2)$-wise independence suffices.

For a test~\eqref{eq:faster-count}, let $b_*$ be its right-hand side and let $r=32\ell_K$. Integrating the conditional tail from the proof of Lemma~\ref{lem:faster-repair} and adding the contribution of the fixed signs gives 
\[
\|Z-\pi m_{\mathrm{test}}\|_{2r}\le36\ell_K^{12}R_*+O(m_{\mathrm{test}}\sqrt{r}/\ell_K^3)\le b_*/2. 
\]
The nonnegative polynomial $((Z-\pi m_{\mathrm{test}})/b_*)^{2r}$ is at least one on failure and has expectation at most $2^{-2r}\le K^{-64}$. Each agreement indicator is $(1\pm\sigma_i\sigma_j)/2$ for two signs. Thus each term of the expanded polynomial uses at most $12r$ signs.

Let $\tau$ be a sufficiently large integer multiple of $\ell_n$. Give each switch a row of $\tau+1$ signs, using the first sign initially and the next one whenever it is resampled. In each step, use the deterministic algorithm of Section~\ref{sec:prelim} to find a maximal independent set of failed tests, resample their switches, and check the new assignment. We run at most $\tau$ steps per seed.

To see why some seed succeeds, order the resamplings chronologically, breaking ties by identifier. Join each occurrence of a test to every later occurrence sharing a switch. An occurrence in step $j>1$ has a predecessor in step $j-1$. Otherwise, none of its switches changed in that step, so the test was already failing and could have been added to the preceding maximal independent set. Thus if we reach step $\tau$, some occurrence has at least $\tau$ ancestors, counting itself.

Consider the first such occurrence. If its ancestor set has fewer than $2\tau$ members, keep this set. Otherwise take the union of the ancestor sets of its predecessors, one at a time, until its size first reaches $\tau$. Each added set has size less than $\tau$. In either case we obtain $\tau\le s<2\tau$ occurrences closed under taking ancestors. Add an auxiliary root labeled by the chosen occurrence and connect it to each sink of this set. Each sink is either the chosen occurrence or a predecessor sharing a switch with it. Thus the resulting graph is connected.

There are at most $n^{O(1)}(O(\tau^2K^4))^s$ possible histories of this form. Choose the root label, list the $s$ occurrences in connected order starting from the root, and specify their chronological order. Each new occurrence chooses one of at most $2\tau$ preceding vertices in the connected order and one of $O(K^4)$ dependent labels, including the same label. The chronological order costs at most $s!$ possibilities.

Fix one of the histories counted above, including the chronological order of its $s$ occurrences. Since the tests resampled in any one step have disjoint sets of switches, each switch occurs in at most $\tau$ resamplings. If a switch has been resampled $j$ times earlier in this history, the current occurrence using it reads entry $j+1$ of its row. Indeed, all earlier resamplings of the switch are ancestors of this occurrence and hence belong to the history. Thus the $s$ occurrences use disjoint table entries.

We evaluate the product of the $s$ corresponding polynomials on a random table, without conditioning on the history occurring. Under full independence its expectation is at most $K^{-64s}$. Each term uses at most $12rs$ entries, so $24r\tau$-wise independence preserves this bound by Section~\ref{sec:prelim}. We have $24r\tau=O(\ell_n^2)$. The product is at least one whenever the history occurs. Since $K=\Omega(\ell_n^4)$, the probability of reaching step $\tau$ is at most
\[
n^{O(1)}\sum_{s=\tau}^{2\tau-1}\bigl(O(\tau^2K^4)K^{-64}\bigr)^s<1
\]
for a sufficiently large choice of the constant in $\tau$. Thus some seed succeeds. Each step takes $O(\ell_n^2)$ span including the maximal independent set computation, so each bit round takes $O(\ell_n^3)$ span including seed selection.

\paragraph{Completing the residual coloring.} We apply Lemma~\ref{lem:multi-center} with $q=d_{\mathrm{res}}+1=O(\ell_n^2)$, using the faster balancing step of Section~\ref{sec:det-low}. For each center $s$, the multiset $\Gamma_s^{\mathrm{nbr}}$ contains one designated missing color per incident edge, with parallel edges receiving distinct colors from the list at their common neighbor, while $\Gamma_s^{\mathrm{ctr}}$ contains only the first designated missing color of each nearby center. In each bit round, every vertex queries the pairs containing its designated missing colors and updates its entire list under the corresponding flips, including when it is isolated in a two-color graph. Since the regular completion has $4n$ vertices, at most $4nq$ sign coordinates suffice.

A switch affects at most two entries of either tested multiset. Each endpoint of a nonempty two-color path misses only one color of the pair, and an isolated vertex has at most two distinct designated missing colors in the pair. Thus, for a prefix class of size $k$, we still have $\sum_i|a_i|\le k$ and $\sum_i a_i^2\le2k$. Since the multiset sizes are at most $q-1$ and $q(d_{\mathrm{ctr}}+1)\le q^2$, respectively, the moment bound and the choice of signs in Section~\ref{sec:det-low} apply unchanged with $r=\ell_q$ and $\varepsilon=2^{-8r^2}$.

After $O(\ell_n^2)$ preprocessing, each bit round takes $O(\ell_n)$ span. Thus, completion takes $O(q\log^2 q\,(d_{\mathrm{ctr}}+\log q)\ell_n^2)=O(\ell_n^6 h^2)$ span. The preceding bipartite colorings take $O(\ell_n^3 h)$ span by Lemma~\ref{lem:wpm}(ii) and~\cite[Lemma~2.8]{CGHLLPY26}.

\paragraph{Coloring the contracted sets.} For each contracted set, we add a hub $z$ to its induced subgraph and join each vertex to $z$ by one edge per boundary color at that vertex, as in~\cite[Corollary~6.4]{CGHLLPY26}. We follow the insertion schedule of~\cite[Lemma~6.3]{CGHLLPY26} and change the number of colors reserved per request in~\cite[Lemma~7.5]{CGHLLPY26}. Let $q=\Delta+1$ and let $k_{\mathrm{ref}}=\ell_{256q}+1$ be the number of interchange rounds. Let $K_{\mathrm{det}}$ be a sufficiently large integer multiple of $\ell_n k_{\mathrm{ref}}^2$ rounded up to a power of two. Since $K_{\mathrm{det}}=O(\ell_n^3)$, we can assume $\Delta$ is a sufficiently large multiple of $K_{\mathrm{det}}\ell_n$ by choosing $C$ last.

\textit{Insertion schedule.} Use $K_{\mathrm{det}}$ in place of the reservation count in~\cite[Lemma~6.3]{CGHLLPY26}. As in that proof, divide $\delta_{\mathrm{cut}}\Delta$ by a sufficiently large constant multiple of $K_{\mathrm{det}}\ell_n$ to obtain the heavy threshold. A vertex other than $z$ is heavy if its multiplicity to $z$ exceeds this threshold and light otherwise. Since $\deg(z)\le(1-\delta_{\mathrm{cut}})\Delta$, there are $O(K_{\mathrm{det}}\ell_n)$ heavy vertices, at most $\delta_{\mathrm{cut}}\Delta/4$ by the choice of $C$.

We first give the edges from $z$ to the heavy vertices distinct colors. If there are any heavy vertices, number them starting from zero and set aside one further color per heavy vertex. For an edge between two heavy vertices, use the sum of their indices modulo the number of heavy vertices to index these additional colors. Distinct neighbors give distinct sums at each vertex. This uses at most $(1-\delta_{\mathrm{cut}})\Delta+\delta_{\mathrm{cut}}\Delta/4<q$ colors.

We choose the insertion indices of the remaining vertices using~\eqref{eq:faster-scalar} with $r$ a sufficiently large integer multiple of $\ell_n$. We round the probability of each index before the final batch down to the nearest multiple of $2^{-12\ell_n}$ and assign the remaining probability to the final batch. Since there are $O(\ell_n^4)$ batches, this changes the distribution by at most $n^{-10}$ in total variation. Before rounding, the upper threshold in (H1) is at least twice the mean, and the lower threshold in (H2) is at most half the mean. In (H3) divide the hub multiplicities by the heavy threshold to obtain summands in $[0,1]$ with total mean at most $1/64$ of the upper threshold. All these thresholds are at least a sufficiently large multiple of $\ell_n$ before the final batch. The final set has expected size $O(K_{\mathrm{det}}\ell_n)$, and rounding changes all means by $o(1)$. Hence some seed meets (H1)--(H3) simultaneously and leaves $O(K_{\mathrm{det}}\ell_n)$ final vertices.

\textit{Inserting a batch.} The same schedule guarantees internal maximum degree at most $q/32$ and at least $K_{\mathrm{det}}$ missing colors at an old vertex per edge to the batch. We color the internal edges using the first $\lfloor q/2\rfloor$ colors as in~\cite[Lemma~6.2]{CGHLLPY26}, leaving at least $q/2$ colors available at each new vertex. Each edge has at least $q/8$ choices after trimming its list to a power of two and at most $q/16$ competitors. With pairwise independent uniform proposals, the probability that any competitor proposes the same color is at most $1/2$ by a union bound. Thus we color at least half the remaining edges in expectation. We choose a seed attaining this bound in each of $O(\ell_n)$ rounds.

For each edge from a new vertex to an old one, we reserve $K_{\mathrm{det}}$ missing colors at the old vertex, using disjoint sets there. We call each such edge a request. Number the colors from $0$ to $q-1$. As in~\cite[Lemmas~6.1 and~7.5]{CGHLLPY26}, in round $i$, for $1\le i\le k_{\mathrm{ref}}$, pair each color $a$ with $2^{i-1}-1-a$ modulo $q$. If a color is paired with itself, leave it unchanged. For each pair of distinct colors, we use one switch per two-color component of the graph on the old vertices, including isolated vertices. We move the reserved colors at each old vertex with its switches.

For each new vertex, the reservation matrix records how many reservations for each incident request reach each color after $k_{\mathrm{ref}}$ rounds of interchanges. We track its conditional expectation, the row sums over available colors, and the column sums. Since each reservation is affected by at most one switch in the current round, the change in the conditional expectation under independent fair switches is a sum of independent centered contributions, one per switch, as in~\cite[proof of Lemma~7.5]{CGHLLPY26}.

Let $\gamma=1/(1024k_{\mathrm{ref}})$. Using the notation of Section~\ref{sec:prelim}, let $\widehat B_i$ be the symmetric dilation of the difference between the conditional expectation matrices for the two choices of switch $i$ in the current round. While the column sums are at most $2K_{\mathrm{det}}$, summing the diagonal bounds in~\cite[proof of Lemma~7.5]{CGHLLPY26} gives
\[
\|\widehat B_i\|\le8,\qquad \sum_i\widehat B_i^2\preceq32K_{\mathrm{det}}I.
\]
Dividing each matrix by $4K_{\mathrm{det}}$ gives the hypotheses of~\eqref{eq:faster-matrix} with $\lambda=K_{\mathrm{det}}/2$. The normalized row and column tests have absolute coefficient sum at most one and maximum coefficient $O(1/K_{\mathrm{det}})$, so the same estimate applies.

Since $K_{\mathrm{det}}\gamma^2$ is a sufficiently large multiple of $\ell_n$, we can choose the switches in $O(\ell_n^2)$ span per round. The total error in the matrix norm and in each monitored sum is at most $4K_{\mathrm{det}}\gamma k_{\mathrm{ref}}=K_{\mathrm{det}}/256$. Initially each entry is within $K_{\mathrm{det}}/(256q)$ of $K_{\mathrm{det}}/q$ and there are at most $q$ rows. Thus after any number of rounds each column sum is at most
\[
(1+1/256)K_{\mathrm{det}}+K_{\mathrm{det}}/256<2K_{\mathrm{det}}.
\]
This proves the column bound inductively and gives the final estimates needed for Hall's condition in~\cite[Lemmas~7.4--7.5]{CGHLLPY26}.

At each new vertex, the number of requests is less than the number of available colors, since its internal edges have distinct colors and its total degree is at most $q-1$. We join each request to the available colors with positive final count for that request. We add dummy requests adjacent to all available colors to make the sides equal. One parallel application of Lemma~\ref{lem:wpm}(ii) with zero weights assigns distinct available colors to all requests. At each old vertex, different requests started with disjoint sets of missing colors. Each interchange applies the same permutation to all these sets at that vertex, so they stay disjoint and their colors remain missing there. Thus the assignments at the new vertices are compatible at the old ones as well.

There are $O(K_{\mathrm{det}}\log q)=O(\ell_n^4)$ batches, each taking $O(k_{\mathrm{ref}}\ell_n^2+\ell_n^3)=O(\ell_n^3)$ span. We insert the $O(K_{\mathrm{det}}\ell_n)$ final vertices one at a time using~\cite[Lemma~B.5]{CGHLLPY26}. At each such vertex $x$, all neighbors except the hub have multiplicity one. Since $x$ is light, $\operatorname{mult}(x,z)\le\delta_{\mathrm{cut}}\Delta/4$, so $\deg(z)+\operatorname{mult}(x,z)<q$. These insertions take $O(K_{\mathrm{det}}\ell_n^2\log q)$ span. Finally we permute the colors within each augmented graph to give its edges at the hub their prescribed boundary colors and delete the hub. All contracted sets are processed in parallel, giving $O(\ell_n^7)$ span.

\begin{proof}[Proof of Theorem~\ref{thm:faster-span}(ii)]
For $\Delta>C\ell_n^4$, the deterministic choices above preserve all the conditions used in the randomized proof. For comparison, we summarize the span of each step in both implementations.
\begin{center}
\begin{tabular}{@{}lll@{}}
\toprule
Step & Randomized span & Deterministic span \\
\midrule
Preparing the graph and tables & $O(\ell_n^3)$ & $O(\ell_n^3)$ \\
Splitting the blocks & $O(\ell_n^5)$ & $O(\ell_n^6)$ \\
Choosing the color classes & $O(\ell_n^6)$ & $O(\ell_n^7)$ \\
Coloring the residual multigraph & $O(\ell_n^6 h^2)$ & $O(\ell_n^6 h^2)$ \\
Coloring the withheld matching & $O(\ell_n^3 h)$ & $O(\ell_n^3 h)$ \\
Coloring the contracted sets & $O(\ell_n^3\log\Delta)$ & $O(\ell_n^7)$ \\
\midrule
Total for $\Delta>C\ell_n^4$ & $O(\ell_n^6 h^2)$ & $O(\ell_n^7)$ \\
\bottomrule
\end{tabular}
\end{center}
Thus choosing the color classes and coloring the contracted sets determine the deterministic span bound. Each search enumerates at most $n^{O(\ell_n^2)}$ seeds, and the matching computations also use $n^{O(\ell_n^2)}$ work. Since we make only polynomially many searches and matching calls, the total work is $n^{O(\ell_n^2)}$. For $2\le\Delta\le C\ell_n^4$, Theorem~\ref{thm:det-low} gives polynomial work and $O(\Delta \ell_n^2\log^3\Delta+\ell_n^3)=O(\ell_n^6 h^3)=o(\ell_n^7)$ span. As before, we handle edgeless graphs and matchings directly. Thus the overall work and span are $n^{O(\log^2 n)}$ and $O(\log^7 n)$, respectively.
\end{proof}

\section*{Acknowledgements}
The author thanks Jeremy Fineman for helpful discussions.

\paragraph{AI use disclosure.} This paper was prepared with the interactive use of AI systems (ChatGPT and Claude). The author developed the main approach, ideas, and proof sketches for the randomized results and the ideas for derandomization and improving the deterministic low-degree regime. These systems were used to help prove the results on derandomization and deterministic coloring in the low-degree regime, as well as the results of Section~\ref{sec:faster-span}. These systems also assisted the author with writing, polishing, and revising the manuscript. The author directed the work through detailed prompts and iterative feedback and is responsible for the manuscript and the results.

\bibliographystyle{plain}
\bibliography{references}

\end{document}